# Geometric frustration as a morphogenetic mechanism of protein crystals in demosponges

A. J. Samuel[1#], S. Meiri[2#], E. Bellec[3#], S. Leake[3], N. Charpentier[3], J. C. Weaver[4], D. Karpov[5], D. Pohl[6], E. Efrati[2*], I. Zlotnikov[1*]

[1] *B CUBE - Center for Molecular Bioengineering, TU Dresden, 01307 Dresden, Germany*
[2] *Department of Physics of Complex Systems, Weizmann Institute,* 76100 *Rehovot, Israel*
[3] *European Synchrotron Radiation Facility (ESRF), 38000 Grenoble, France*
[4] *Department of Materials Science and Engineering, Department of Design Tech, Cornell University, 14853 Ithaca, NY, USA*
[5] *Université Grenoble Alpes, CEA, IRIG, MEM, NRX, 38054 Grenoble, France*
[6] *Dresden Center for Nanoanalysis (DCN), cfaed, TU Dresden, 01062 Dresden, Germany*

[#] These authors contributed equally to this work

* Corresponding Authors:
- Dr. Igor Zlotnikov
B CUBE - Center for Molecular Bioengineering, Technische Universität Dresden
E-mail: igor.zlotnikov@tu-dresden.de
- Prof. Efi Efrati
Department of Physics of Complex Systems, Weizmann Institute
E-mail: efi.efrati@weizmann.ac.il

## Abstract

Siliceous skeletal elements in demosponges form around slender crystalline protein cores that template silica deposition and guide skeletal morphogenesis. These protein crystals display a slow yet persistent twist, a gradual habit variation in cross section, and frequently exhibit species-specific branching morphologies. The twist implies geometric frustration, a phenomenon that can generate non-trivial stress distributions and long-range patterning, depending on the crystal's mechanical response. Here, using synchrotron Bragg coherent X-ray diffraction imaging, nano-tomography and modeling, we directly resolve the internal cross-sectional strain distribution in these twisted macromolecular crystals, revealing pronounced strain inhomogeneity and longitudinal shape variation. The measured strains far exceed those expected from a linear elastic response to the weak twist, suggesting an orientation-dependent elastic coupling instead. Building on these measurements, we propose a constitutive model in which the growing front is gradually curving due to the accumulation of longitudinal mismatch, altering between the transverse and shear-related strains, and offering a candidate mechanism linking geometric frustration to the observed habit variation. These results demonstrate that geometric frustration can act as an intrinsic driver of biomineral morphogenesis and skeletal shaping.

# Main Text

Geometric frustration arises when locally preferred order cannot be realized globally without distortion. The resulting incompatibility generates residual stresses that can accumulate across a forming material, producing heterogeneous strain distributions and packing defects.[1–3] When these inhomogeneous stresses feed back into a growth process, they can direct material morphogenesis far beyond the scale of the underlying constituents. Geometric frustration should therefore not be viewed simply as a consequence of incompatible local packing, but also as a mechanism through which materials organize growth, shape, and function across scales.[4–6]

Twisted crystals provide a particularly direct realization of geometric frustration in ordered assemblies. Here, translational crystalline order is incompatible with global helical geometry, and therefore, elastic strains and residual stresses must develop to accommodate the twist. In particular, spontaneous twisting of slender molecular crystals has been experimentally observed in a wide range of systems, and their formation has been rationalized theoretically and reproduced numerically.[7–12] Experiments and theory alike indicate that twisted crystals may emerge from several distinct microscopic mechanisms. These include longitudinal twist tendency of the assembling constituents,[11,12] transverse twist propensity of the constituents akin to liquid crystalline blue phase,[1] helical structure of longitudinal filaments,[4,13] shear strained twinning interfaces,[14] as well as singular sources such as Eshelby twists generated by a screw dislocation[15] and twisted grain boundaries.[16] While all these mechanisms produce twisted morphologies and heterogeneous internal stress fields, each is expected to generate distinct structural and strain signatures. The diversity of strain organization is further enriched by the material response itself. Different constitutive relations lead to distinct strain patterns under the same driving frustration. Consequently, twisted crystalline morphology alone, while indicative of frustration, provides only limited insight into the underlying mechanical state of molecular crystals, highlighting the need for direct strain measurements.

Despite extensive theoretical and experimental work on twisted crystalline assemblies, direct measurements of the internal strain organization associated with crystalline twist remain scarce, particularly in macromolecular systems. In protein crystals, resolving spatially varying lattice distortions is especially challenging because of limited radiation tolerance, structural heterogeneity, and the difficulty of probing strain fields with sufficient spatial resolution and strain sensitivity. Consequently, there are no direct experimental measurements of the residual strain fields in macromolecular crystals.

## Crystalline protein superlattices in sponge spicules

A remarkably suitable model system to demonstrate macromolecular geometric frustration is the proteinaceous axial filaments that template the biomineralization of glass skeletons in sponges from the Demospongiae class (Fig. 1a).[17,18] These organisms produce mineralized skeletal elements, known as spicules, which provide structural support and mechanical robustness to the sponge.[19] The spicules, composed of hydrated amorphous silica, display an astonishing diversity of highly intricate, species-specific branched three-dimensional morphologies, often characterized by pronounced spatial regularity and symmetry (Fig. 1b-1c).[20,21] From simple elongated, needle-like forms to tetrapod-like architectures and more complex geometries, all spicule branches contain a central proteinaceous axial filament (Fig. 1d). These filaments, reaching diameters of up to 2 µm, are composed of ordered, enzymatically active proteins, silicateins, which both catalyze silica formation and serve as a structural template for its deposition.[22,23]

Spiculogenesis begins with the formation of the axial filament, which is subsequently mineralized within a membrane compartment, the silicalemma, inside a specialized cell, the sclerocyte.[24,25] Our recent studies of a number of demosponge species revealed that the axial filaments are, in fact, slender, hybrid single-crystalline superstructures composed of an organic silicatein crystal belonging to the trigonal space group $P3_121$ with a hexagonal unit cell, and a complementary, highly ordered mesoporous structure made of amorphous silica (Fig. 1e-1g).[26,27] In essence, silicateins assemble to form the silicatein crystal in which the proteins preserve their catalytic activity filling the intermolecular space with silica. In the context of this study, the hybrid nature of the filament provides a unique opportunity to probe the macromolecular assembly employing synchrotron-based imaging and scattering methods. Here, the glass both stabilizes the crystalline protein assembly under high-dose irradiation and enables structural imaging through the complementary glass pore network, overcoming limitations that have thus far hindered strain-resolved measurements in other macromolecular crystal systems.

The resulting hybrid superstructures, as measured by synchrotron-based X-ray diffraction (ID13 at the ESRF), exhibit conserved hexagonal protein packing across species. For example, our work showed that the axial filaments in the needle-like spicules in *Tethya aurantium* have lattice parameters of $a \approx 5.95$ nm and $c \approx 11.7$ nm and in the main shaft (MS) of tripod-like spicules from *Stryphnus ponderosus* sponge (Fig. 1c) they are $a \approx 5.9$ nm and $c \approx 11.5$ nm.[27,28] In both cases, the slender crystals have their crystallographic $c$-axis parallel to the long axis of the filament (Fig. 1g). Furthermore, we demonstrated that branching of these protein crystals on specific crystallographic planes is responsible for the highly symmetrical three-dimensional shapes of the spicules.[27]

Interestingly, the cross-sectional shape of the filament in demosponges, which reflects the crystallographic habit of the hybrid structure, typically ranges from triangular to hexagonal, with intermediate shapes, reflecting the three-fold symmetry of the lattice.[24,25,27] Both triangular and hexagonal cross-sections have been observed in different spicules of the same species and even within individual spicules. For example, in the branched spicules (triaenes) of the sponge *Stelletta grubii*, the triangular habit occupies most of the elongated rays, whereas a hexagonal habit is observed near the branching region.[29] The driving force underlying these changes in crystallographic habit remains unknown.

This study is motivated by the hypothesis that the formation, slender geometry, crystal habit change and branching of silicatein crystals arise as a direct consequence of macromolecular geometric frustration. As discussed,[9–12,30,31] in filamentary crystals, width-limitation and bifurcation are characteristic morphological responses to geometric misfit, as they reduce the accumulation of elastic energy associated with it. We postulate that the persistent longitudinal twist of the silicatein crystal introduces frustration to the system. The form and extent of mechanical response to this frustration determine the strain distribution in the crystal and its propensity to guide the system scale morphology. Here, in lieu of accessible mechanical properties we directly measure the resulting cross sectional strains to assess the internal elastic state of these mineral/organic superlattices and develop a model that accounts for their morphogenesis.

## Twist of the silicatein-silica superlattice

We first investigated whether axial filaments exhibit a twist and if it is a common occurrence across the Demospongiae. This was achieved by employing synchrotron-based X-ray diffraction measurements (ID13 at the European Synchrotron Radiation Facility (ESRF)) to follow the lattice properties along the filament of simple needle-like spicules from five different sponge species: *S. ponderosus*, *T. aurantium*, *G. cydonium*, *C. prolifera*, and *R. pyrifera* (Fig. 2a, Supplementary section 2). In the studied species, the spicules have a diameter ranging from 20 to 50 µm and a length of up to 2 mm, whereas the diameter of the axial filament is between 500 and 1200 nm. First, the obtained diffraction patterns were used to calculate the lattice parameters of the silicatein-silica superlattice in each spicule. Remarkably, all five species form a hexagonal crystalline assembly with similar lattice parameters of approximately $a \approx 5.9$ nm and $c \approx 11.5$ nm and the co-alignment of its $c$-axis with the long axis of the spicules (Fig. 2c). Second, lattice twist was followed by tracking the angular position of the [1 0 0] zone-axis along the crystalline filament (Fig. 2b). In all five species, a persistent twist in the range of 0.07-0.22 deg/µm was detected (Fig. 2c). This indicates that in all five species the axial filaments experience geometric frustration as a consequence of the incompatibility of the crystal’s translational symmetry with the twist of the hybrid superlattices. Notably, all measured *S. ponderosus* spicules, including both needle-like spicules and the MS of branched spicules, exhibited a right-handed lattice twist, whereas a left-handed twist was observed in the spicules of the other four species measured. However, we did not collect enough evidence to claim that the observed twist handedness is species-specific, nor do we address the physical origin of chirality in frustrated silicatein lattices. Instead, we focus our subsequent analysis on *S. ponderosus* spicules only (Fig. 2c).

It is important to note that sponge glass spicules provide a unique opportunity to probe the crystalline properties of axial filaments using synchrotron-based, high-dose X-ray approaches: (i) the amorphous silica surrounding the axial filaments produces a diffuse scattering signal that is readily distinguishable from a diffraction pattern, allowing measurements to be performed on the filament in its pristine state; (ii) the intermolecular silica protects the macromolecules and has previously enabled us to perform protein X-ray crystallography of silicatein crystals in situ,[26] and (iii) the silica within the filament forms a mesoporous replica of the protein crystal. Consequently, even after degradation of the protein, a diffraction signal is obtained from the complementary mesoporous structure, which preserves the same hexagonal packing and lattice behavior of the protein that templated its fixation.

## The axial filament of dichotriaene spicules in *S. ponderosus*

Having established the occurrence of lattice twist in the axial filaments of various demosponge spicules, we focused our analysis on symmetrically branched spicules from *S. ponderosus*, known as dichotriaenes (Fig. 1c). Dichotriaene spicules are hierarchically branched glass structures, in which a main shaft (MS) splits into three primary arms that subsequently bifurcate into secondary branches. The MS can reach a length of up to 850 μm prior to the first branching event and a diameter of approximately 40 μm.[28] The dichotriaenes were previously used by us to demonstrate that the symmetry of spicules is governed by branching of the MS proceeding on specific crystallographic planes of the silicatein lattice.[27]

Imaging of the spicules by near-field ptychographic X-ray computed tomography (NFPXCT) in cryogenic conditions (Fig. 2d, 2e and 2g) and by holographic X-ray computed tomography (HXCT, Fig. 2f) at ID16a of the ESRF revealed that the main body of the axial filament within the MS adopts a triangular cross-sectional habit (Fig. 2d), reflecting the three-fold symmetry ($P3_121$) of the silicatein hexagonal crystal.[27] The cross section remains triangular, and displays a constant twist of 0.12°/μm for the majority of its length (Supplementary section 3). Note that the twist rate in dichotriaenes is different than in needle-like spicules from the same species (Fig. 2c). Approaching the branching region, at a distance of approximately 100 μm, this habit undergoes a continuous transition from triangular to semi-regular hexagonal to regular hexagonal (Figs. 2f and 2g). Notably, this morphological transition results in a substantial decrease of the cross-sectional area of the filament, from approximately 0.8 $\mu m^2$ to 0.6 $\mu m^2$, with no discernible variation in the twist rate. Soon after reaching the regular hexagonal shape, an abrupt change in behavior is observed. This region is marked by significant structural variation in which we simultaneously observe the facets develop pronounced irregularities, the twist rate increasing by a factor of four, while the cross-sectional area reduces by a factor of ~20 before becoming too thin to allow further characterization (not shown).

## Strain mapping using Bragg Coherent Diffraction Imaging

Strain profiles across the filament at different consecutive cross-sections were measured using Bragg Coherent Diffraction Imaging (BCDI) at ID01 beamline at the ESRF.[32] In BCDI, a coherent diffraction image of a Bragg peak is measured while the sample is rocked through the Bragg condition.[33,34] Phase retrieval computational approaches are then used to reconstruct a complex high-resolution object in direct space.[35] The object's amplitude reflects the local electron density, whereas the phase encodes the projection of the lattice displacement field onto the used Bragg vector, providing explicit information on the projection of local strain in that direction.

The non-invasive nature of BCDI made it a central method for high-resolution strain mapping in inorganic nanocrystals and related systems in operando and in-situ conditions.[36–40] Its application to macromolecular crystals, however, has remained extremely limited. Early coherent diffraction studies on protein crystals, including work by Robinson and co-workers, established the feasibility of the approach but did not resolve intrinsic lattice strain fields in such systems with comparable spatial resolution.[41,42] In fact, to the best of our knowledge, so far, real-space, spatially resolved mapping of lattice displacement or strain fields within a single protein crystal has not been achieved by any method.

Two-dimensional BCDI reconstruction is a common technique to probe local crystallographic properties of slices through slender wire-type crystals where the wire diameter (500–1200 nm) lies within the size of the beam but its length exceeds it.[43,44] In this work, BCDI was performed to reconstruct strain maps of consecutive individual cross-sections along the MS in the studied branched spicule from *S. ponderosus* (32 sections every 2.5 µm), at the transition area between the triangular and hexagonal filament shapes (Fig. 3a and 3b). This measurement was carried out using the most intense single (100) Bragg reflection such that the reconstructed object’s phase corresponds to the projection of the lattice spacing field along the corresponding reciprocal lattice vector.[45] The gradient of this spatially varying lattice spacing gives the strain. Note that in this definition, the strain is measured with respect to the average lattice spacing rather than the unknown locally preferred lattice spacing.

In principle, this information is only sufficient to reconstruct one component of the strain field in a cross section. However, as the crystal lattice, and to a large extent also its cross-sectional shape, display three-fold symmetry, it is plausible to assume that phase reconstruction along the (010) and $(-1-10)$ would yield the same phase data as the one obtained from analyzing the (100) reflection. Adding either one of these suffices to fully determine the two-dimensional displacement field and consequently, the strain field in the cross section (Supplementary section 5). Considering the two rotations, we have more information than is needed to uniquely reconstruct the full 2D field. Thus, we calculated the full strain field as a weighted average representing a quadratic best fit. Five representative consecutive measurements obtained at different cross sections along the filament are discussed (Fig. 3c-3e). The resulting strain maps reveal a highly structured, non-random strain distribution. Rather than being localized at point defects or growth irregularities, the strain field extends continuously across the crystal and evolves systematically along the filament, suggesting that it is an intrinsic property of the crystalline state (Fig. 3f and 3g).

## Geometric origin of the cross-sectional strain field

The presence of twist in the silicatein crystal implies geometric frustration, but whether this frustration manifests as a non-trivial strain distribution, and what form that distribution takes, depends on the mechanical response of the crystal. We first modeled the crystalline filament as a longitudinally invariant twisted elastic continuum (Supplementary section 7), in which each cross section is mechanically coupled only to its immediate neighbors, and tested whether a twist-only elastic response can account for the measured strain.

Twisting the crystal about its axis forces longitudinal protein columns onto helical trajectories whose length increases with distance from the rotation axis, the long axis of the filaments. Within standard linear elasticity, the unrelaxed maximal longitudinal extension scales as $(\Omega R)^2$, where $\Omega$ is the twist rate and $R$ the filament radius, with induced cross-sectional strains expected to be smaller still. For the measured twist rate ($\Omega \sim 0.1^\circ\ \mu m^{-1}$) and filament radius ($R < 1\ \mu m$), this yields an expected longitudinal strain in the order of $10^{-6}$–$10^{-7}$, roughly three orders of magnitude below the in-plane strains resolved by BCDI (Fig. 3f), a discrepancy confirmed by a coarse-grained model of a solid twisted crystal (Supplementary section 7). The observed in-plane strains therefore cannot arise directly from twist-induced longitudinal extension, a distinct field that couples to both twist and strain must instead be responsible. Liquid-crystalline-like frustration fields, commonly used to describe the mechanics of twisted bundles and crystals,[46] are similarly insufficient: within the measured twist rate and crystal dimensions, the dominant deformation modes of liquid crystals, twist, bend, splay, and saddle-splay contributions all yield distortions that fall orders of magnitude below the measured strains (Supplementary section 10), as does the quadratic tilt-stretch coupling considered by Grason.[47]

However, coupling linearly the in-plane stretch and the orientational tilt field yields a much larger strain source term (Fig. 4a and 4b). Such a linear coupling implies that if a clockwise twist draws material fibers towards each other along a given direction (Fig. 4a), then an anti-clockwise twist will cause them to dilate (Fig. 4b). This is in contrast with the pure dilatational effect of the quadratic tilt-stretch.[47] Such a coupling, breaking the symmetry between right and left twist, is forbidden in achiral structures, but permitted here by the chirality of the $P3_121$ space group of the silicatein crystal. Because the tilt is markedly azimuthal (Fig. 4a), it may couple asymmetrically to the radial and azimuthal strain components, with closest agreement obtained for coupling coefficients of order unity and of opposite sign, leading to azimuthal contraction and radial extension. A plausible microscopic origin for such a coupling is a "camming" effect arising from the finite size of the interacting proteins and the longitudinal offset between adjacent proteins. The strains predicted by this model are orders of magnitude larger than the strains produced by the elastic and liquid crystalline coupling terms previously considered. When comparing the predicted strain maps across both, trigonal and hexagonal cross-sections of the filament, the linear tilt-stretch coupling yields a remarkably close agreement with the measured strain in qualitative strain pattern and within one order of magnitude (Fig. 4c-4f, Supplementary section 11). Note that, ultimately, the strain values provided by the model depend on a number of parameters and an absolute scaling was not enforced.

## Proposed model for longitudinal morphogenesis driven by frustration

The strains in our model were calculated under the assumption of longitudinal invariance, which is supported by the slow variation of the measured strain (Fig. 3) and protein crystal habit along most of the filament (Fig. 2f and 2g). However, for frustration to accumulate along the long axis of the filament, as would be required to drive the observed habit variation, this assumption must be relaxed. Longitudinal accumulation of frustration requires that the longitudinal shear within the crystal is a relatively soft mechanical response.[48] As the filament twists and the outer protein columns in the crystal follow a longer path, the soft shear accommodates this length mismatch by curving the growth front of the filament, rather than by introducing longitudinal tension and compression. The induced curvature progressively increases as the filament elongates. Within our model, the curvature of the front is determined by the geometry of the twisted crystal and the distance from the bottom of the crystal, which is assumed flat. Subsequent mechanical relaxation of the model reveals that the magnitude and profile of transverse stresses are barely affected by the curvature. The longitudinal shear deformation profile also changes very little between layers, yet its magnitude increases with the increasing curvature of the growth front (Supplementary Section 13). The relaxation at the growth front is assumed to be quasi-static, for example due to fixation by mineralizing silica, which does not back propagate along the main shaft.

The spatial distribution of energy accumulation associated with longitudinal shear is different from that arising from the transverse frustration mode. The two deformation modes can therefore favor different cross-sectional shapes (referred to as “domains” in modeling). To demonstrate this effect, we first defined a shape parameter $s$ to interpolate smoothly between a regular hexagonal ($s = 0$) and a triangular ($s = 1$) domain with equal areas (Fig. 5a). We then numerically calculated the total elastic energy per unit length, $E$, at varying domain shapes, $s$, and at various distances from the base of the filament, for example for $L$ = 0 mm and 4 mm (Fig. 5b and 5c, respectively). This analysis shows that the elastic energy associated with the transverse response, $E_T$, favors a triangular domain (Fig. 5b), while the elastic energy associated with the longitudinal shear, $E_L$, favors a hexagonal one (Fig. 5c). The preferred cross-sectional habit is therefore determined by the balance between these two energy contributions according to the developed grand potential per unit length:

$$E = A^2\Omega^2[\, e_T(s) + \omega(L,\Omega)\, e_L(s)] - \mu\, A + B.C.,$$

where $e_T$ and $e_L$ are the transverse and longitudinal elastic energy components, respectively, that depend on the shape parameter and elastic constants only, $\omega(L,\Omega) \propto \Omega^2 L^2$ accounts for the increase in magnitude of the shear deformation with $L$, $A$ denotes the cross sectional area, $\mu$ is the chemical potential per unit area, and *B.C.* stands for lower order boundary corrections (see Supplementary section 13 for the full energy).

The magnitude of the energy associated with shear deformations increases quadratically with $L$, while the transverse deformation remains approximately invariant (Supplementary Section 13). Thus, at small $L$, the transverse contribution dominates and favors a triangular cross section. As the filament elongates, the longitudinal shear contribution progressively increases and shifts the energetic minimum toward a hexagonal cross section. By repeating these calculations at increasing $L$ values and following the energetic minima, we can plot the trajectory of habit change along the filament (Fig. 5d and 5e). Finally, by allowing the area of the domain to vary as well, we demonstrate that the model does not only alter the predicted shape transformation, but also that increasing $L$ favors a gradual decrease in domain area (Fig. 5f).

Overall, the model predicts that the filament cross-section starts as a triangle and remains as such up to a certain length, after which it gradually morphs into a regular hexagon, while the preferred area diminishes (Fig. 5g). Thus, the same accumulation of longitudinal frustration that changes the shape also tapers the crystal. The length scale of this habit transformation is inversely proportional to the twist rate and to the square root of the shear-to-transverse stiffness ratio. Notably, using the measured twist rate, the predicted typical length for habit change is on the order of a millimeter, which is comparable to the length of the studied filaments in *S. ponderosus* (Fig. 1c). This morphogenetic mechanism is robust across a plausible range of mechanical stiffness ratios and tilt–stretch coupling coefficients (Supplementary Section 13.4).

## Conclusions

Here, we demonstrate how geometric frustration in macromolecular crystals can translate from a molecular-scale misfit into a mechanism controlling crystal morphogenesis. We show that the silicatein crystals forming the axial filaments of demosponge spicules exhibit a longitudinal twist across different species and directly resolve the associated internal strain distribution in the filaments of the branched spicules in *S. ponderosus* using BCDI. The measured strains are highly structured, extend across the entire crystal cross section, and are substantially larger than those expected from a conventional elastic response to the measured twist. These observations provide direct measurement of the occurrence and mechanical manifestation of geometric frustration in a macromolecular crystal and establish BCDI as an approach for spatially resolved strain mapping in protein crystalline assemblies.

Importantly, the consequences of this frustration extend beyond the internal mechanical state of the crystal. By combining the experimentally measured strain fields with modeling, we developed a mechanical model that considers linear orientation-dependent coupling between the protein packing and strain. The model reproduces the magnitude and spatial organization of the measured strain. It further predicts that while accumulating along the growing crystal, this frustration progressively changes the energetically preferred crystal habit, reproducing the experimentally observed transition from a triangular to a hexagonal cross section and the accompanying change in filament diameter. Thus, we suggest that, in this system, geometric frustration emerges not as an unfavorable consequence of the incompatibility between competing tendencies, but serves as a driving force for morphogenesis and shape selection across multiple scales exceeding those of the individual protein.

We further hypothesize, that the ultimate consequence of this morphogenetic potential is the branching of the silicatein crystal itself. Width limitation and bifurcation are characteristic routes by which frustrated filamentary assemblies can reduce accumulated elastic energy, and the habit transformation described here occurs directly before the branching region of the axial filament. We therefore postulate that branching represents a subsequent response to the same accumulating geometric frustration. Establishing this connection experimentally would provide the next step toward demonstrating how a local incompatibility within a protein crystal can propagate across scales to control not only crystal habit, but ultimately the formation of the complex and highly symmetric branched protein architecture in demosponges, and in turn, of the entire skeletal mineral network it templates.

## Data availability

Unprocessed BCDI measurements are available in https://doi.org/10.15151/esrf-dc-2439293218 (experiment IH-HC-3922). Unprocessed holo-tomography measurements are available in https://doi.org/10.15151/ESRF-ES-964153913 (experiment SC-5302). Other data shown in this paper are available from the authors upon reasonable request.

## Acknowledgements

I.Z. and E.E. acknowledge the financial support provided by Deutsche Forschungsgemeinschaft (DFG) through grant 525814459. We thank the ESRF for provision of beam time for experiments SC-4899 (ID13), SC-5302 (ID16a), and IH-HC-3922 and LS-3232 (ID01). We thank Dr. Peter Cloetens and Dr. Tobias Schülli for provision of in-house beamtime on ID16a and ID01, at the ESRF, respectively. We thank Alexander Tahn from Dresden Center for Nanoanalysis (DCN) at TU Dresden for support with TEM sample preparation.

## Author contributions

A.J.S. performed all data collection in this work. S.M. performed the mechanical modeling. E.B. performed BCDI data collection and analysis. S.L. performed BCDI data collection. N.C. performed X-ray diffraction data collection and analysis. J.W. provided the samples and his expertise in sponge biology. D.K. performed tomography data collection and analysis. D.P. performed transmission electron microscopy data acquisition. E.E. performed the mechanical modelling. I.Z. performed data collection in this work. E.E. and I.Z. designed the study and wrote the manuscript with significant contribution from all co-authors.

## Competing interests

The authors declare that they have no competing interests.

# Figures

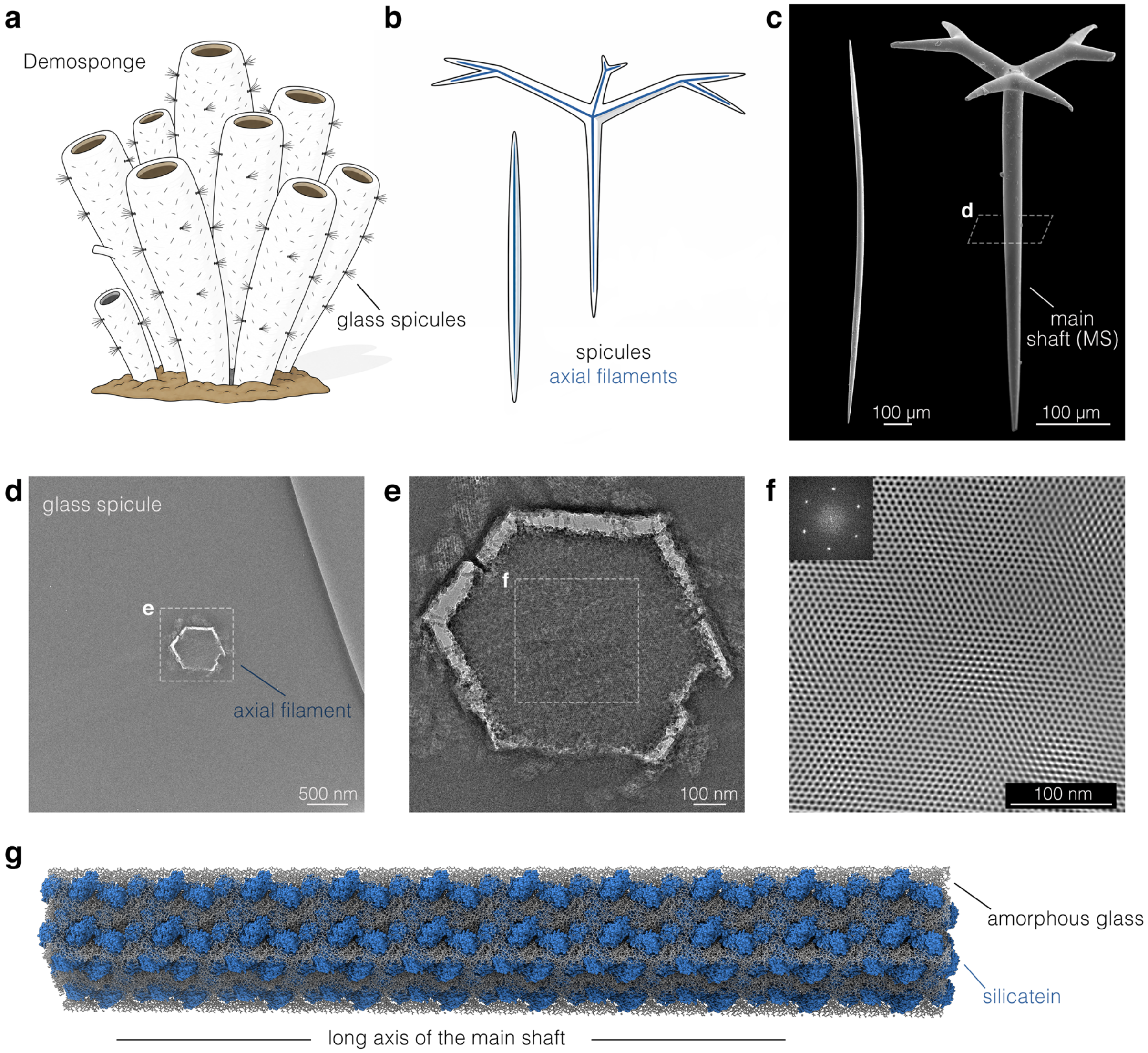

**Figure 1: Silica-silicatein crystalline superlattice in the axial filament of demosponge spicules.** (**a**) A schematic representation of a tubular demosponge. The siliceous spicules are spread around the body. (**b**) Schematic representation of a needle-like and a branched dichotriaene spicule harboring an axial filament (denoted in blue). (**c**) Scanning electron microscopy images of a needle-like spicule and a branched dichotriaene spicule from the sponge *S. ponderosus*. (**d**) Transmission electron microscopy (TEM) image of a Focused Ion Beam (FIB) milled section through the main shaft of the dichotriaene spicule, as depicted in (c), showing the hexagonally shaped axial filament surrounded by amorphous glass. (**e**) High resolution TEM image of the axial filament from (d), showing the crystalline nature of the filament. (**f**) Fourier filtered section of the TEM image in (e), showing the highly ordered crystalline nature of the filament. The insert shows the Fourier transform of the section in (e) used to filter the image. (**g**) Schematic representation of the axial filament demonstrating the hybrid and highly ordered nature of the filament. Here, the silicateins are colored in blue and the complementary silica is in grey.

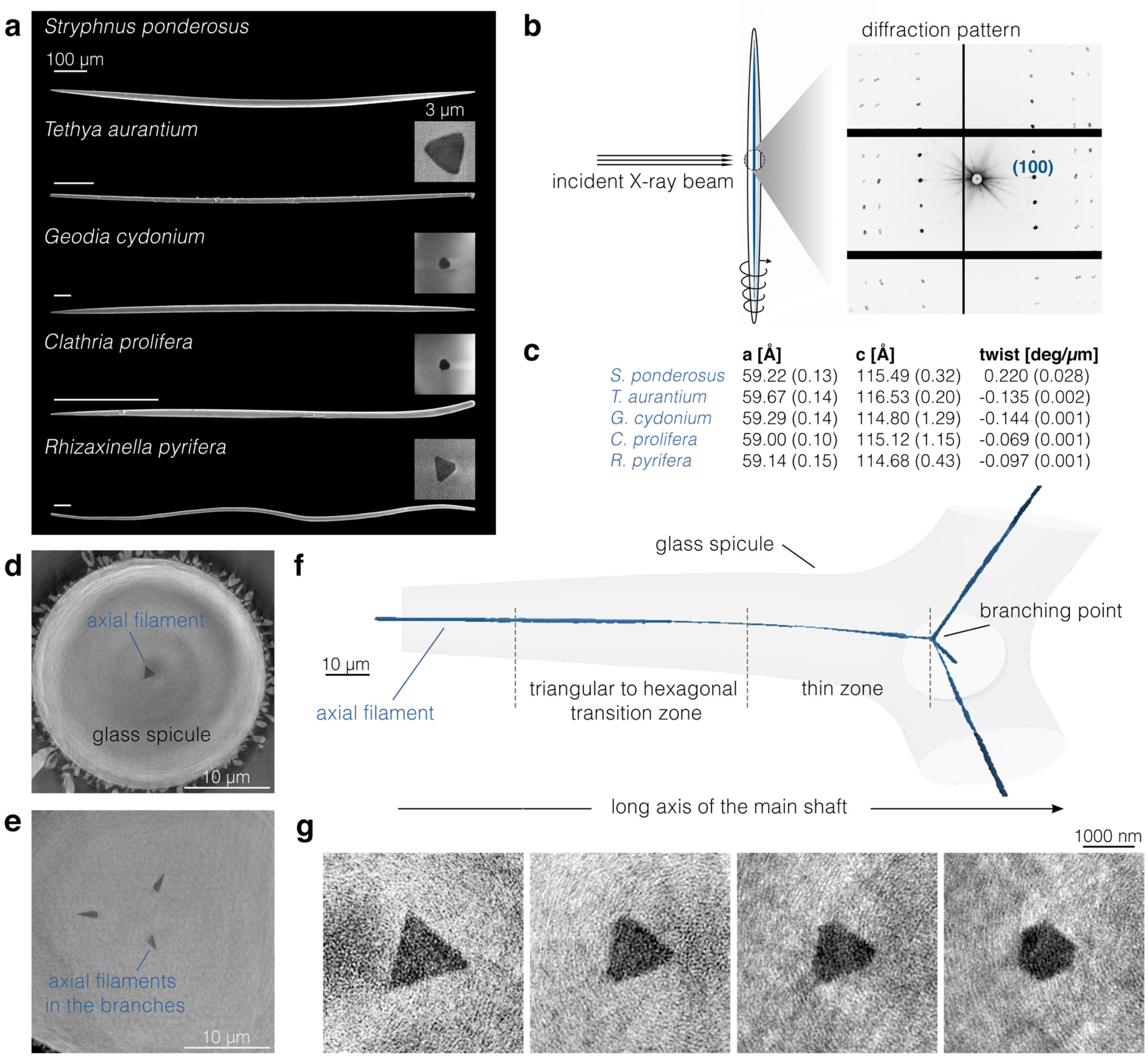

**c**

| | a [Å] | c [Å] | twist [deg/µm] |
|---|---|---|---|
| *S. ponderosus* | 59.22 (0.13) | 115.49 (0.32) | 0.220 (0.028) |
| *T. aurantium* | 59.67 (0.14) | 116.53 (0.20) | -0.135 (0.002) |
| *G. cydonium* | 59.29 (0.14) | 114.80 (1.29) | -0.144 (0.001) |
| *C. prolifera* | 59.00 (0.10) | 115.12 (1.15) | -0.069 (0.001) |
| *R. pyrifera* | 59.14 (0.15) | 114.68 (0.43) | -0.097 (0.001) |

**Figure 2: Crystallography and morphology of axial filaments.** (**a**) Needle-like spicules from five demosponge species: *S. ponderosus*, *T. aurantium*, *G. cydonium*, *C. prolifera* and *R. pyrifera*. Inserts show scanning electron microscopy images of the axial filaments in the spicules sectioned by FIB. (**b**) Schematic representation of an X-ray diffraction experiment and a representative diffraction pattern from *S. ponderosus* highlighting the (100) diffraction spot used in further experiments. (**c**) Summary of lattice parameters and twist rates in the filaments of needle-like spicules in the five measured species. For *S. ponderosus* an average value of twist rate taken from nine spicules is reported. (**d**) and (**e**) Cross-sections from near-field ptychographic X-ray computed tomography (NFPXCT) in cryogenic conditions through the main shaft (MS) and the branched part of the dichotriaene spicule from the sponge *S. ponderosus* extracted perpendicular to the long axis of MS, respectively. (**f**) 3D rendering of the entire segmented holographic X-ray computed tomography (HXCT) reconstruction from the branched part of the dichotriaene spicule from the sponge *S. ponderosus*. (**g**) Magnified cross-sections from NFPXCT in cryogenic conditions through the MS of the dichotriaene spicule extracted perpendicular to the long axis of MS at a transition zone from triangular to hexagonal crystal habit (from left to right).

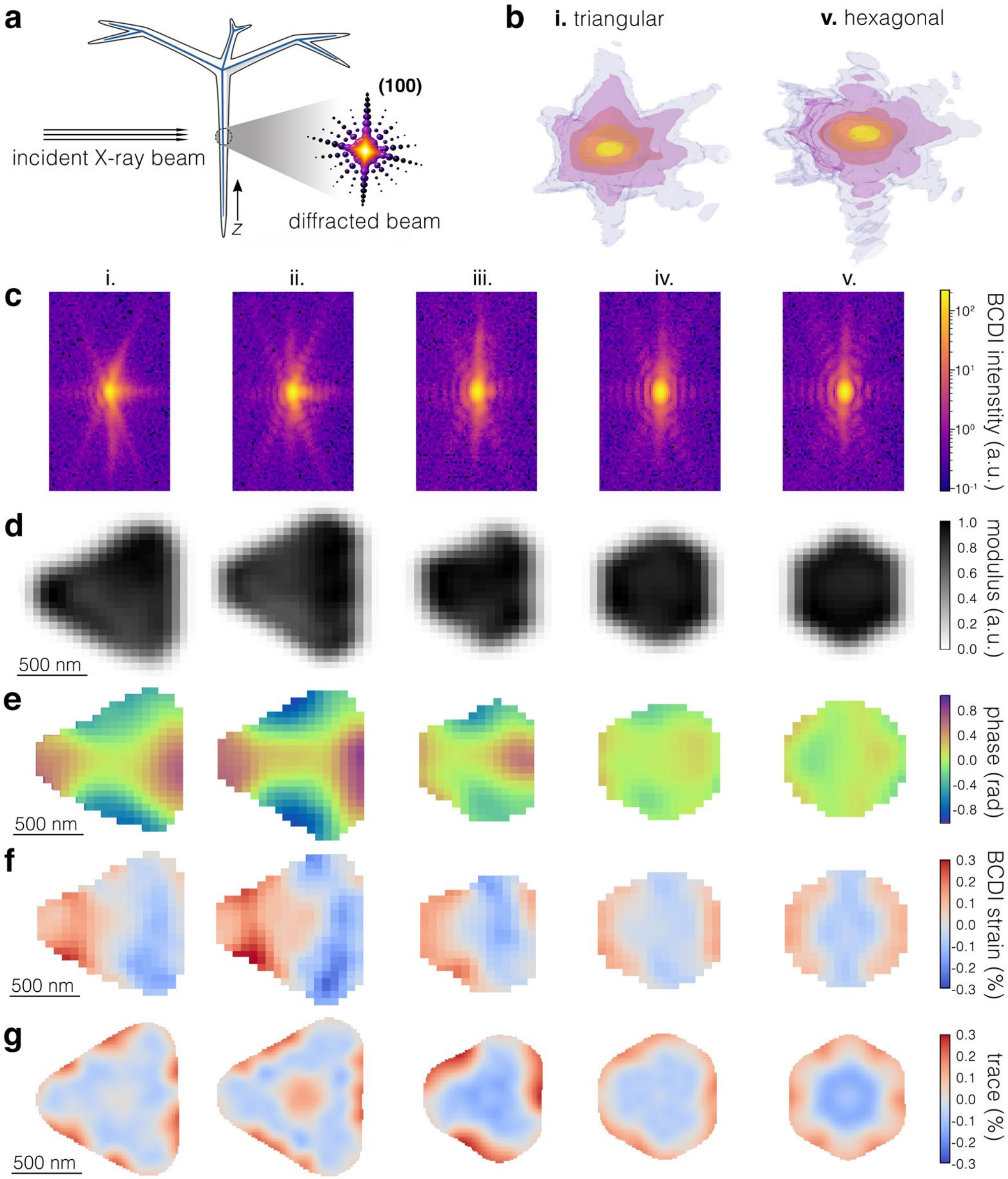

**Figure 3: BCDI measurements at the triangular to hexagonal habit transition along the axial filament in the main shaft of *S. ponderosus* dichotriaenes.** (**a**) Schematic representation of a Bragg Coherent Diffraction Imaging (BCDI) experimental setup using the strong (100) diffraction peak for data collection. (**b**) Representative three-dimensional reconstruction of the (100) diffraction peak taken at the triangular (i) and the hexagonal (v) cross-sections of the filament. (**c**) 2D projection of the (100) diffraction peak at five representative consecutive locations along the axial filament (i.-v.) when transitioning from the triangular (i.) to hexagonal (v.) habit, from left to right, respectively, taken approximately every 10 µm. (**d**) and (**e**) BCDI amplitude and phase maps, reflecting the local electron density and the projection of the lattice displacement field onto the (100) direction, respectively, at consecutive locations along the filament as in (c). (**f**) BCDI reconstruction of the strain field projected onto the reciprocal lattice vector corresponding to the (100) reflection, calculated from phase maps in (e) across the same representative five consecutive cross-sections along the axial filament (i.-v.). (**g**) Local trace of the strain tensor calculated by applying crystallographic-symmetry considerations on BCDI strain maps in (f).

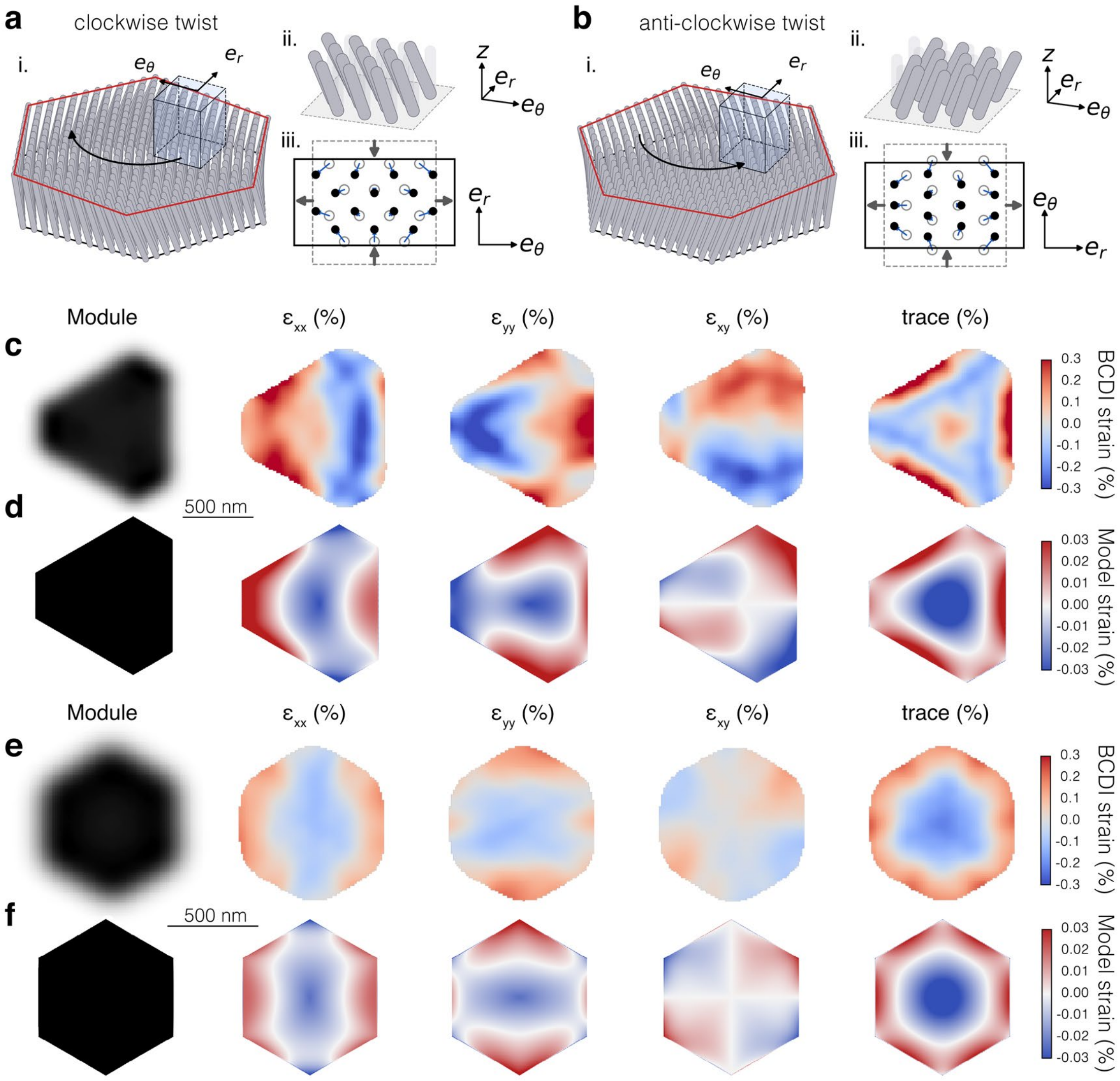

**Figure 4: Comparison of BCDI measurements with numeric strain fields resulting from the tilt-stretch coupling model.** (**a**) and (**b**) Schematic representation of the tilt-stretch coupling model for clockwise and anti-clockwise twists, respectively: (i) whole cross-sections with grey cylinders marking the local tangent direction of protein columns within the filament; (ii) enlarged boxed regions with faded non-tilted protein columns in the background; and (iii) resulting displacements with open circles and dashed outline marking the unstrained positions of protein columns and filled circles and solid outline marking the strained ones. (**c**) and (**d**) BCDI measurements and the numeric model at a pseudo-triangular cross-section, respectively. (**e**) and (**f**) BCDI measurements and the numeric model at a hexagonal cross-section, respectively. Complete 2D tensors in (c) and (e) were calculated by applying crystallographic-symmetry considerations on BCDI strain maps. Note the different length scale bars in (c) and (d) vs. (e) and (f).

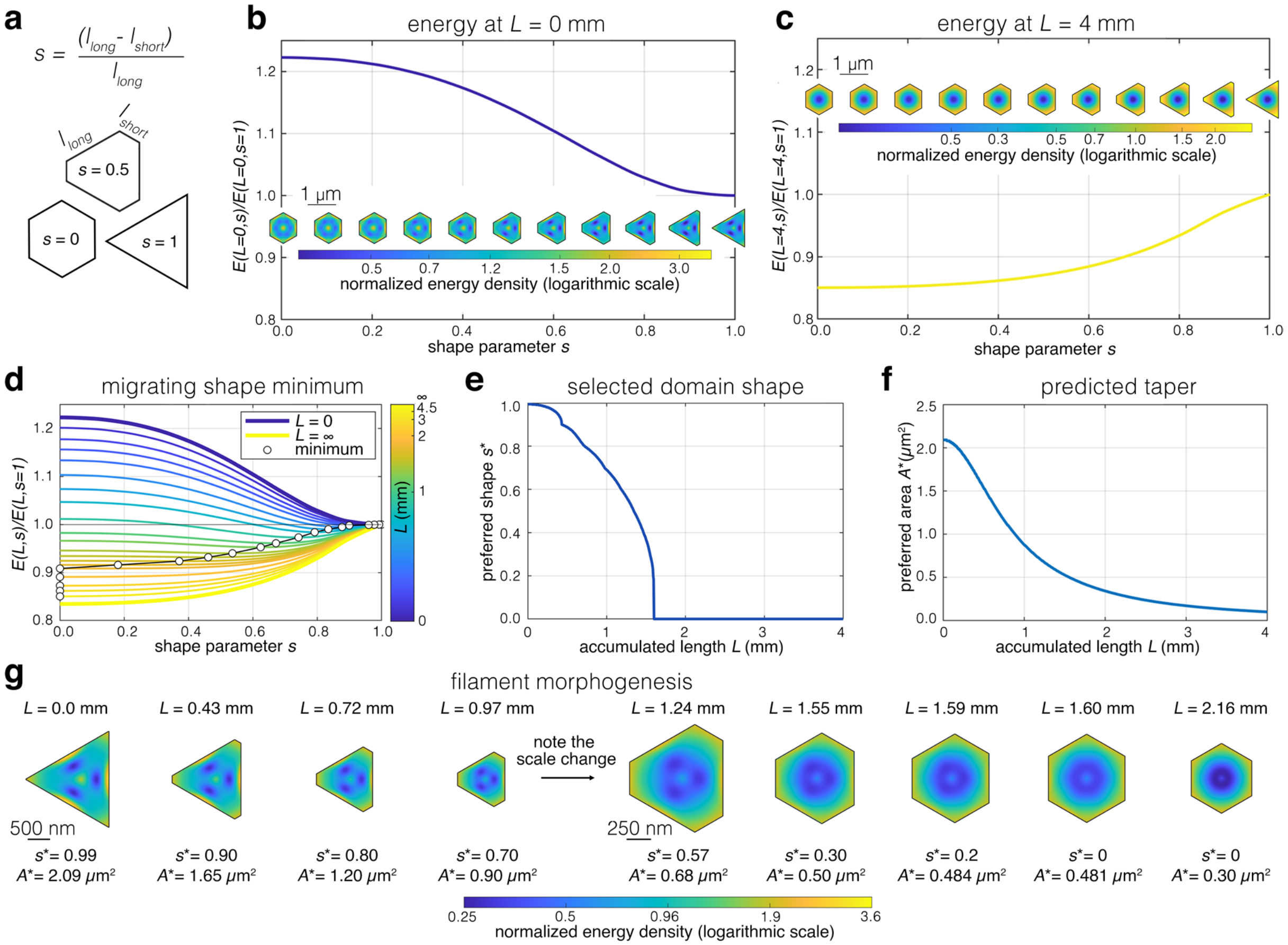

**Figure 5: Model of the evolving cross section habit.** (**a**) Schematic definition of the shape parameter $s$. (**b**) and (**c**) Total elastic energy as a function of shape parameter, $s$, normalized by the total energy of a triangular domain at $L = 0$ and $L = 4$ mm, respectively, demonstrating preference for a triangular and hexagonal cross-section, respectively. The inserts show the energy density across a continuous family of domains, from the regular hexagon ($s = 0$) to the triangle ($s = 1$), with equal areas. (**d**) The competition between the two modes of frustration, transverse and longitudinal: total elastic energy normalized by that of a triangular domain at different lengths of the filament, $L$, represented by different colors and demonstrating the trajectory of the energetic minimum (circles) that migrates with $L$. (**e**) Selected shape, $s^*$, along the length of the filament, $L$. The line represents the free-area minimization for area fixed at its $L = 0$ value. (**f**) Predicted taper of the filament as the filament extends in length, $L$. (**g**) Full lattice minimizations of nine selected states along the trajectory (upper labels: accumulated growth length; lower labels: selected shape, $s^*$, and area, $A^*$), rendered on a single color scale normalized by the trajectory-wide mean energy density. Note that due to tapering of the filament the scale-bar is not constant.

# Supplementary Materials: Geometric frustration as a morphogenetic mechanism of protein crystals in demosponges

A. J. Samuel[1,†], S. Meiri[2,†], E. Bellec[3,†], S. Leake[3], N. Charpentier[3], J. C. Weaver[4], D. Karpov[5], D. Pohl[6], E. Efrati[2], and I. Zlotnikov[1]

[1] *B CUBE - Center for Molecular Bioengineering, TU Dresden, 01307 Dresden, Germany*

[2] *Department of Physics of Complex Systems, Weizmann Institute, 76100 Rehovot, Israel*

[3] *ESRF, The European Synchrotron, 38000 Grenoble, France*

[4] *Department of Materials Science and Engineering, Department of Design Tech, Cornell University, 14853 Ithaca, NY, USA*

[5] *Université Grenoble Alpes, CEA, IRIG, MEM, NRX, 38054 Grenoble, France*

[6] *Dresden Center for Nanoanalysis (DCN), cfaed, TU Dresden, 01062 Dresden, Germany*

[†] *These authors contributed equally to this work.*

E-mail: igor.zlotnikov@tu-dresden.de;efi.efrati@weizmann.ac.il

# Supplementary Section 1: Materials and Methods

## 1.1 Sample preparation

Sponge segments of *S. ponderosus*, *T. aurantium*, *G. cydonium*, *C. prolifera* and *R. pyrifera* were kindly provided by Prof. Emeritus Jean Vacelet (IMBE, Aix-Marseille Université, Marseille, France) from his collection. The specimens were fixed in 10% neutral formalin for 2 days and then preserved in 90% ethanol. To extract the spicules, sections of the sponges were treated with a 5% (v/v) sodium hypochlorite solution until all organic material surrounding the spicules was removed. The residual material containing the spicules was then rinsed five times with Milli-Q water, followed by two rinses with 95% ethanol, and finally air-dried.

## 1.2 Electron microscopy

Intact and sectioned spicules were imaged using a Scios Dual Beam FIB/SEM (FEI/Thermo Fisher) Scanning Electron Microscope (SEM) in high vacuum conditions at 5 kV and 50 pA. Prior to imaging, the samples were sputter coated with approximately 5 nm of Pt/Pd. Sections of the spicules were prepared using the same Focused Ion Beam (FIB) microscope.

Lamellas for Transmission Electron Microscopy (TEM) imaging were prepared using the FIB milling technique using an FEI Helios 660 dual-beam scanning electron microscope with FIB. To remove residual amorphous and damaged material, low-voltage (900 V) Ar milling was done using the Fischione NanoMill 1040 system. TEM was conducted using a JEOL JEM F200 transmission electron microscope operated at 200 kV acceleration voltage.

## 1.3 X-ray phase-contrast nanotomography

### 1.3.1 Holographic X-ray computed tomography (HXCT)

HXCT data were collected on beamline ID16A of the ESRF[1] using 17.1 keV X-rays. The beam is monochromatized by a multilayer mirror and focused by KB mirrors into a spot roughly 20 nm across. Placing the specimen behind this focus, in the diverging cone, magnifies the projection[2] by $M = (z1 + z2)/z1$, with $z1$ being the focus-sample and $z2$ the specimen-camera separation; the position was chosen for an effective pixel of 40 nm. The specimen was kept at room temperature during acquisition, on a piezo hexapod tracked by capacitive sensors[3] inside a chamber at $10^{-7}$-$10^{-8}$ mbar. The detector combined a Tb-doped LSO scintillator (20 μm, on a 200 μm YbSO substrate), light optics with 9.9× magnification and a XIMEA sCMOS camera (6144 × 6144 pixels). The 1.01 μm effective pixel was binned 3 × 3 to 3.04 μm, giving a field of view of about 80 × 80 $μm^2$. For every ROI, four tomographic scans of 2000 projections each over 180° were taken at different focus-to-sample distances,[4] with 0.2 s exposure per projection. The specimen was shifted by a small random lateral offset at every angle to prevent ring artifacts.[5] For flat-field correction, reference frames were taken with the specimen displaced by 180 μm from the beam, together with dark frames, for each of the propagation distances. The holograms from all distances were rescaled to the magnification of the shortest focus-to-sample distance and registered by cross-correlation. Phase retrieval was done angle by angle in two steps with ESRF in-house code (GNU Octave, ImageJ). A first phase map was obtained with the Paganin method,[6] which treats the specimen as a single homogeneous material, with $\delta/\beta = 349$, the ratio for SiO2 at 17.1 keV calculated from the Henke tables.[7] This map served as the initial guess for a nonlinear conjugate-gradient optimization that refines the phase against the holograms from all four distances. Volumes were then reconstructed from the phase maps by filtered back-projection in Nabu.[8] Because the branched spicule exceeded the field of view, three tomograms (ROI01-ROI03) with mutual overlap were queued in a single unattended run, reconstructed separately and merged into one volume. Neighboring volumes share about 10 μm. The spicule was brought back onto the rotation axis before each acquisition.

### 1.3.2 Near-field ptychographic X-ray computed tomography (NFPXCT)

NFPXCT[9] used the ID16A instrument described above, at the same photon energy. The specimen was transferred and mounted under cryogenic conditions and kept at 110 K during acquisition. Here a single z1 was used, set for an effective pixel of 20 nm and a field of view of about 40 × 40 $μm^2$. For every rotation angle, the specimen was scanned through 16 pseudo-random transverse positions across the structured KB beam,[10] with one 0.2 s frame per position. A tomogram comprised 2000 angles over 180°; an additional random offset of the mean position per angle suppressed ring artifacts.[5] Object and illumination were recovered jointly for every angle with PyNX[11] using 200 difference-map (DM) iterations[12] and then 2000 maximum-likelihood (ML) iterations,[13] and the phase maps were reconstructed into volumes by filtered back-projection in Nabu.[8] Three tomograms with mutual overlap (ROI01-ROI03) were queued in a single unattended run to follow the spicule along its length, then reconstructed separately and merged into one volume. The specimen was raised by 30 μm between tomograms, leaving about 10 μm shared between neighbors, and brought back onto the rotation axis each time.

## 1.4 Bragg Coherent Diffraction Imaging (BCDI)

### 1.4.1 BCDI measurement

The BCDI measurements were performed at a photon energy of 9 keV at the ID01 beamline of the European Synchrotron Radiation Facility. The X-ray beam was focused using four Be compound refractive lenses with a focal distance of 1.48 m. Slits with an aperture of $140 \times 140$ $\mu m^2$ were used, resulting in a focused beam size of approximately 1.4 μm. The transverse coherence lengths upstream of the focusing optics were 135 μm in the horizontal direction and 540 μm in the vertical direction. The sample was mounted on piezoelectric stage positioned on top of a BORA hexapod. The diffracted beam was recorded using a 2D Maxipix photon-counting detector with a pixel size of $55 \times 55$ $\mu m^2$, positioned 1.39 m from the sample. The 100 Bragg reflection was measured by rocking the sample over an angular range of 6° in steps of 0.03°, with an acquisition time of 1 s per point. The total acquisition time for a complete rocking curve was approximately 4 min.

### 1.4.2 Phase retrieval

The detector images were cropped around the Bragg reflection and summed along the detector vertical direction, yielding 2D BCDI data corresponding to the sample horizontal cross-section. Phase retrieval was performed using the PyNX package. The initial support was determined from the autocorrelation of the measured diffraction intensity. For each dataset, the phase-retrieval procedure consisted of 800 HIO iterations followed by 800 RAAR iterations, repeated once, and was combined with a shrink-wrap procedure using a randomly selected support threshold value and a partial-coherence correction. 40 independent reconstructions were generated for each BCDI dataset. The 3 best reconstructions were then selected based on the reconstructed cross-sectional shape and facets, modulus homogeneity, and used for mode decomposition. The resulting reconstructed object was then apodized to reduce possible artifacts. Finally, the strain field was determined from the gradient of the reconstructed phase projected along the Bragg scattering vector.

# Supplementary Section 2: Lattice properties and twist of axial filaments

Scanning X-ray diffraction experiments were performed at the ID13 nano-focus beamline of the European Synchrotron Radiation Facility (ESRF, Grenoble, France). A monochromatic X-ray beam with a wavelength of 0.815685 Å (photon energy $\approx$ 15.2 keV) was focused to a spot size of 200 nm in diameter, and diffraction patterns were recorded with an Eiger4M detector positioned at a sample-to-detector distance of 1400 mm, calibrated prior to the measurements. Lattice properties of the axial filament in needle-like spicules from the five studied sponges: *S. ponderosus*, *T. aurantium*, *G. cydonium*, *C. prolifera*, and *R. pyrifera*, were analyzed. The results are summarized in Sup. Figs. **1**-**5**, respectively.

Each needle-like spicule was mounted with its long axis, which is also aligned with the [001] direction of the crystalline axial filament, perpendicular to the incident beam direction. For spatially resolved measurements, the spicules were raster-scanned employing a $11 \times 9$ grid comprising 99 measurement positions. The scan consisted of 11 rows perpendicular to the long axis of the spicule and 9 columns parallel to it. Using a step size of 0.5 $\mu$m in a row and 5 $\mu$m in a column, diffraction data mapping of an area of $4\ \mu\mathrm{m} \times 50\ \mu\mathrm{m}$ was created. An acquisition time of 0.5 s was used at each measurement position. The complete raster scan was repeated while rotating the spicule around its long axis through a total angular range, $\varphi$, of $6$ degrees, with $0.1$ degrees steps, yielding 60 angular steps and a total of 6,039 diffraction patterns per spicule.

Diffraction peaks recorded at each scan position were indexed using the Kabsch algorithm, which treats indexing as an orientation-fitting problem. From the positions of the detected reflections on the detector, it reconstructs the corresponding scattering vectors in reciprocal space and then determines the crystal orientation matrix that best maps a candidate unit cell onto these observations, thus minimizing the angular misfit between the measured and predicted reflections. In this way, the algorithm simultaneously establishes the orientation of the lattice with respect to the laboratory frame and assigns Miller indices ($hkl$) to each observed reflection. The reflections were repeatedly consistent with a hexagonal unit cell, and the assigned indices formed the basis for both the lattice-parameter refinement and the twist analysis.

The measured $d$-spacings and corresponding Miller indices were fitted to the relationship for a hexagonal lattice:

$$\frac{1}{d^2} = \frac{4}{3}\frac{h^2 + hk + k^2}{a^2} + \frac{l^2}{c^2}, \tag{1}$$

where $a = b$ and $c$ represent the unit-cell parameters. Refinement of lattice parameters was performed using a weighted least-squares approach. Each reflection was weighted according to its maximum intensity, so that stronger and more reliably detected reflections contributed more strongly to the fitted lattice parameters. Positions with an under-determined fit, a large uncertainty or an outlying value were excluded. The remaining positions at each height were averaged to give a single value of a and c (mean ± SD). Finally, the lattice parameters of whole spicule are reported as the median ± robust SD of all heights. Panels **a** and **b** in Sup. Figs.**1**-**5** summarize the lattice-parameter refinement process.

To visualize the crystallographic twist of the filament, two-dimensional real-space intensity maps were generated by cropping a region around the (100) diffraction spot in the complete set of 6,039 diffraction patterns. At each rotation angle, the cropped images were assembled according to their respective scan positions to generate a spatial mosaic of the (100) reflection at each measurement angle. Across the full 6 degrees rotation range, the reflection remained detectable at every angle, but the position of its maximal intensity, the angular position of the zone axis, shifted systematically along the spicule. Panels **c**, **d**, and **e** in Sup. Figs.**1**-**5** depict the mosaic at three consecutive angles, demonstrating the progressive angular shift of the zone axis along the filament.

Finally, to quantify the twist, the position of the intensity maximum was tracked as a function of the rotation angle in every row in the raster scan. The (100) peak intensity distribution at each angle was fitted with a Gaussian to locate its maximum, allowing us to plot this angular position as a function of location along the filament. The relationship is linear and the lattice-twist rate was obtained as the slope, $d\varphi/dz$ (panels **f** and **g** in Sup. Figs. **1**-**5**). A slight diagonal shift of the intensity maxima across the scanned area, arising from a small tilt of the spicule relative to the rotation axis, did not affect the extracted axial displacement. Note that not all positions along the filament were used to calculate the twist rate as in some cases a Gaussian fit to the data was not possible due to insufficient angular range.

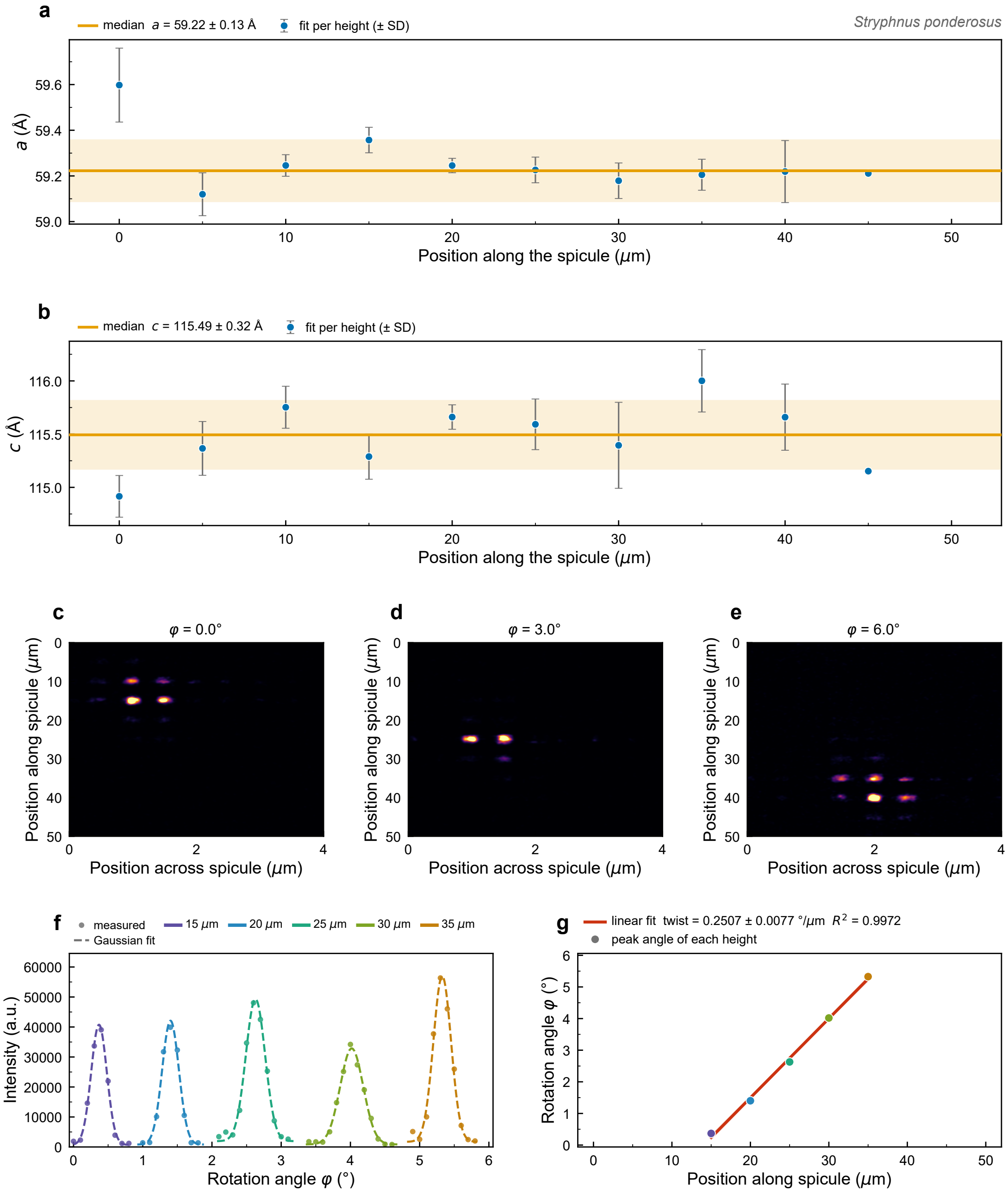

**Sup. Figure 1**: **Lattice parameters refinement and twist of the axial filament in the needle-like spicule from *S. ponderosus*.** **(a, b)** Hexagonal lattice parameters $a$ (= $b$) **(a)** and $c$ **(b)** of the silicatein crystal lattice in the filament as a function of position along the filament. The orange lines are the median, resulting in $a = 59.22 \pm 0.13$ Å **(a)** and $c = 115.49 \pm 0.32$ Å **(b)**. **(c–e)** Diffraction intensity maps of the (100) reflection over the scanned area over the filament at sample rotation angles $\varphi = 0^\circ$ **(c)**, $3^\circ$ **(d)**, and $6^\circ$ **(e)**. The zone axis that satisfies the (100) Bragg condition shifts progressively along the long axis of the spicule with increasing $\varphi$, directly visualizing the lattice twist. **(f)** (100) peak intensity as a function of rotation angle, $\varphi$, at different heights along the filament fitted by a Gaussian. **(g)** A linear fit to the angle of maximum intensity calculated in (**f**) as a function of the position along the filament. The slope provides a twist rate of $0.2507 \pm 0.0077\,^\circ\,\mu\mathrm{m}^{-1}$.

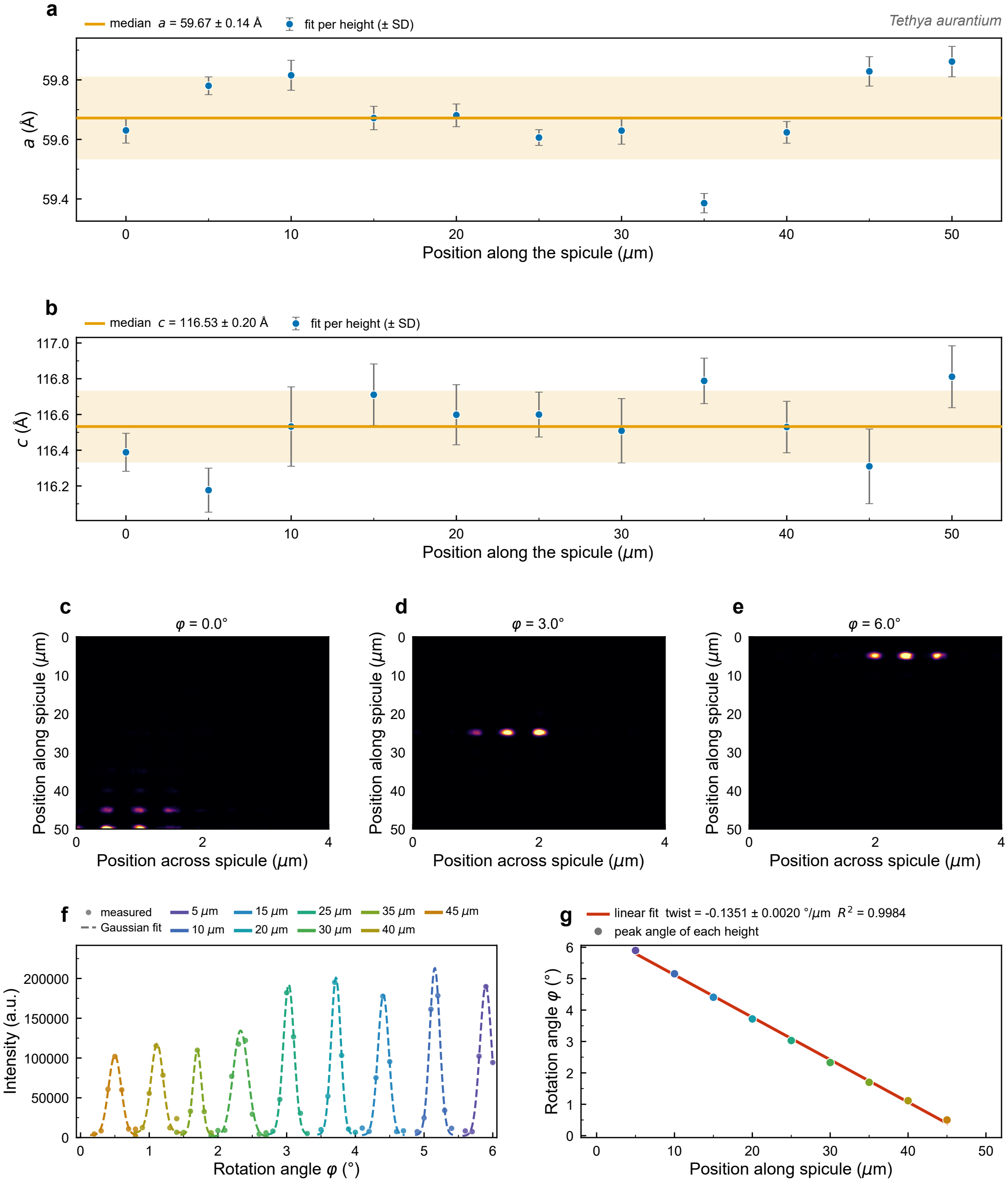

**Sup. Figure 2**: **Lattice parameters refinement and twist of the axial filament in the needle-like spicule from *T. aurantium*.** **(a, b)** Hexagonal lattice parameters $a$ (= $b$) **(a)** and $c$ **(b)** of the silicatein crystal lattice in the filament as a function of position along the filament. The orange lines are the median, resulting in $a = 59.67 \pm 0.14$ Å **(a)** and $c = 116.53 \pm 0.20$ Å **(b)**. **(c–e)** Diffraction intensity maps of the (100) reflection over the scanned area over the filament at sample rotation angles $\varphi = 0^\circ$ **(c)**, $3^\circ$ **(d)**, and $6^\circ$ **(e)**. The zone axis that satisfies the (100) Bragg condition shifts progressively along the long axis of the spicule with increasing $\varphi$, directly visualizing the lattice twist. **(f)** (100) peak intensity as a function of rotation angle, $\varphi$, at different heights along the filament fitted by a Gaussian. **(g)** A linear fit to the angle of maximum intensity calculated in (**f**) as a function of the position along the filament. The slope provides a twist rate of $-0.1351 \pm 0.002\,^\circ\,\mu\mathrm{m}^{-1}$.

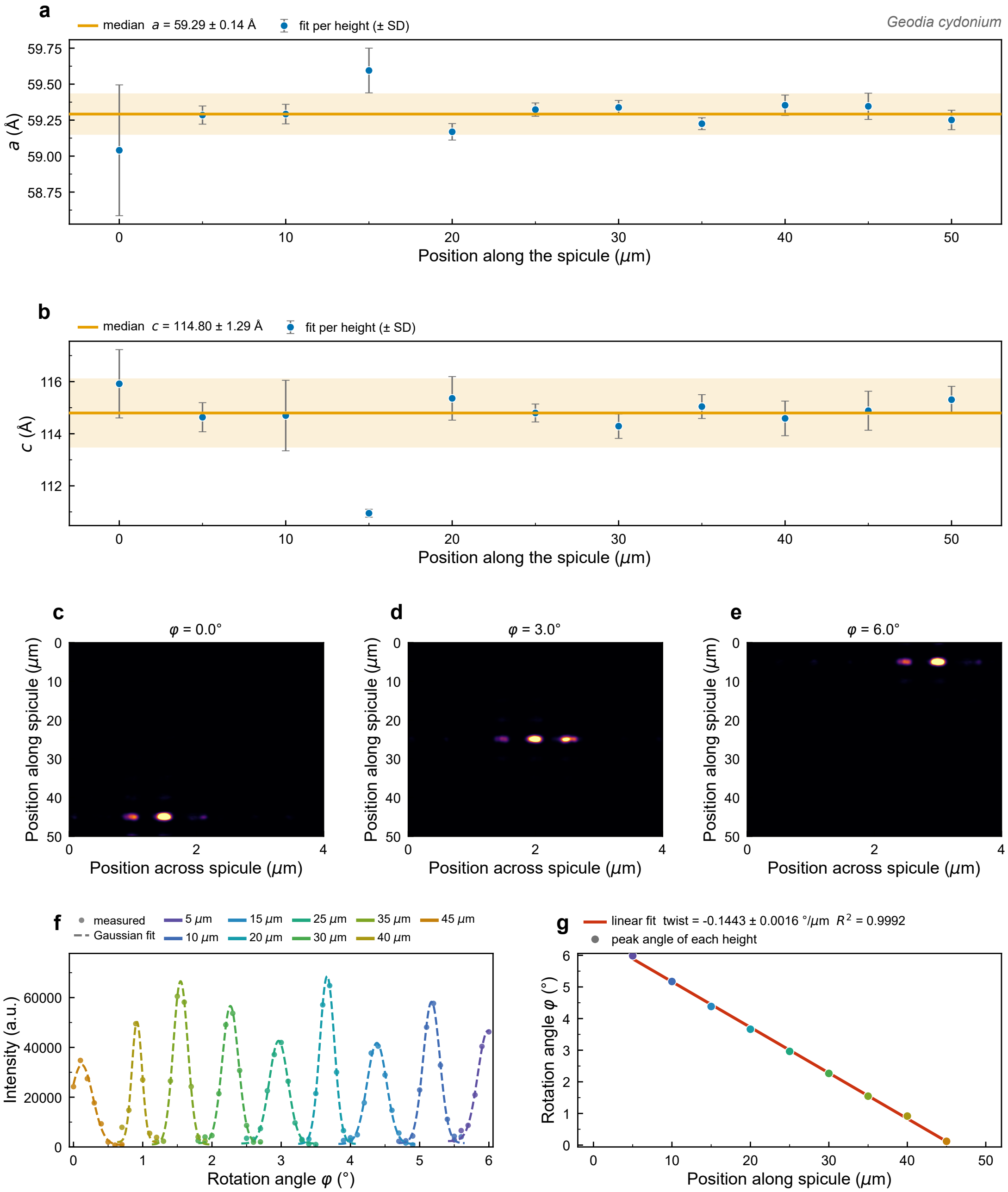

**Sup. Figure 3**: **Lattice parameters refinement and twist of the axial filament in the needle-like spicule from *G. cydonium*.** **(a, b)** Hexagonal lattice parameters $a$ (= $b$) **(a)** and $c$ **(b)** of the silicatein crystal lattice in the filament as a function of position along the filament. The orange lines are the median, resulting in $a = 59.29 \pm 0.14$ Å **(a)** and $c = 114.80 \pm 1.29$ Å **(b)**. **(c–e)** Diffraction intensity maps of the (100) reflection over the scanned area over the filament at sample rotation angles $\varphi = 0^\circ$ **(c)**, $3^\circ$ **(d)**, and $6^\circ$ **(e)**. The zone axis that satisfies the (100) Bragg condition shifts progressively along the long axis of the spicule with increasing $\varphi$, directly visualizing the lattice twist. **(f)** (100) peak intensity as a function of rotation angle, $\varphi$, at different heights along the filament fitted by a Gaussian. **(g)** A linear fit to the angle of maximum intensity calculated in (**f**) as a function of the position along the filament. The slope provides a twist rate of $-0.1443 \pm 0.0016\ ^\circ\,\mu\mathrm{m}^{-1}$.

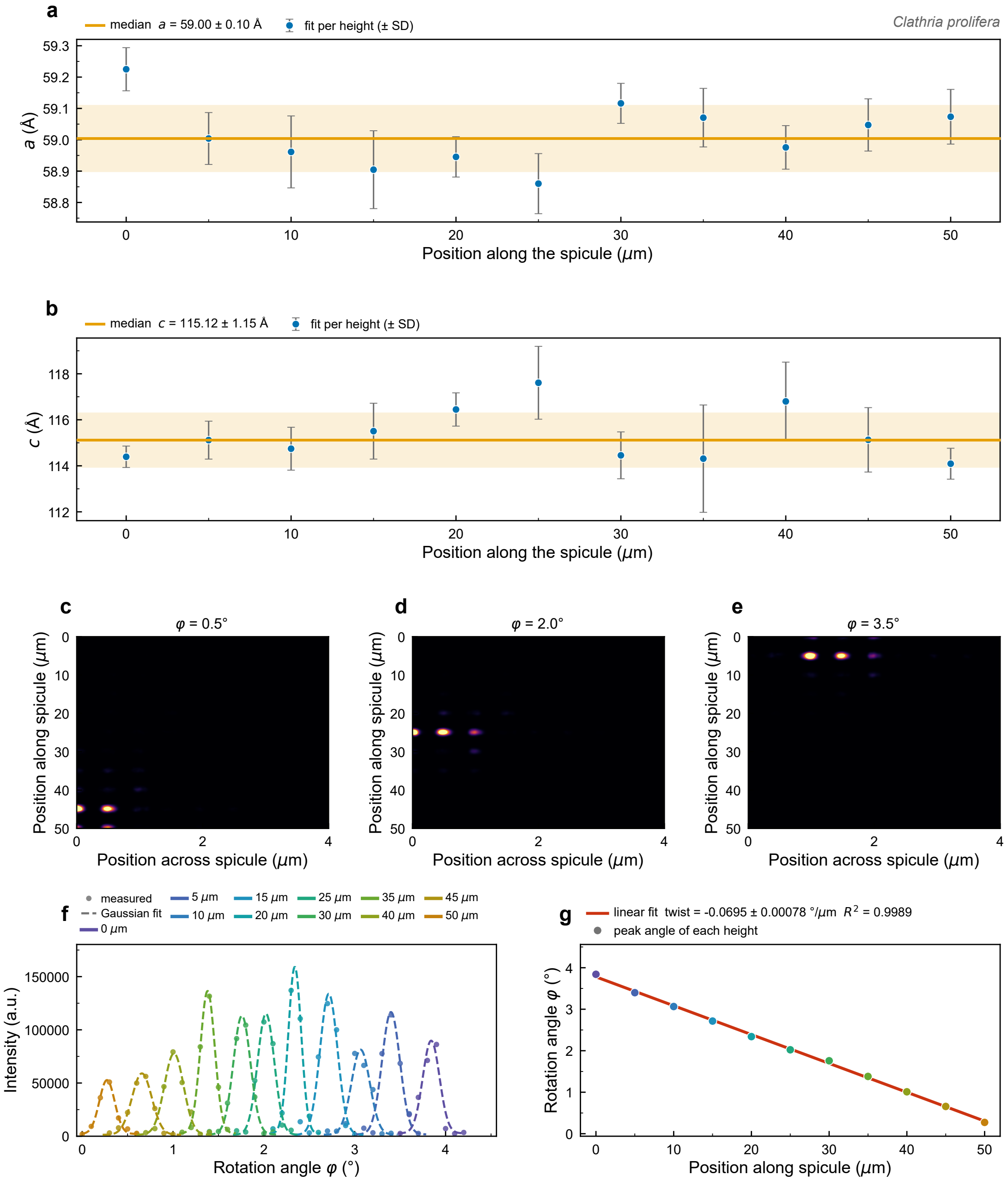

**Sup. Figure 4**: **Lattice parameters refinement and twist of the axial filament in the needle-like spicule from *C. prolifera*.** **(a, b)** Hexagonal lattice parameters $a$ (= $b$) **(a)** and $c$ **(b)** of the silicatein crystal lattice in the filament as a function of position along the filament. The orange lines are the median, resulting in $a = 59.00 \pm 0.10$ Å **(a)** and $c = 115.12 \pm 1.15$ Å **(b)**. **(c–e)** Diffraction intensity maps of the (100) reflection over the scanned area over the filament at sample rotation angles $\varphi = 0.5^\circ$ **(c)**, $2^\circ$ **(d)**, and $3.5^\circ$ **(e)**. The zone axis that satisfies the (100) Bragg condition shifts progressively along the long axis of the spicule with increasing $\varphi$, directly visualizing the lattice twist. **(f)** (100) peak intensity as a function of rotation angle, $\varphi$, at different heights along the filament fitted by a Gaussian. **(g)** A linear fit to the angle of maximum intensity calculated in (**f**) as a function of the position along the filament. The slope provides a twist rate of $-0.0695 \pm 0.00078^\circ\ \mu\mathrm{m}^{-1}$.

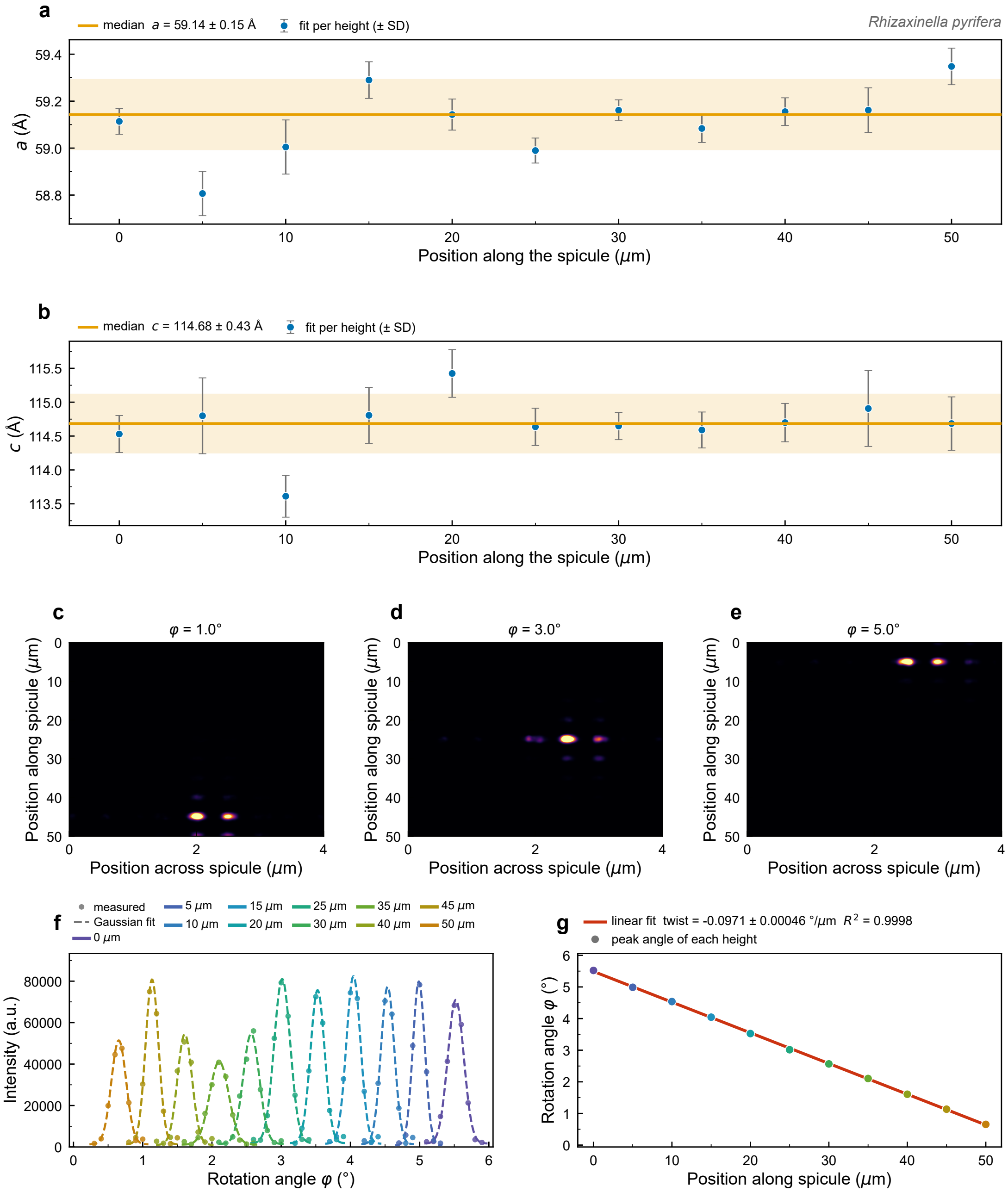

**Sup. Figure 5**: **Lattice parameters refinement and twist of the axial filament in the needle-like spicule from *R. pyrifera*.** **(a, b)** Hexagonal lattice parameters $a$ (= $b$) **(a)** and $c$ **(b)** of the silicatein crystal lattice in the filament as a function of position along the filament. The orange lines are the median, resulting in $a = 59.14 \pm 0.15$ Å **(a)** and $c = 114.68 \pm 0.43$ Å **(b)**. **(c–e)** Diffraction intensity maps of the (100) reflection over the scanned area over the filament at sample rotation angles $\varphi = 1^\circ$ **(c)**, $3^\circ$ **(d)**, and $5^\circ$ **(e)**. The zone axis that satisfies the (100) Bragg condition shifts progressively along the long axis of the spicule with increasing $\varphi$, directly visualizing the lattice twist. **(f)** (100) peak intensity as a function of rotation angle, $\varphi$, at different heights along the filament fitted by a Gaussian. **(g)** A linear fit to the angle of maximum intensity calculated in (**f**) as a function of the position along the filament. The slope provides a twist rate of $-0.0971 \pm 0.000045^\circ\ \mu\mathrm{m}^{-1}$.

# Supplementary Section 3: Twist rate from BCDI dataset

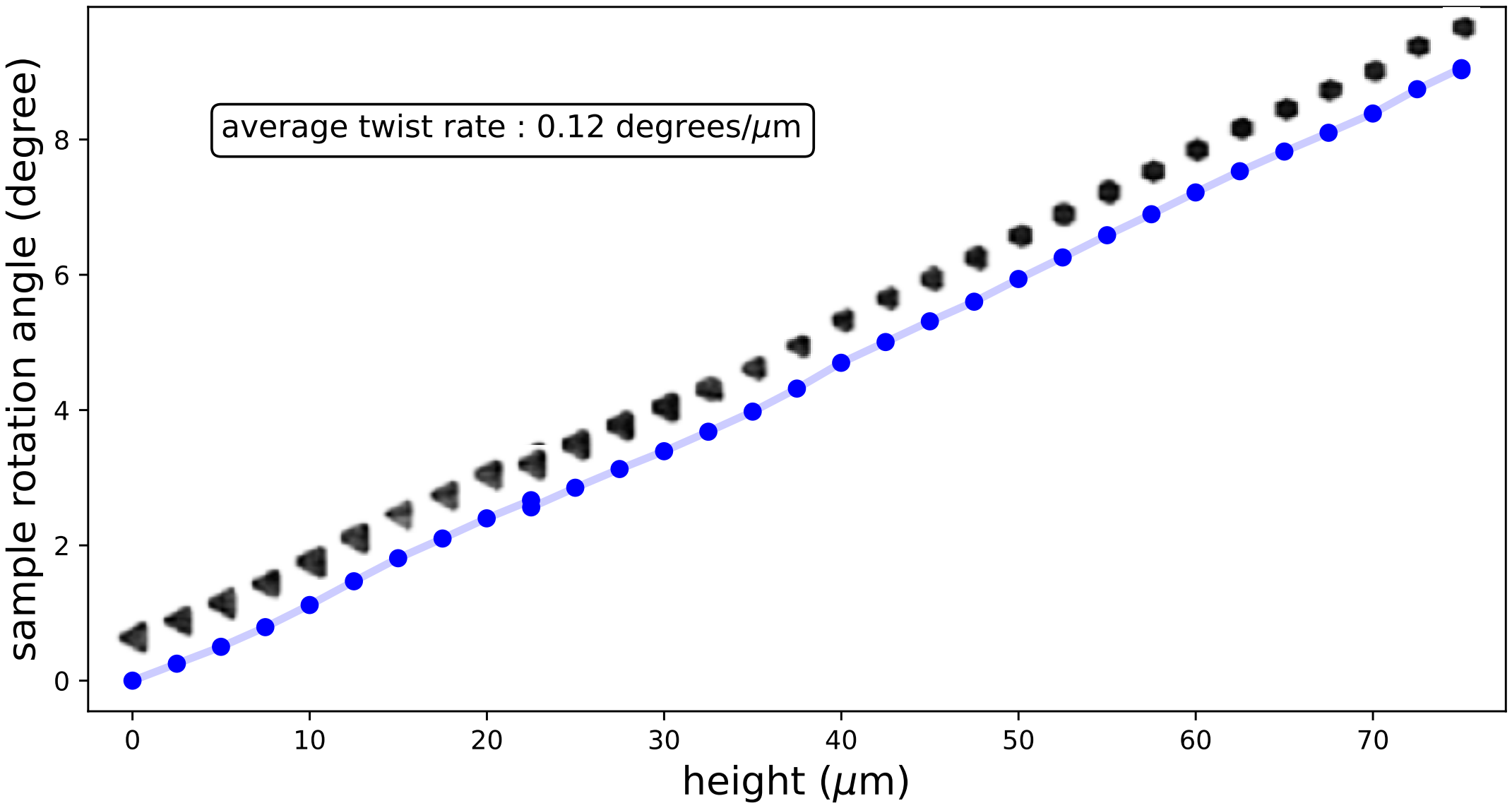

**Sup. Figure 6**: Measured lattice orientation following the Bragg peak angular position at different height. The corresponding BCDI reconstructed object modulus are shown above each point.

Sup. Fig. **6** shows the crystal lattice orientation in the transition region between triangular and hexagonal cross-section shape. This orientation is directly given by the Bragg peak angular position. A constant twist rate of $0.12$ degrees per micrometer is observed in this region.

# Supplementary Section 4: BCDI X-ray irradiation control

In order to test the effect of beam irradiation on our sample, we measured each BCDI dataset twice in order to see the evolution under the beam. Sup. Fig. **7** shows the measured BCDI data and reconstructions for the two scans and compares with the sum of the two. Each scan takes 3 minutes 45 seconds. We can observe the same asymmetric intensity distribution on both scans and no visible destruction of our sample in the second scan. Therefore, no damage effect of the beam is measured in the reconstructed strain. For each reconstruction shown in the main text, the sum of the 2 scans was used.

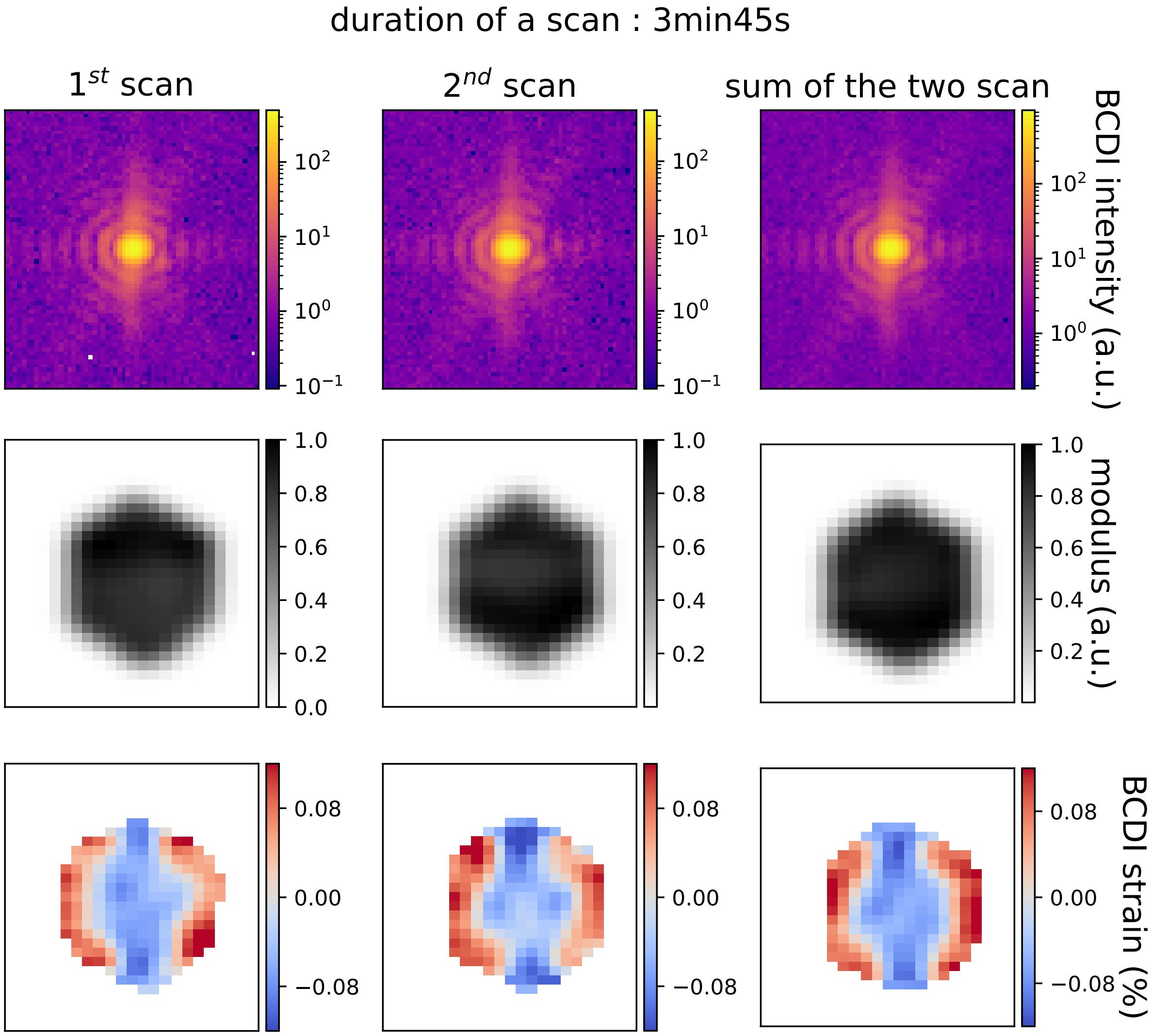

**Sup. Figure 7**: Comparison of 2 BCDI scans on the same region. No irradiation effects are observed.

# Supplementary Section 5: Threefold symmetry compatibility

## 5.1 Fundamental symmetry relation

Let $\vec{u}(\vec{r}) = (u_x(\vec{r}), u_y(\vec{r}))^{\mathsf{T}}$ denote the in-plane displacement field at pixel position $\vec{r} = (x, y)^{\mathsf{T}}$ inside the reconstructed BCDI object. Since the measured (100) Bragg peak lies along $x$, the reconstructed phase $\phi_{\text{BCDI}}$ directly gives the single component

$$u_x(\vec{r}) = -\frac{\phi_{\text{BCDI}}(\vec{r})}{\left|\vec{G}_{100}\right|}, \tag{2}$$

where $\vec{G}_{100}$ is the Bragg peak vector, while $u_y(\vec{r})$ is not directly measured.

We hypothesize that the full vector field is equivariant under the threefold rotation $\mathcal{R} \equiv \mathcal{R}(\theta)$, $\theta = 2\pi/3$,

$$\vec{u}(\mathcal{R}\vec{r}) = \mathcal{R}\,\vec{u}(\vec{r}), \qquad \mathcal{R} = \begin{pmatrix} \cos\theta & \sin\theta \\ -\sin\theta & \cos\theta \end{pmatrix}. \tag{3}$$

The measured field provides three scalars at every position $\vec{r}$, obtained by reading $u_x$ at $\vec{r}$ and at its two rotated images,

$$m_k(\vec{r}) \equiv u_x(\mathcal{R}^k\vec{r}), \qquad k = 0, 1, 2. \tag{4}$$

This definition uses only the measured component and the choice of the rotation center and does not assume any symmetry.

If the field obeys Eq. (3), the displacement at a rotated position is the rotated displacement, $\vec{u}(\mathcal{R}^k\vec{r}) = \mathcal{R}^k\vec{u}(\vec{r})$. Taking the $x$-component of this relation gives

$$m_k(\vec{r}) = \hat{\vec{x}} \cdot \mathcal{R}^k\vec{u}(\vec{r}) = \vec{a}_k \cdot \vec{u}(\vec{r}), \qquad \vec{a}_k = \mathcal{R}^{-k}\hat{\vec{x}} = (\cos(k\theta),\ \sin(k\theta)). \tag{5}$$

Under the threefold hypothesis, the three measured scalars are therefore projections of the single vector $\vec{u}(\vec{r})$ onto the three directions $\vec{a}_k$. The three unit vectors $\vec{a}_0, \vec{a}_1, \vec{a}_2$ point along $0^\circ$, $120^\circ$ and $240^\circ$ and form a Mercedes (tight) frame,

$$\sum_{k=0}^{2} \vec{a}_k = \mathbf{0}, \qquad \sum_{k=0}^{2} \vec{a}_k \vec{a}_k^{\mathsf{T}} = \frac{3}{2}\,\mathbf{I}. \tag{6}$$

### 5.2 Symmetrized reconstruction as a least-squares fit

For measured data, Eq. (5) is a set of three equations for the two unknowns $u_x(\vec{r})$ and $u_y(\vec{r})$, and it has an exact solution only if the threefold hypothesis holds. We seek the vector $\vec{u}(\vec{r})$ that best reproduces the three measured projections $m_k$ in the least-mean-squares sense,

$$\vec{u}(\vec{r}) = \underset{\vec{v}}{\arg\min} \sum_{k=0}^{2} \left(\vec{a}_k \cdot \vec{v} - m_k\right)^2 . \tag{7}$$

Setting the gradient with respect to $\vec{v}$ to zero gives the normal equations $\left(\sum_k \vec{a}_k \vec{a}_k^{\mathsf{T}}\right) \vec{u} = \sum_k m_k \vec{a}_k$, which by the tight-frame identity (Eq. (6)) inverts immediately to

$$\vec{u}(\vec{r}) = \frac{2}{3} \sum_{k=0}^{2} m_k(\vec{r})\, \vec{a}_k. \tag{8}$$

Explicitly,

$$u_x(\vec{r}) = \frac{1}{3}\Big(2m_0 - m_1 - m_2\Big), \qquad u_y(\vec{r}) = \frac{1}{\sqrt{3}}\Big(m_1 - m_2\Big). \tag{9}$$

All three measured values enter symmetrically: $u_y$ is built from the two off-axis samples with equal and opposite weight, and $u_x$ weights the on-axis sample twice relative to (minus) each of the other two. No single rotated copy is privileged, and Eq. (9) is the unique symmetric resolution of the over-determined system (5) for any measured $(m_0, m_1, m_2)$, whether or not the threefold hypothesis holds exactly.

$(m_0, m_1, m_2)$ along with $(u_x, u_y)$ are shown in Sup. Fig. **8**. $m_0$ corresponds to the negative of the reconstructed object phase shown in Figure 3 of the main text. We interpolated this displacement field before rotations in order to avoid grid artifacts.

In Sup. Fig. **9** we compare the measured displacement field $m_0$ with the processed threefold symmetric field $u_x$ for our measured data ($1^{st}$ column) and for a random field ($2^{nd}$ column). One can observe on the measured displacement field that the threefold symmetric $u_x$ is almost identical to $m_0$ which shows the compatibility of the threefold hypothesis with the measured BCDI reconstruction. However this is not the case for a random field where $u_x$ is quite different from $m_0$.

### 5.3 Residual and normalized credibility measure

Without any symmetry assumption, the three scalars $m_0$, $m_1$ and $m_2$ are values of the measured field at three different positions and are independent of each other. Under the threefold hypothesis they

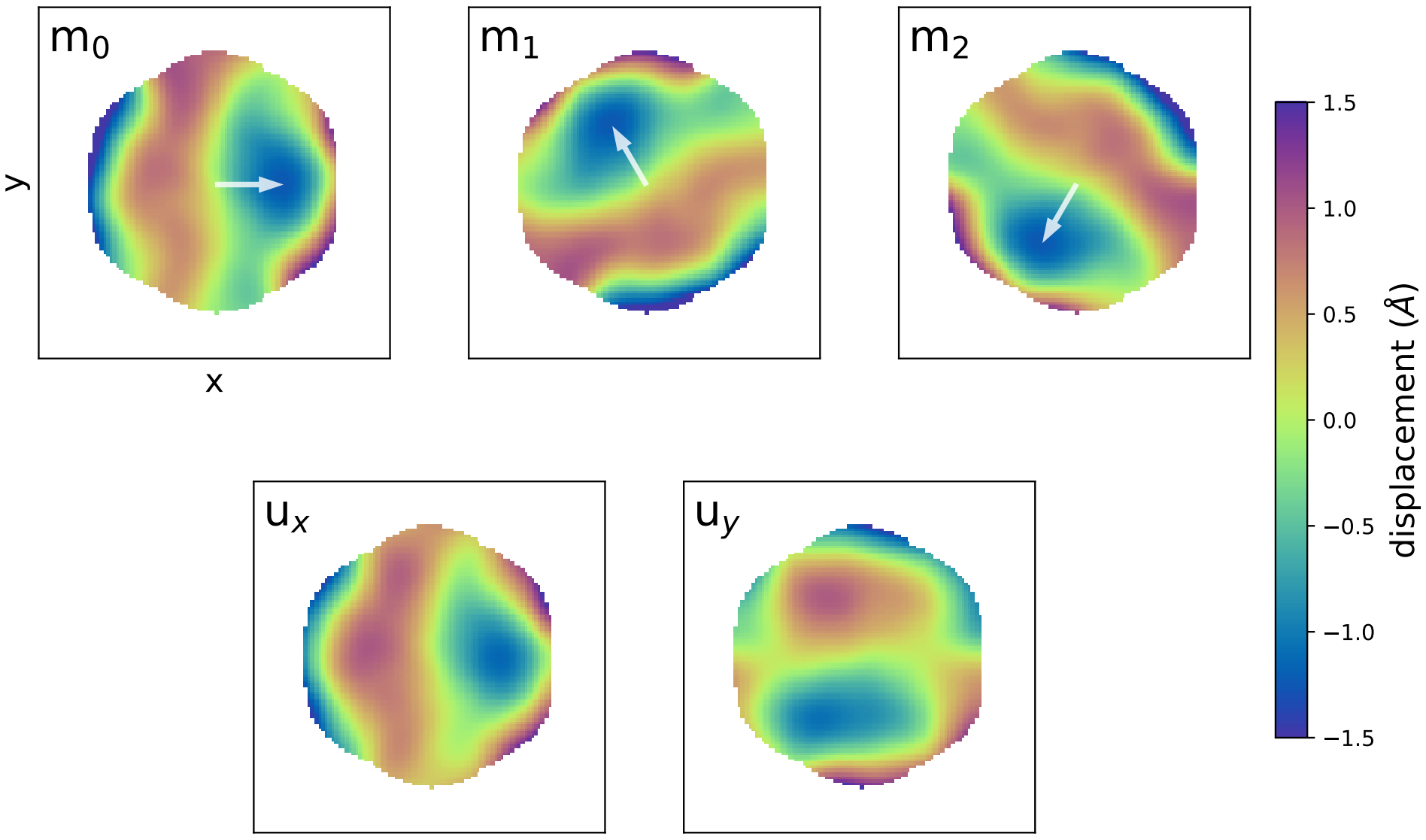

**Sup. Figure 8**: $1^{st}$ row : rotated BCDI reconstructed displacement field following Eq. 4. The white arrows show the direction of $a_k$ in Eq. 5 along $0°$, $120°$ and $240°$. $2^{nd}$ row : threefold symmetric displacement fields from Eq. 9.

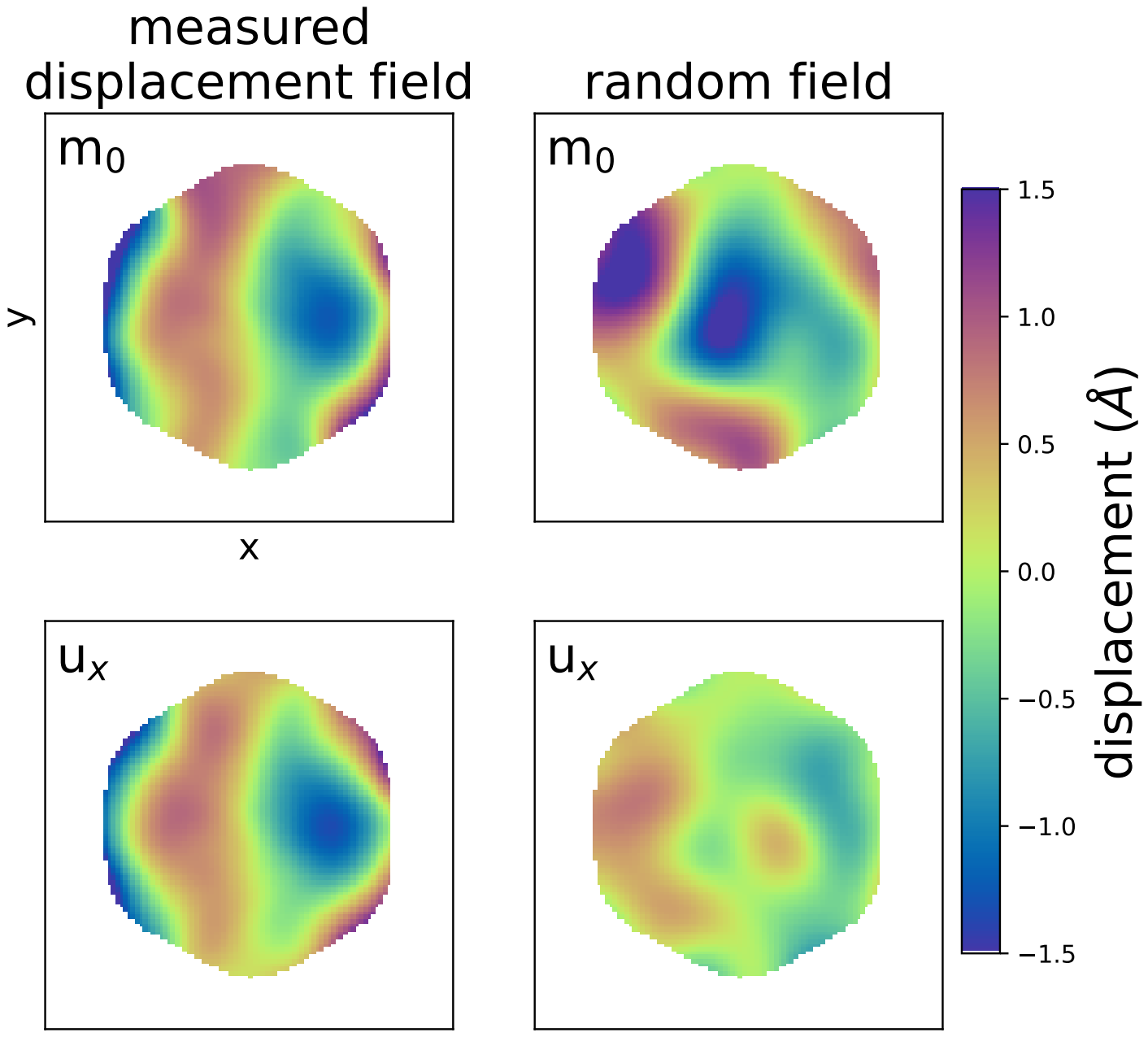

**Sup. Figure 9**: Comparison between $m_0$ ($1^{st}$ row) and the threefold symmetric $u_x$ ($2^{nd}$ row) for the measured BCDI displacement field ($1^{st}$ column) and a random field ($2^{nd}$ column).

are all determined by the two components of $\vec{u}(\vec{r})$ through Eq. (5). Three numbers determined by two unknowns must obey one linear relation. Since $\sum_k \vec{a}_k = \vec{0}$ (Eq. (6)), this relation is $m_0 + m_1 + m_2 = 0$, and we define the residual as its violation,

$$\Delta(\vec{r}) \equiv m_0(\vec{r}) + m_1(\vec{r}) + m_2(\vec{r}) = u_x(\vec{r}) + u_x(\mathcal{R}\vec{r}) + u_x(\mathcal{R}^2\vec{r}). \tag{10}$$

$\Delta(\vec{r})$ vanishes identically for any field obeying Eq.3. Substituting back, the reconstructed on-axis component satisfies $u_x(\vec{r}) = m_0(\vec{r}) - \Delta(\vec{r})/3$, so the reconstruction reproduces the directly measured $u_x$ exactly when $\Delta = 0$, and departs from it by $\Delta/3$ otherwise, providing a built-in internal consistency check on Eq. (9).

We therefore quantify the incompatibility with threefold symmetry by the fraction of the measured signal carried by the residual,

$$S_3 \equiv \frac{\sum_{\vec{r}} \Delta^2(\vec{r})/3}{\sum_{\vec{r}} \sum_k m_k^2(\vec{r})} \tag{11}$$

where the sums run over the support. $S_3$ is dimensionless and independent of the overall displacement amplitude. It ranges from $S_3 = 0$ for a perfect threefold symmetric field to $S_3 = 1$ for a field that only contains the residual, and $S_3 \approx 1/3$ on average for a field without any symmetry. Two contributions to $u_x$ are fixed by convention and not by the measurement, and both are removed before computing $S_3$. The first is a constant offset. The global phase of the reconstructed object is not determined by phase retrieval, so $u_x$ is defined only up to an additive constant. A constant $c$ is not compatible with Eq. (3), since it contributes $3c$ to $\Delta$, and leaving it in would add an arbitrary amount to $S_3$ while keeping the reconstructed displacement field unchanged. We therefore subtract the mean of $u_x$ over the support, which for a threefold symmetric support is the constant that minimizes $S_3$. The second is a linear ramp, $u_x = \vec{g} \cdot \vec{r}$, which is set by the choice of the reciprocal-space origin. A ramp is compatible with Eq. (3) for any $\vec{g}$, because $\mathbf{I} + \mathcal{R} + \mathcal{R}^2 = 0$ gives $\Delta = 0$. It corresponds to a uniform dilation and a rigid rotation. It does not change the numerator of Eq. (11) but increases the denominator, so leaving it in would lower $S_3$ artificially. The same two removals are applied to every random field.

Real measurements are never exactly threefold symmetric (noise, finite resolution, interpolation), and a smooth displacement field can be close to threefold symmetric by chance. The measured $S_3$ therefore has to be compared with the values reached by displacement fields without any symmetry but with the same smoothness as the measurement. We generated random displacement fields by replacing the reconstructed phase by a Gaussian random field, keeping the reconstructed modulus. The result went through exactly the same processing as the measured data (interpolation, support, rotation center), so that the random fields have the same spatial resolution and the same support as the measurement.

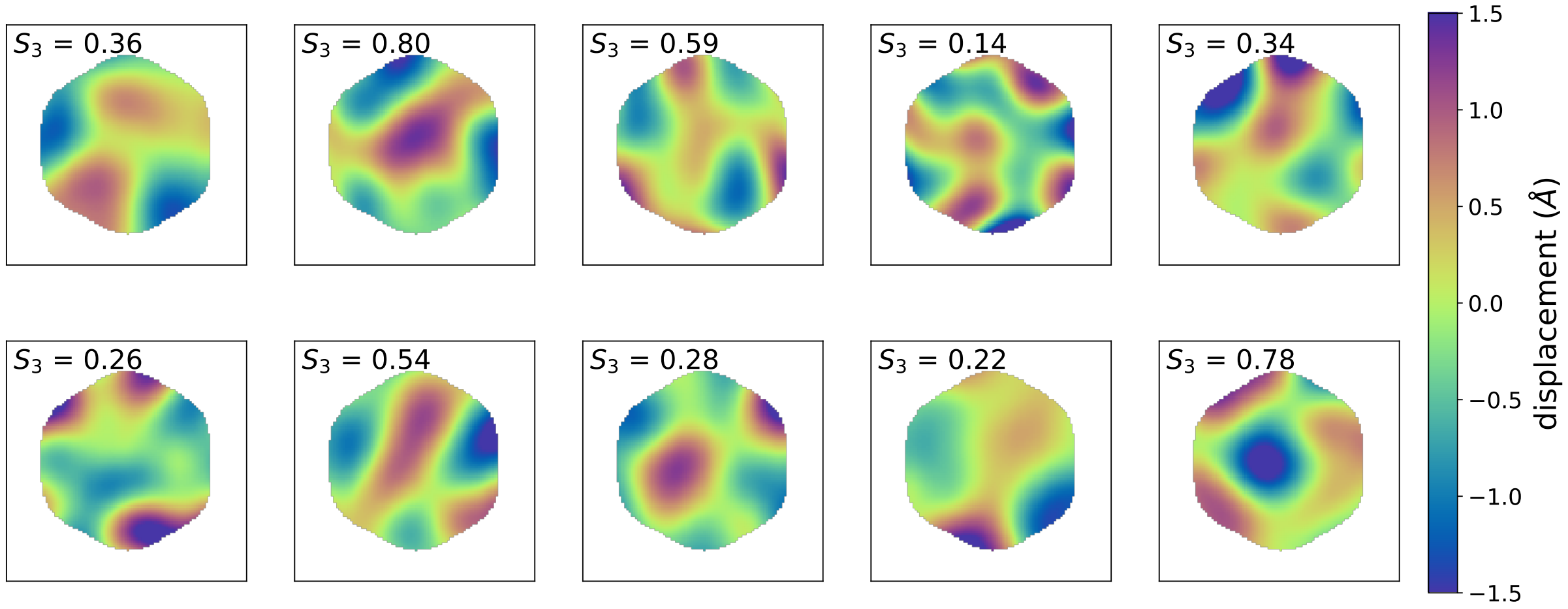

**Sup. Figure 10**: 10 random displacement fields generated for the cross-section of Sup. Fig. **8**. The value of $S_3$ (Eq. 11) is given for each field; as comparison, the BCDI measured cross-section has $S_3 = 0.10$.

The correlation length of the random fields was chosen for each cross-section so that they vary as smoothly as the measured displacement field. Ten of these random fields are shown in Sup. Fig. **10**. They have the same support and the same smoothness as the measured displacement field of Sup. Fig. **8**, but no particular symmetry, and their $S_3$ varies between 0.14 and 0.80.

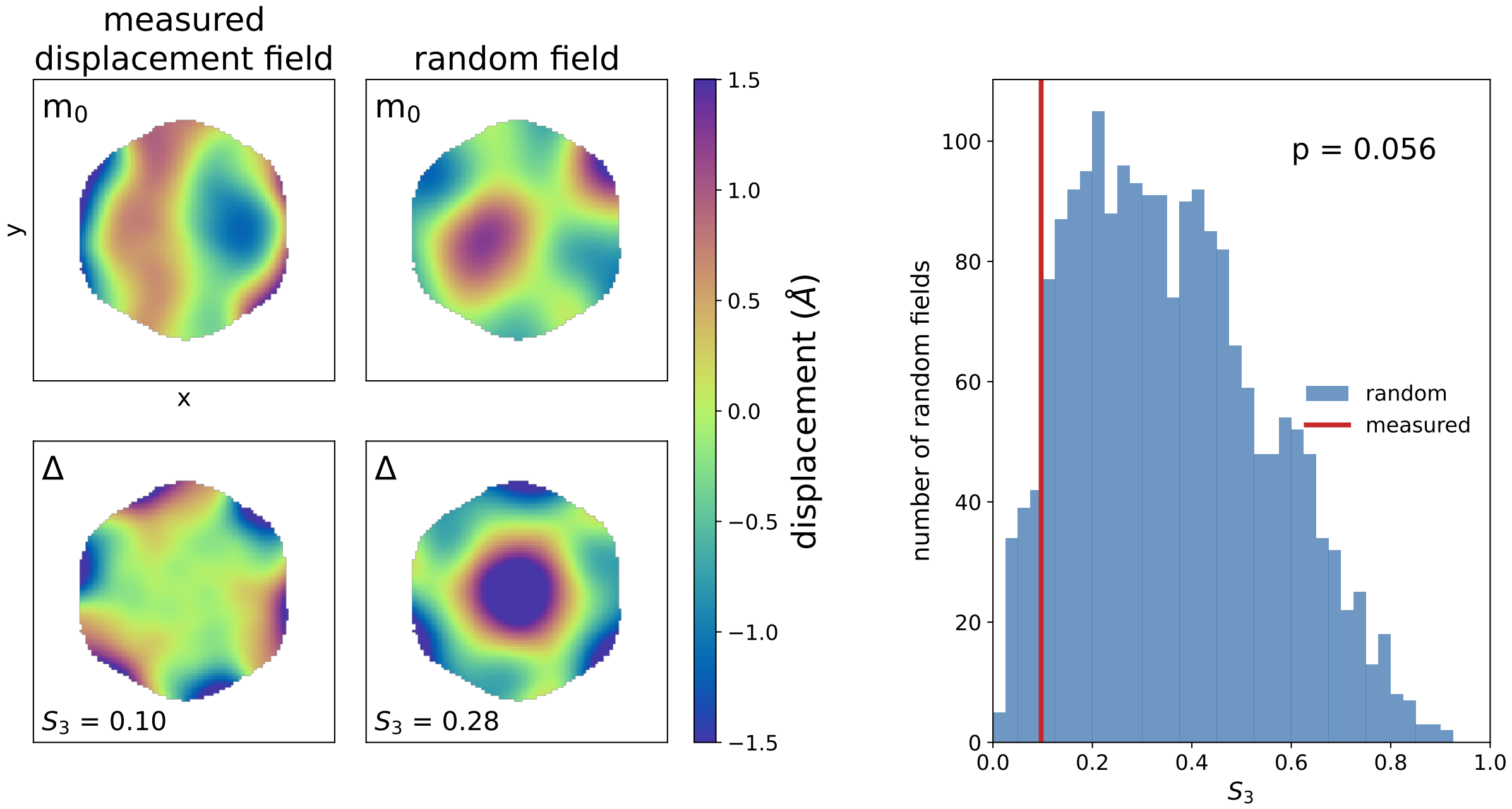

**Sup. Figure 11**: 1st column : measured displacement field. 2nd column : random field. 1st row : $m_0$. 2nd row : residual $\Delta$ (Eq. 10), which vanishes for a threefold symmetric field. Right : $S_3$ (Eq.11) of the 2000 random fields generated for this cross-section (blue) and of the measured displacement field (red). $p$ is the fraction of random fields at least as compatible with threefold symmetry as the measurement.

In Sup. Fig.**11** we compare the measured displacement field with one of the random fields of Sup.

Fig.**10**. One can observe that for the measured displacement field the residual $\Delta$ is small compared to $m_0$ everywhere in the cross-section ($S_3 = 0.10$), while for the random field $\Delta$ is of the same order as $m_0$ ($S_3 = 0.28$). We generated 2000 random fields for this cross-section. Their median is $S_3 = 0.34$, and only 5.6 % of them are as compatible with threefold symmetry as the measurement ($p = 0.056$, Sup. Fig.**11** right).

We then made the same test on the 33 reconstructed cross-sections (Sup. Fig.**12**). The measured $S_3$ of all 33 cross-sections lies below the median of the randomly generated ones (Sup. Fig.**12** left). Averaged over the cross-sections, $\langle S_3 \rangle = 0.09$ for the measurement against a median of $0.35$ for the random ones, and only 1.4 % of the random fields reach this value ($p = 0.014$, Sup. Fig.**12** right). The measured displacement field is therefore close to threefold symmetric, which is unlikely to occur by chance for a displacement field with similar correlation length. This supports the threefold hypothesis used to build the displacement and strain fields from a single Bragg reflection.

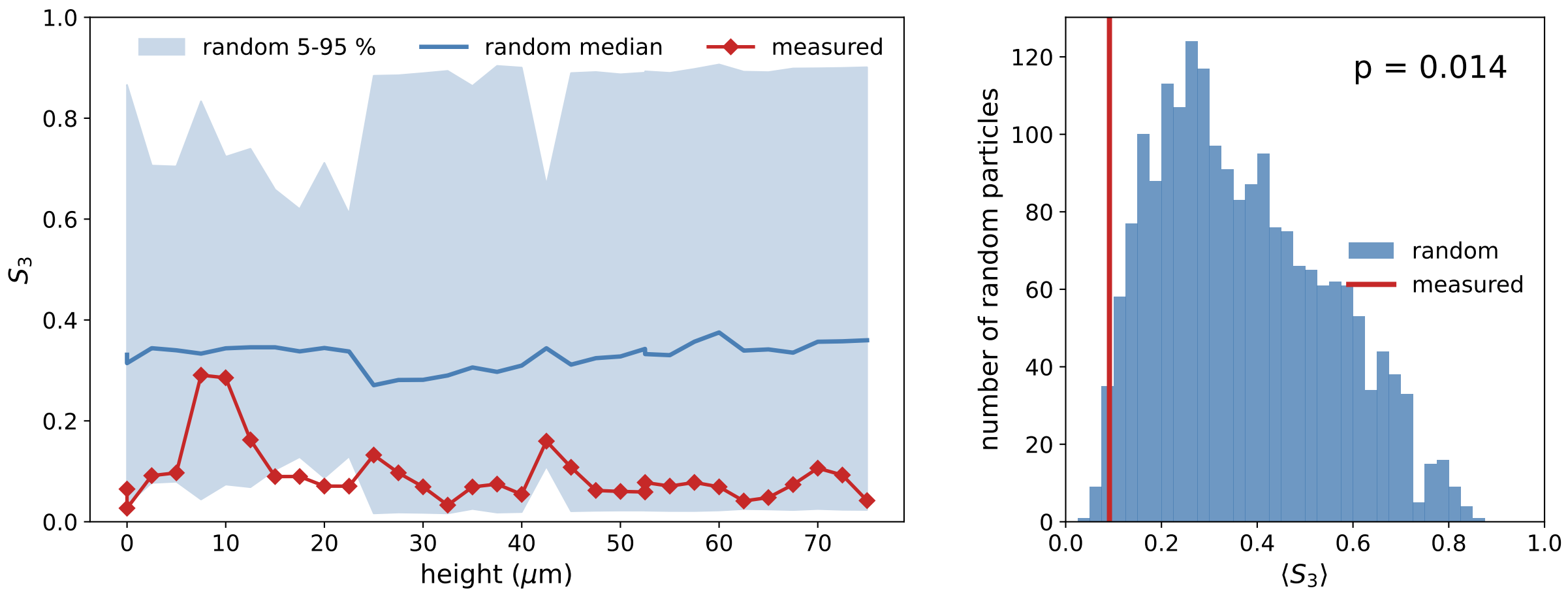

**Sup. Figure 12**: Left : $S_3$ of every cross-section as a function of height, for the measured displacement field (red) and for 2000 random ones (blue, median and 5–95 % range). Right : $S_3$ averaged over the 33 cross-sections, for the 2000 random ones (blue) and for the measured displacement field (red). $p$ is the fraction of random displacement fields at least as compatible with threefold symmetry as the measurement.

# Supplementary Section 6: $\varepsilon_{xx}$ before/after threefold symmetry

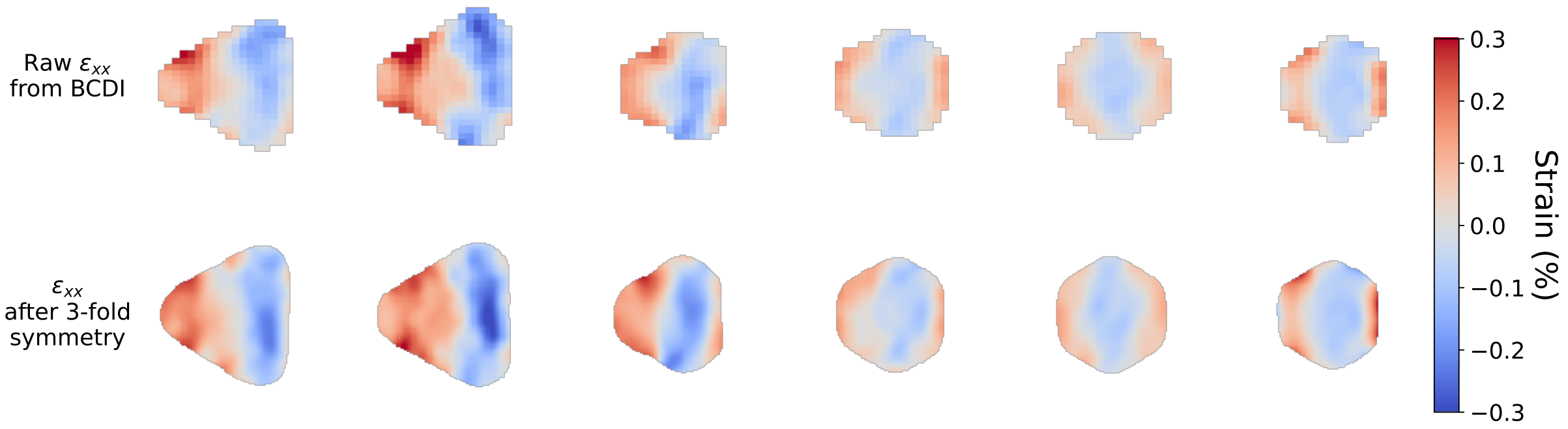

**Sup. Figure 13**: Comparison of the measured BCDI strain $\varepsilon_{xx}$ before ($1^{st}$ row) and after ($2^{nd}$ row) the threefold symmetrization procedure. The pixel size was decreased to avoid grid artifacts during symmetrization

In order to check the reliability of the threefold hypothesis, we compare in Sup. Fig. **13** the raw strain component $\varepsilon_{xx}$ map straight out of the BCDI data reconstruction ($1^{st}$ row) with $\varepsilon_{xx}$ after the threefold symmetrization procedure described in Sec. 5. As one can observe, this procedure does not modify the $\varepsilon_{xx}$ map significantly, supporting the validity of our threefold symmetry hypothesis.

# Supplementary Section 7: Mechanical model comparison

Twisted crystals by definition have a contradiction between their crystalline local habit, which is spatially invariant, and the twist habit that has a special twist axis that breaks translational symmetry. The realized stress distribution depends on the different moduli and on the local structure of the crystal as well as other factors. In this section, we compare different elastic models and underlying structures to the measured fields. Since we do not have access to the actual moduli, protein-protein and protein-silica interactions, we must use simplified models. In addition, as a first step, the system is studied under the assumption of longitudinal invariance. This means that each transverse crystalline layer remains planar and that each lattice vertex or material point is connected to a copy of itself that is shifted along the perpendicular axis and rotated about that axis around the center of mass. This assumption is relaxed in Sup. Sec. 13.

In the following sections, we compare the numerical results of different mechanical models with the experimental results of both a regular hexagonal domain and an uneven (non-regular) hexagon with alternating short and long domain edges, shown in Fig. 3 of the main text. We compare both the spatial patterns and the amplitude of the resulting fields with the experiments.

## 7.1 Model geometry, kinematics, and elastic energy

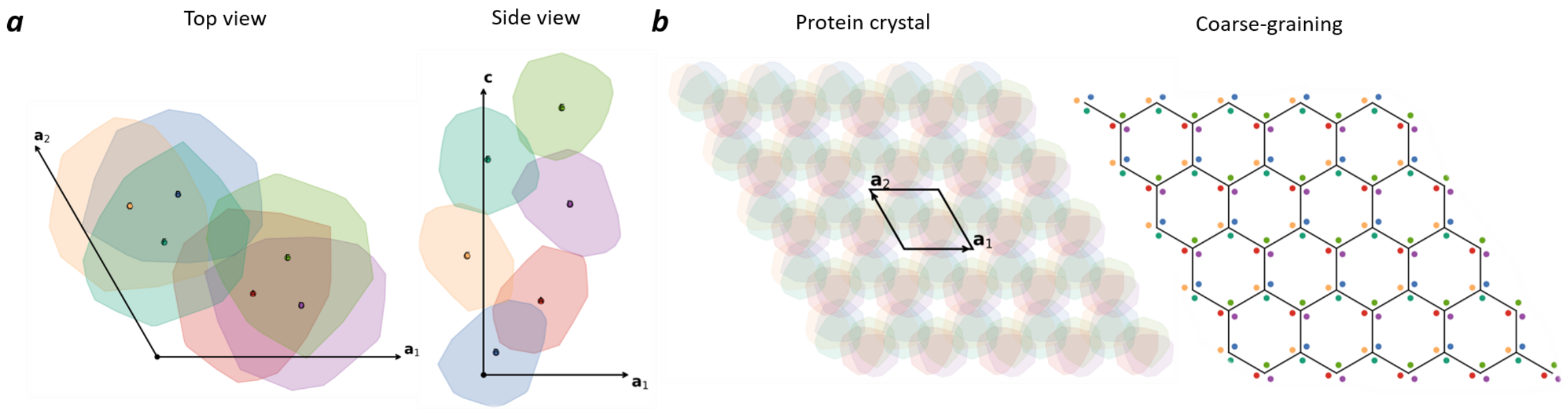

**Sup. Figure 14**: **Coarse-graining scheme.** (a) Unit cell of silicateins generated from the data in[14] from top and side views. The convex hull of different proteins is shown in different colors. (b) Coarse-graining scheme of the protein crystal into an honeycomb lattice. The left panel shows a top view of a crystal and the right panel shows the projection of the centers of mass of the proteins marked in colored vertices, matching the color-scheme of the different proteins, and the honeycomb lattice formed by locating a vertex at each center of mass of a triad of proteins.

We first model a longitudinally invariant segment of the twisted protein crystal as a finite, free-boundary honeycomb network in a transverse plane. The honeycomb lattice is inspired by a coarse-grained transverse projection of the protein crystal with $P3_121$ symmetry. The unit cell of silicateins, composed of six proteins in different orientations and translations, and a schematic representation of the coarse-graining process are shown in Sup. Fig. **14**. The reference positions are $\boldsymbol{X}_i$ and the relaxed in-plane positions are $\boldsymbol{q}_i = \boldsymbol{X}_i + \boldsymbol{u}_i$. A second, rotated copy of the lattice is not assigned independent degrees of freedom. Instead, it is produced by

$$\boldsymbol{q}_i^+ = \mathcal{R}_z(\Omega h_0)\boldsymbol{q}_i, \quad h = h_0(1 + \eta), \tag{12}$$

where $h_0$ is the naïve longitudinal lattice vector, $\Omega$ is the twist rate, and the scalar $\eta$ is a globally optimized axial strain. The rotation is about the center of mass of all the vertices within the transverse lattice. The energy contains intralayer nearest-neighbor harmonic springs, angular springs, and interlayer longitudinal harmonic springs connecting every vertex to its copy in the other layer,

$$E_{\mathrm{NN}} = \frac{k_{\mathrm{NN}}}{2} \sum_{\langle ij \rangle} \left( \ell_{ij} - \ell_{ij}^* \right)^2, \tag{13}$$

$$E_\theta = \frac{k_\theta}{2} \sum_{(i,j,k)} \left( c_{ijk} - \cos\left( \frac{2\pi}{3} \right) \right)^2, \tag{14}$$

$$E_z = \frac{k_z}{2} \sum_i \left[ \sqrt{h^2 + \left| \left( \mathcal{R}_z(\Omega h_0) - I \right) \boldsymbol{q}_i \right|^2} - h_0 \right]^2, \tag{15}$$

where $\ell_{ij} = |\boldsymbol{q}_j - \boldsymbol{q}_i|$ and $c_{ijk} = \hat{\boldsymbol{l}}_{ij} \cdot \hat{\boldsymbol{l}}_{ik}$, with $\hat{\boldsymbol{l}}_{ij} = (\boldsymbol{q}_j - \boldsymbol{q}_i)/\ell_{ij}$ the unit vector along the bond from $i$ to $j$. Consequently, the angular energy penalizes changes in the cosine of the bond angle. All angular targets remain the naïve honeycomb values, including at the free boundary. The angular springs are added in order to reduce the zero modes present in the honeycomb lattice. Optional directed diagonal interlayer springs are introduced in a later stage. The honeycomb lattice vectors are rotated by $30^\circ$ with respect to the domain edges, as observed in the actual crystal.

## 7.2 Numerical parameters and solution procedure

Table **1** gives the numerical parameters used for all calculations and figures. The global energy scale is arbitrary because the calculations compare displacement patterns and relative strain amplitudes.

The total energy is minimized over all $2N$ in-plane displacement components and the single scalar $\eta$, accounting for global interlayer spacing relaxation.

The in-plane strain at each retained vertex was obtained from a local deformation-gradient fit to the projected nearest-neighbor bonds. Denoting the reference and relaxed bond vectors by $\mathbf{b}_{ij}^0 = \mathbf{X}_j - \mathbf{X}_i$ and $\mathbf{b}_{ij} = \mathbf{q}_j - \mathbf{q}_i$, respectively, where $\mathbf{X}$ are the reference positions and $\mathbf{q}$ are the relaxed positions, the local deformation gradient $\mathbf{F}_i$ minimizes

$$\sum_{j \in \mathcal{N}_i} \left| \mathbf{b}_{ij} - \mathbf{F}_i \mathbf{b}_{ij}^0 \right|^2 . \tag{16}$$

**Supplementary Table 1**: Numerical parameters of the fixed-angle axial-return model.

| Quantity | Symbol | Value |
| --- | --- | --- |
| Regular hexagonal domain edge | $L_{hex}$ | $400\,\mathrm{nm}$ |
| Uneven hexagonal domain - long edge | $L_{long}$ | $780\,\mathrm{nm}$ |
| Uneven hexagonal domain - short edge | $L_{short}$ | $310\,\mathrm{nm}$ |
| Reference honeycomb shift vector | $a$ | $5.9\,\mathrm{nm}$ |
| Reference nearest-neighbor distance | $d$ | $3.41\,\mathrm{nm}$ |
| Naïve axial return separation | $h_0$ | $11.5\,\mathrm{nm}$ |
| Imposed twist | $\Omega$ | $0.1\,^\circ\,\mathrm{\mu m}^{-1}$ = $1.745329 \times 10^{-6}\,\mathrm{rad/nm}$ |
| Fixed return angle | $\Omega h_0$ | $2.007129 \times 10^{-5}\,\mathrm{rad}$ = $1.15 \times 10^{-3\circ}$ |
| Nearest-neighbor stiffness | $k_{\mathrm{NN}}$ | $1$ |
| Angular stiffness | $k_\theta/(k_{\mathrm{NN}}d^2)$ | $0.1$ |
| Same-point axial-return stiffness | $k_z/k_{\mathrm{NN}}$ | $10^3$ |
| Default diagonal-link stiffness | $k_{\mathrm{diag}}/k_{\mathrm{NN}}$ | $0.01$ |

The reported small-strain tensor is

$$\boldsymbol{\varepsilon}_i = \frac{1}{2} \left( \mathbf{F}_i + \mathbf{F}_i^T \right) - \mathbf{I}. \tag{17}$$

For each domain and constitutive model, we minimized the discrete elastic energy in the full in-plane displacement space. The optimization variables were the in-plane displacements of all retained lattice vertices, $\mathbf{u}_i = (u_{ix}, u_{iy})$, together with a single global axial strain variable $\eta$. The relaxed vertex positions and axial repeat separation were therefore

$$\mathbf{q}_i = \mathbf{X}_i + \mathbf{u}_i, \qquad h = h_0(1 + \eta). \tag{18}$$

The energy was written as a nonlinear least-squares problem,

$$E(\mathbf{x}) = \frac{1}{2} \mathbf{r}(\mathbf{x})^{\mathsf{T}} \mathbf{r}(\mathbf{x}), \tag{19}$$

where $\mathbf{x} = (u_{1x}, u_{1y}, \ldots, u_{Nx}, u_{Ny}, \eta)$, and $\mathbf{r}$ collects the weighted residuals of the intralayer nearest-neighbor springs, angular springs, longitudinal springs, and, when present, diagonal interlayer springs. The Jacobian of all residuals with respect to $\mathbf{x}$ was evaluated analytically.

We used a damped Gauss–Newton scheme. At each iteration, the increment $\delta\mathbf{x}$ was obtained from the constrained normal equations

$$
\begin{bmatrix} \mathbf{J}^{\mathsf{T}}\mathbf{J} + \lambda_{\mathrm{d}}\mathbf{I} & \mathbf{C} \\ \mathbf{C}^{\mathsf{T}} & \mathbf{0} \end{bmatrix} \begin{bmatrix} \delta\mathbf{x} \\ \mathbf{\Lambda} \end{bmatrix} = \begin{bmatrix} -\mathbf{J}^{\mathsf{T}}\mathbf{r} \\ \mathbf{0} \end{bmatrix}, \tag{20}
$$

with damping parameter $\lambda_{\mathrm{d}} = 10^{-10}$. The constraint matrix $\mathbf{C}$ removes only the rigid in-plane modes,

$$
\sum_i u_{ix} = 0, \qquad \sum_i u_{iy} = 0, \qquad \sum_i \left(-Y_i u_{ix} + X_i u_{iy}\right) = 0. \tag{21}
$$

Thus, translations and a global in-plane rotation are fixed, whereas all non-rigid displacements remain unconstrained.

Each proposed Gauss–Newton step was accepted using a backtracking line search, beginning with unit step length and repeatedly halving the step when necessary, for at most 20 reductions. A trial step was accepted when it did not increase the least-squares energy beyond a relative tolerance of $10^{-12}$. Iterations were terminated when either

$$
\|\alpha\,\delta\mathbf{x}\| < 10^{-12}\left(1 + \|\mathbf{x}\|\right), \tag{22}
$$

where $\alpha$ is the step size, or when the relative energy change between successive accepted iterations was below $10^{-16}$. A maximum of 100 Gauss–Newton iterations was used.

## 7.3 Longitudinal length element mismatch and its scaling

For a point at radius $r$, the transverse screw offset of the same-point spring is

$$
\Delta_{\perp}(r) = 2r \sin\left(\frac{\Omega h_0}{2}\right) \simeq \Omega h_0 r. \tag{23}
$$

For small $\Omega h_0$ and $|\eta| \ll 1$, the bond extension is

$$
\ell_z(r) - h_0 \simeq h_0 \eta + \frac{h_0}{2}\Omega^2 r^2. \tag{24}
$$

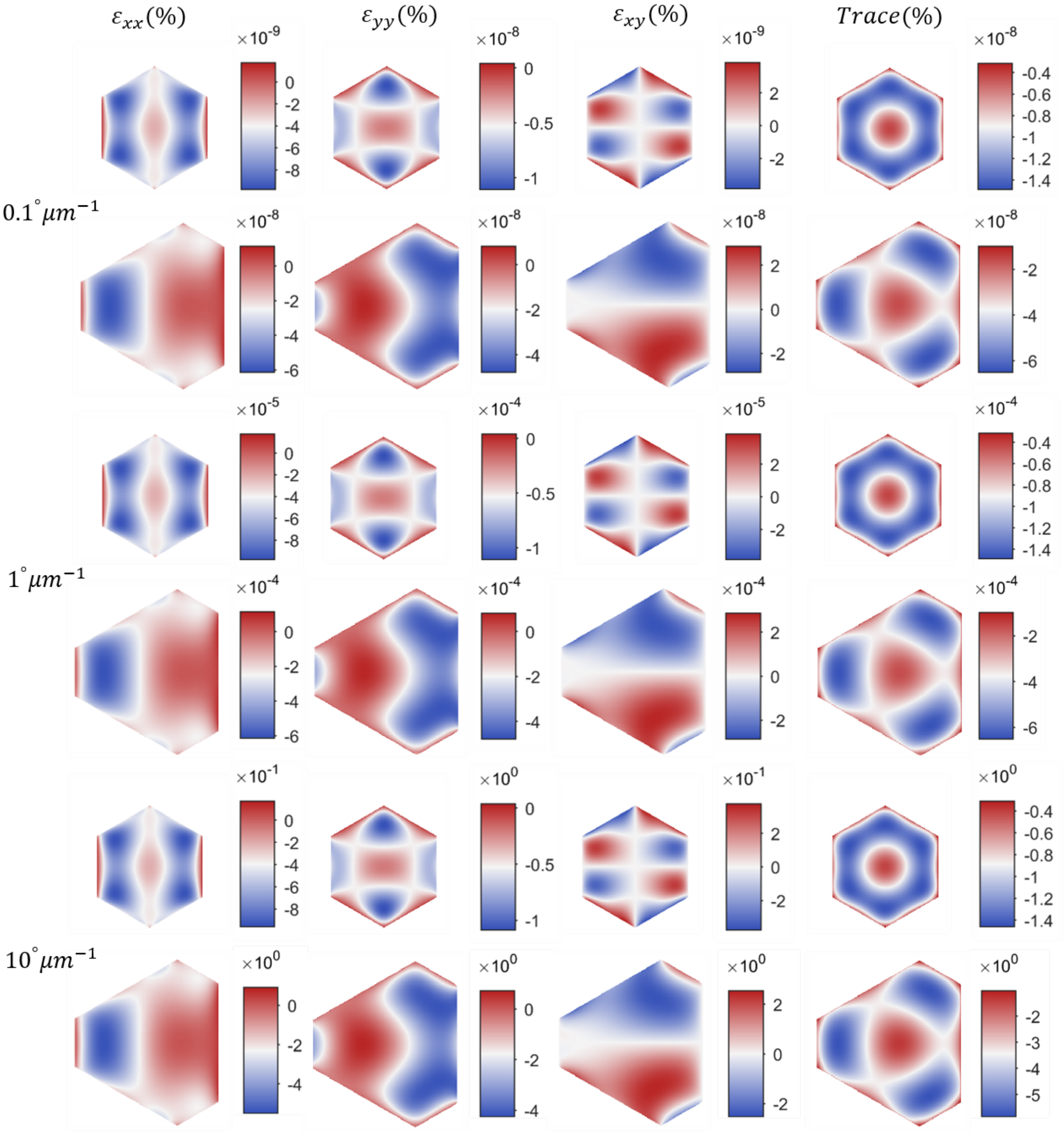

**Sup. Figure 15**: **Honeycomb lattice elastic model**. Numerical results of the honeycomb lattice model frustrated through longitudinal element mismatch. Axial-return control at $\Omega = 0.1\,^{\circ}\,\mu\mathrm{m}^{-1}$, $1\,^{\circ}\,\mu\mathrm{m}^{-1}$ and $10\,^{\circ}\,\mu\mathrm{m}^{-1}$ was used as at the experimental parameters the fields are close to machine precision. Columns show $\varepsilon_{xx}$, $\varepsilon_{yy}$, $\varepsilon_{xy}$, and $\mathrm{tr}\,\boldsymbol{\varepsilon}$. Color limits are independently chosen for each panel. Scale is consistent.

Because $\eta$ is global, its minimization removes the spatial mean of this mismatch,

$$\eta^* \simeq -\frac{\Omega^2}{2}\langle r^2 \rangle, \qquad \delta\ell_z(r) \simeq \frac{h_0\Omega^2}{2}\left(r^2 - \langle r^2 \rangle\right). \tag{25}$$

The remaining mismatch is therefore quadratic in twist and spatially varying.

For the present geometry, at $R = 400\,\mathrm{nm}$ and $\Omega R = 6.98 \times 10^{-4}$, the maximal unrelaxed screw-path extension estimate is $\frac{1}{2}(\Omega R)^2 = 2.44 \times 10^{-7}$. This is an upper-limit estimate for the extension of axial springs. The in-plane movements affect this length mismatch nonlinearly. This upper limit is already much smaller than the observed strains. Thus, metric-only frustration cannot lead to the measured fields. The numerical results are shown in Sup. Fig. **15**.

### 7.3.1 Amplified-twist controls for the metric-only mode

Since the model with the physical twist rate results in strain fields that are close to machine precision, we corroborated them against higher twist values of $\Omega = 1\,^\circ\,\mathrm{\mu m}^{-1}$ and $10\,^\circ\,\mathrm{\mu m}^{-1}$. The mesh, stiffness ratios, and strain post-processing were unchanged. The minimization was done in increments of $\Delta\Omega = 0.1^\circ\,\mu\mathrm{m}^{-1}$ where the minimized state of each value was used as the next initial condition. The controls preserve the spatial modes of both domain shapes while increasing their amplitude approximately as $\Omega^4$.

# Supplementary Section 8: Diagonal springs

While the angular springs reduce the transverse zero modes within the honeycomb lattice, shear involving the longitudinal coordinate was not penalized in the above-mentioned model. Thus, we next consider diagonal springs, resisting the shear between layers. Diagonal springs differ from the axial springs in one respect, as their mismatch is linear in $\Omega r$. However, the two directed diagonals of each edge have mismatches of opposite sign, so a bilateral network largely cancels them.

For each intralayer nearest-neighbor edge $(i, j)$, diagonal springs add the two directed bonds $i_{\mathrm{lower}} \to j_{\mathrm{upper}}$ and $j_{\mathrm{lower}} \to i_{\mathrm{upper}}$. Their naïve rest length is $\ell_{d,0} = \sqrt{h_0^2 + d^2} = 11.99\,\mathrm{nm}$. For a bond $i \to j$, its length is

$$\ell_{d,ij} = \sqrt{h^2 + \left|\mathcal{R}_z(\Omega h_0)\boldsymbol{q}_j - \boldsymbol{q}_i\right|^2}. \tag{26}$$

We consider both bilateral springs, representing possible actual interactions between proteins, and

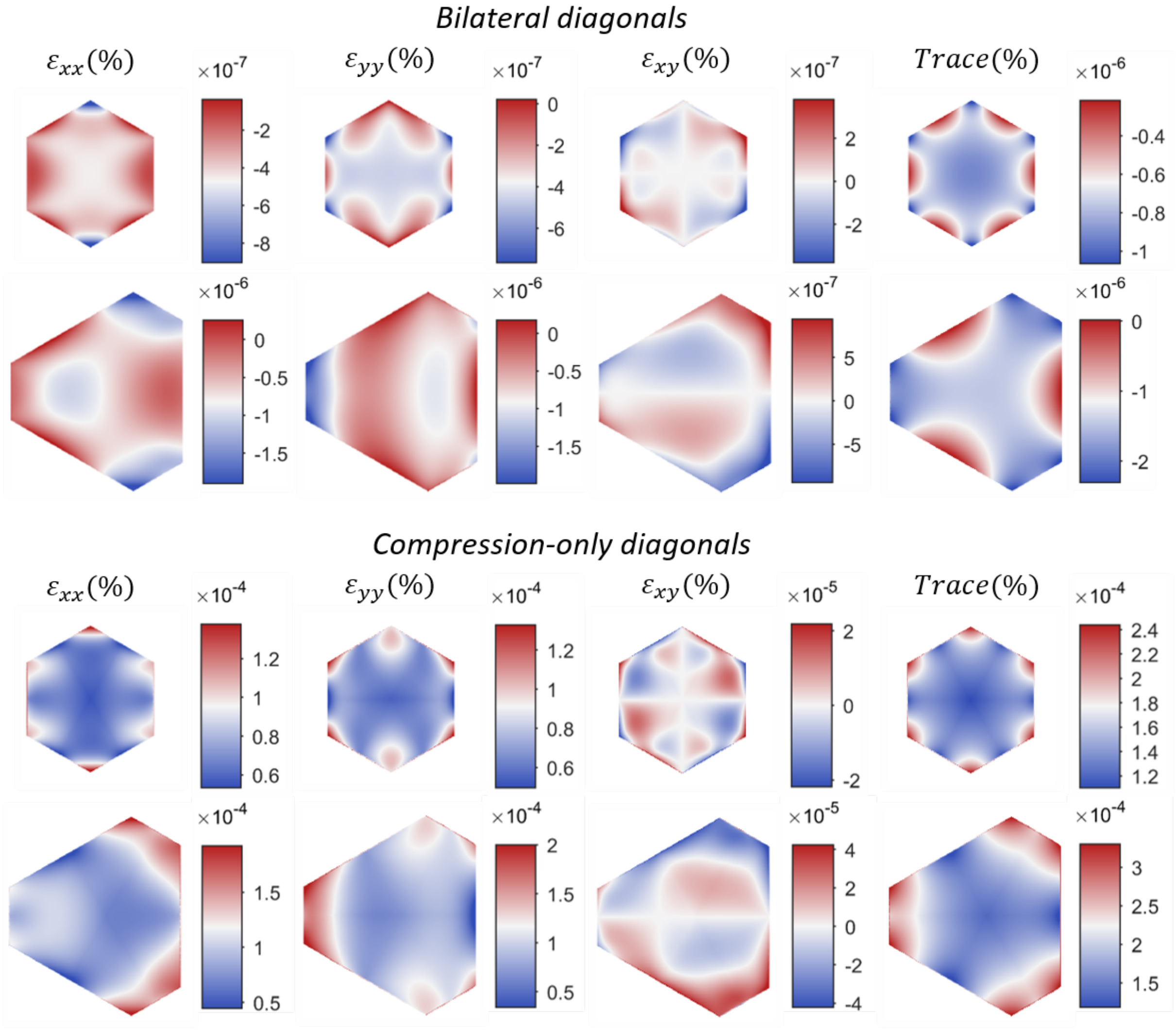

**Sup. Figure 16**: **Lattice based elastic model including diagonal springs.** Numerical results for the model with bilateral diagonal springs (top) and with compression-only diagonal springs (bottom). Columns show $\varepsilon_{xx}$, $\varepsilon_{yy}$, $\varepsilon_{xy}$, and $\operatorname{tr} \boldsymbol{\varepsilon}$. Color limits are independently chosen for each panel. Scale is consistent.

compression-only springs, representing possible repulsive interactions from getting proteins in closer proximity along the diagonal without attraction between them. Bilateral springs contribute $\frac{k_{\mathrm{diag}}}{2}(\ell_{d,ij} - \ell_{d,0})^2$, whereas compression-only springs contribute $\frac{k_{\mathrm{diag}}}{2} \min(\ell_{d,ij} - \ell_{d,0}, 0)^2$. Let

$$\mathbf{m} = \frac{\mathbf{X}_i + \mathbf{X}_j}{2}, \qquad \mathbf{b} = \mathbf{X}_j - \mathbf{X}_i, \qquad r = |\mathbf{m}|, \tag{27}$$

denote the midpoint, reference bond vector, and midpoint radius of a planar edge. Before elastic relaxation, the directed diagonal from $i$ in the lower layer to $j$ in the upper layer has length

$$\ell_{i \to j} = \left[ h_0^2 + |\mathcal{R}_z(\Omega h_0)\mathbf{X}_j - \mathbf{X}_i|^2 \right]^{1/2}. \tag{28}$$

Its lateral contribution can be written exactly as

$$|\mathcal{R}_z(\Omega h_0)\mathbf{X}_j - \mathbf{X}_i|^2 = 4 \sin^2\!\left(\frac{\Omega h_0}{2}\right) r^2 + d^2 \cos^2\!\left(\frac{\Omega h_0}{2}\right) + 2 \sin(\Omega h_0)\, (\hat{\mathbf{z}} \times \mathbf{m}) \cdot \mathbf{b}. \tag{29}$$

Consequently,

$$\ell_{i \to j}^2 - \ell_{d,0}^2 = 4 \sin^2\!\left(\frac{\Omega h_0}{2}\right) r^2 - d^2 \sin^2\!\left(\frac{\Omega h_0}{2}\right) + 2 \sin(\Omega h_0)\, (\hat{\mathbf{z}} \times \mathbf{m}) \cdot \mathbf{b}. \tag{30}$$

For $\Omega h_0 \ll 1$, the leading mismatch is therefore

$$\delta\ell_{i \to j} \equiv \ell_{i \to j} - \ell_{d,0} = \frac{\Omega h_0}{\ell_{d,0}}\, (\hat{\mathbf{z}} \times \mathbf{m}) \cdot \mathbf{b} + O(\Omega^2 h_0^2). \tag{31}$$

Writing $\alpha$ for the angle between the bond and the local radial direction gives

$$\delta\ell_{i \to j} \simeq \frac{\Omega h_0 d}{\ell_{d,0}}\, r \sin \alpha. \tag{32}$$

Thus, although the diagonal rest length is spatially uniform, the directed diagonal mismatch is first order in $\Omega r$.

The reverse directed bond has the opposite leading mismatch,

$$\delta\ell_{j \to i}^{(1)} = -\delta\ell_{i \to j}^{(1)}. \tag{33}$$

This sign reversal explains the weak response of the bilateral diagonal network. The two directed bond families have opposite first-order driving terms, and their contributions largely cancel after relaxation. The unilateral constitutive law removes the tensile branch and hence suppresses the leading cancellation. It produces substantially larger strain fields, but with spatial patterns that differ from those observed experimentally.

## Supplementary Section 9: Finite Element Modeling

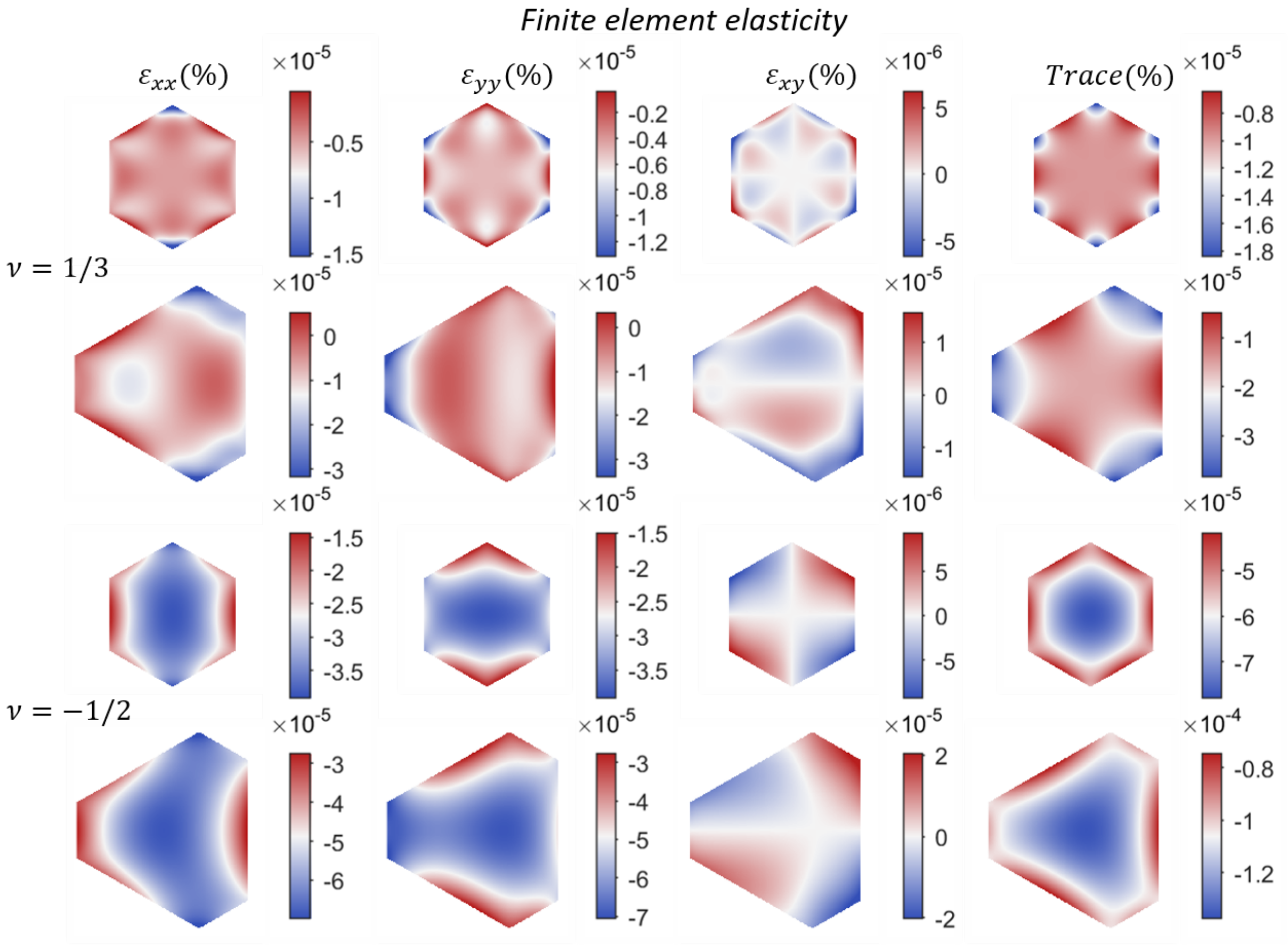

**Sup. Figure 17**: **Finite-element St. Venant–Kirchhoff model of the twisted prism.** Numerical results obtained for $\nu = 1/3$ (top two rows) and $\nu = -1/2$ (bottom two rows). Columns show $\varepsilon_{xx}$, $\varepsilon_{yy}$, $\varepsilon_{xy}$, and $\operatorname{tr} \boldsymbol{\varepsilon}$, extracted from the relaxed lower cross-section and referenced to the undeformed mesh. Color limits are independently chosen for each panel. Scale is consistent.

To complement the lattice-based models, we performed finite-element simulations of a twisted prismatic rod, treating the crystal as an isotropic elastic continuum. The simulations share the geometry, kinematics, and analysis of the lattice calculations. The cross-section, either the regular hexagonal domain or the uneven domain of Supplementary Table **1**, was discretized by a triangular mesh of $10\,\mathrm{nm}$ spacing whose boundary coincides with the domain polygon, and extruded through a single axial repeat of height $h_0$ to generate a prismatic tetrahedral mesh. The degrees of freedom are the in-plane positions of the lower cross-section vertices and the single global axial strain $\eta$. The upper cross-section is the lower one rotated by the fixed return angle $\Omega h_0$. The material was modeled as a St. Venant–Kirchhoff solid with energy density $\psi = \mu \operatorname{tr} \boldsymbol{E}^2 + \frac{\lambda}{2} (\operatorname{tr} \boldsymbol{E})^2$, where $\boldsymbol{E}$ is the Green–Lagrange strain of each tetrahedron and the Lamé coefficients $\mu, \lambda$ follow from a unit Young’s modulus (the global energy scale is arbitrary) and the Poisson’s ratio $\nu$. The equilibrium configuration was obtained with the same constrained damped Gauss–Newton procedure. To this end, the energy density was rewritten as a sum of squares via the deviatoric split $\psi = \mu \operatorname{tr} \boldsymbol{E}_{\mathrm{dev}}^2 + \left(\frac{\mu}{3} + \frac{\lambda}{2}\right) (\operatorname{tr} \boldsymbol{E})^2$, whose coefficients are positive throughout the stability range $-1 < \nu < 1/2$. Because the prism is one element thick, any single three-tetrahedron decomposition of the triangular prisms is chiral and produces a spurious in-plane response linear in $\Omega$ that breaks the threefold and mirror covariance of the fields and does not vanish under in-plane refinement. The element energy was therefore averaged over all six such decompositions, restoring exact covariance and the physical, even-in-$\Omega$ response, verified by mesh refinement and twist-amplitude scans.

Standard materials have a Poisson’s ratio between $0$ (cork) and $0.5$ (incompressible rubbers), and the central-force triangular lattice naturally yields $\nu = 1/3$. Most crystals lie in the range $0.2 < \nu < 0.4$, yet theoretically the value can be as high as $0.5$ and as low as $-1$. Materials of negative Poisson’s ratio, termed auxetic, elongate transversely when stretched along an axis. This response is typical of “mechanisms” structured to positively couple these motions, and most auxetic systems are engineered metamaterials. To bound the possible continuum response we therefore show results for both $\nu = \frac{1}{3}$ and the strongly auxetic $\nu = -\frac{1}{2}$.

The resulting fields are shown in Sup. Fig. **17**. The relaxed strains scale as $\Omega^2$ and reach only $10^{-5}$-$10^{-4}\,\%$ at the experimental twist rate, three to four orders of magnitude below the measured fields. The spatial patterns are threefold symmetric and depend on the domain shape and on the sign of $\nu$, but no choice of Poisson’s ratio within the stable range can bridge the amplitude gap. A fully nonlinear, isotropic elastic continuum subject to the imposed twist therefore cannot account for the observed strains, necessitating other constitutive models that may result in the observed strains.

# Supplementary Section 10: Frank distortion fields of the continuum double-twist texture

As standard elasticity does not lead to the measured strain fields, we next consider nematic elasticity. To assess whether conventional nematic elasticity of the twisted protein filaments could contribute significantly to the observed lattice strains, we evaluate the Frank distortions of the corresponding continuum tangent field. The unit filament tangent $\boldsymbol{t}$ plays the role of the nematic director. These distortions enter a Frank free-energy density of the form

$$f_{\mathrm{F}} = \frac{K_1}{2} S^2 + \frac{K_2}{2} (T - q_0)^2 + \frac{K_3}{2} B^2 + K_{24} Q, \tag{34}$$

where

$$S = \nabla \cdot \mathbf{t}, \qquad T = \mathbf{t} \cdot (\nabla \times \mathbf{t}), \qquad B = |\mathbf{t} \times (\nabla \times \mathbf{t})|, \tag{35}$$

and, using our sign convention,

$$Q = -\nabla \cdot [\mathbf{t}(\nabla \cdot \mathbf{t}) + \mathbf{t} \times (\nabla \times \mathbf{t})]. \tag{36}$$

$S$, $T$, $B$ and $Q$ are the splay, twist, bend and saddle-splay, respectively. We calculate their magnitudes to determine whether orientational distortions alone provide a scale comparable to the measured lattice strains. The dimensionless quantities $h_0 S$, $h_0 T$, $h_0 B$, and $h_0^2 Q$ are used only for this order-of-magnitude comparison. Relating them quantitatively to strain would require additional, presently unknown, orientational-elastic coupling coefficients.

We consider the crystal as a continuous bundle of filaments, winding uniformly about the $z$ axis. A filament at radius $r$ satisfies $d\theta/dz = \Omega$, and its normalized tangent is

$$\mathbf{t}(r) = \frac{\mathbf{e}_z + \Omega r \, \mathbf{e}_\theta}{\sqrt{1 + \Omega^2 r^2}}. \tag{37}$$

This is a double-twist filament texture. Its integral curves are helices. The corresponding distortion

fields are

$$S = 0, \tag{38}$$

$$T = \frac{2\Omega}{1 + \Omega^2 r^2}, \tag{39}$$

$$B = \frac{\Omega^2 r}{1 + \Omega^2 r^2}, \tag{40}$$

$$Q = -\frac{2\Omega^2}{(1 + \Omega^2 r^2)^2}. \tag{41}$$

For $\Omega = 0.1^\circ\,\mu\mathrm{m}^{-1}$, $h_0 = 11.5\,\mathrm{nm}$, and $R = 400\,\mathrm{nm}$, the outer filament tilt is $\beta(R) = \arctan(\Omega R) \simeq 0.040^\circ$. At $r = R$, the dimensionless fields are

$$h_0 S = 0, \qquad h_0 T = 4.01 \times 10^{-5}, \qquad h_0 B = 1.40 \times 10^{-8}, \qquad h_0^2 Q = -8.06 \times 10^{-10}. \tag{42}$$

Because $\Omega R \ll 1$, the twist and saddle-splay fields are nearly uniform, whereas the bend increases approximately linearly from zero at the axis. Importantly, the characteristic magnitudes of all four distortion fields are several orders of magnitude smaller than the experimentally measured lattice strains. Thus, it is very unlikely that these nematic terms drive the observed strain fields. The remaining orientation-dependent term is the tilt field itself, as discussed below in the directional tilt-stretch coupling model.

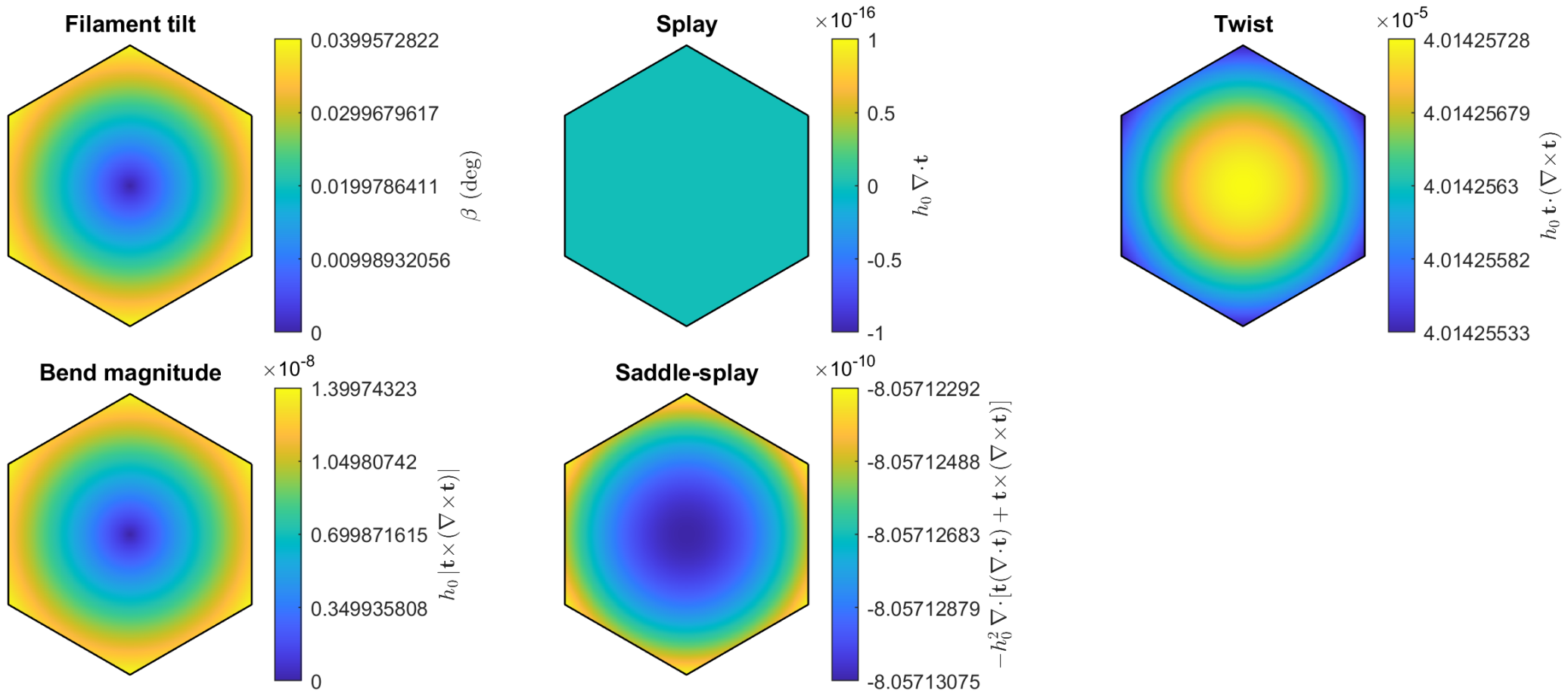

**Sup. Figure 18**: **Frank distortion fields of the continuum double-twist filament**. The fields are displayed for a twist rate of $0.1^\circ/\mathrm{\mu m}$. Shown are the filament tilt angle $\beta$, the dimensionless splay $h_0 S$, twist $h_0 T$, bend $h_0 B$, and saddle-splay $h_0^2 Q$. The analytic continuum fields are evaluated on a Cartesian grid and masked by the regular hexagonal cross section.

## 10.1 Twisted filament bundles

In Grason, soft matter 2020,[15] a bundle of filaments was considered. The filaments possess either a strong saddle-splay coefficient (which leads to chiral symmetry breaking), or have an underlying twist tendency. The longitudinal orientation of the fibers is associated with a Frank Free energy penalizing bend, splay, deviations from the desired twist and saddle-splay, as considered above. In addition, the fibers experience solid-like cross-sectional behavior, favoring a local separation, which is modulated by the tilt of the fibers due to the twist. The Frank free energy selects a twist. The twist thus enters the transverse elastic problem as a source term quadratic in the local filament tilt, which we evaluate below on the experimental domains.

## 10.2 Quadratic tilt–stretch coupling

In the columnar theory the transverse elasticity couples to the filament tilt at quadratic order: the effective transverse strain is $u_{ij} = \varepsilon_{ij} - \frac{1}{2} t_i t_j$, with $\boldsymbol{t}$ the in-plane component of the unit filament tangent.[15] Under the imposed double twist this term acts as an achiral target strain, azimuthal about the twist axis and quadratic in the local tilt,

$$\boldsymbol{\varepsilon}^*(\boldsymbol{r}) = \frac{1}{2}\, \boldsymbol{t}_\perp \boldsymbol{t}_\perp^{\mathsf{T}} = \frac{1}{2}\, \frac{\gamma^2}{1+\gamma^2}\, \boldsymbol{e}_\theta \boldsymbol{e}_\theta^{\mathsf{T}}, \qquad \gamma \simeq \Omega r. \tag{43}$$

We evaluate this mechanism directly on the honeycomb model: the network (nearest-neighbor central springs, angular springs, and same-site axial-return connectors, and no diagonal connectors) and the imposed external twist are unchanged, and only the basal rest lengths are modified, $\ell_{ij}^* = \left\| [\boldsymbol{I} + \boldsymbol{\varepsilon}^*(\boldsymbol{r}_{ij})]\, \boldsymbol{b}_{ij}^0 \right\|$, with the tilt $\gamma$ evaluated from the full three-dimensional return connector at the bond midpoint. Angular targets remain those of the naive honeycomb, and strain is reported with respect to the naïve lattice, as throughout.

We verified the calculation against the continuum limit: the lattice stress field agrees, to within a few percent on both domains, with the Airy-function solution of the corresponding biharmonic compatibility problem with traction-free edges, once the bond-only implementation of the target is accounted for (the central-force honeycomb is floppy in shear, so a rest-length-only target transmits its deviatoric channel with a geometric factor of exactly one half, reducing the compatibility source from $-3Y\Omega^2$ to $-2Y\Omega^2$).

The relaxed strain fields are shown in Sup. Fig. **19**. They scale as $\Omega^2$, and at the experimental twist rate reach only $\sim \frac{1}{2}(\Omega r)^2 \approx 10^{-5}\,\%$. This is the largest of the achiral responses considered, roughly three orders of magnitude above the axial-return control, as the target loads the stiff basal bonds directly rather than acting through the return connectors, yet still four orders of magnitude below the measured strains. As for the other achiral mechanisms, an in-plane response linear in $\Omega r$ cannot arise from a coupling quadratic in the tilt. It requires an explicitly chiral term, to which we turn next.

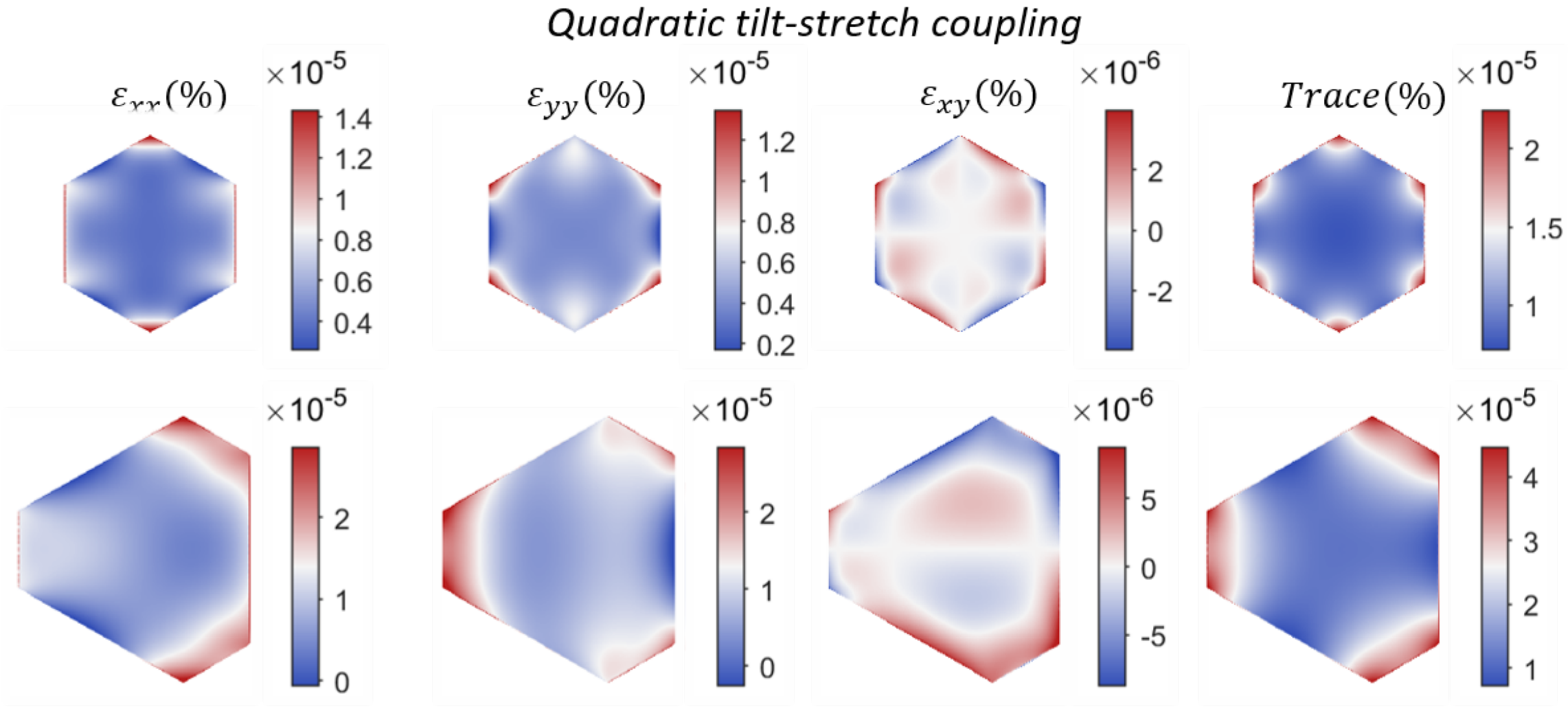

**Sup. Figure 19**: **Quadratic tilt-stretch coupling.** Numerical results for the honeycomb model with basal rest lengths modified by the quadratic tilt-stretch coupling of Eq. (43), at the experimental twist rate, for the regular hexagonal (top) and uneven (bottom) domains. Columns show $\varepsilon_{xx}$, $\varepsilon_{yy}$, $\varepsilon_{xy}$, and $\mathrm{tr}\,\boldsymbol{\varepsilon}$, referenced to the naïve honeycomb. Color limits are independently chosen for each panel. Scale is consistent.

## Supplementary Section 11: Directional tilt-stretch target metric

None of the strain fields obtained from the models considered above reproduces the observed strain fields at the observed order of magnitude. The emerging strain fields were too small due to the quadratic dependence on the already small rotation angle and domain dimensions. We next consider a model where the length mismatch driving the strain field is linear in these parameters. A linear dependence is only possible in a chiral structure, such as the current underlying crystalline domain, which has $P3_121$ symmetry. The proposed chiral linear model couples the tilt angle to modifications in the rest lengths of transverse bonds. At the midpoint of a bond, the prescribed target-strain tensor is

$$\boldsymbol{\varepsilon}^*(\boldsymbol{r}) = \Omega r \left( \mathcal{A}_\perp \boldsymbol{e}_r \boldsymbol{e}_r^{\mathsf{T}} + \mathcal{A}_\parallel \boldsymbol{e}_\theta \boldsymbol{e}_\theta^{\mathsf{T}} \right), \tag{44}$$

where $\boldsymbol{e}_r$ and $\boldsymbol{e}_\theta$ are radial and azimuthal unit vectors. $\mathcal{A}_\perp$ describes the radial channel, for which the local screw-induced tilt is transverse to a radial bond, and $\mathcal{A}_\parallel$ describes the azimuthal channel, for which it is locally parallel to an azimuthal bond. The rest length of a reference bond $\boldsymbol{b}_{ij}^0$ is

$$\ell_{ij}^* = \left\| \left[ I + \boldsymbol{\varepsilon}^*(\boldsymbol{r}_{ij}) \right] \boldsymbol{b}_{ij}^0 \right\|. \tag{45}$$

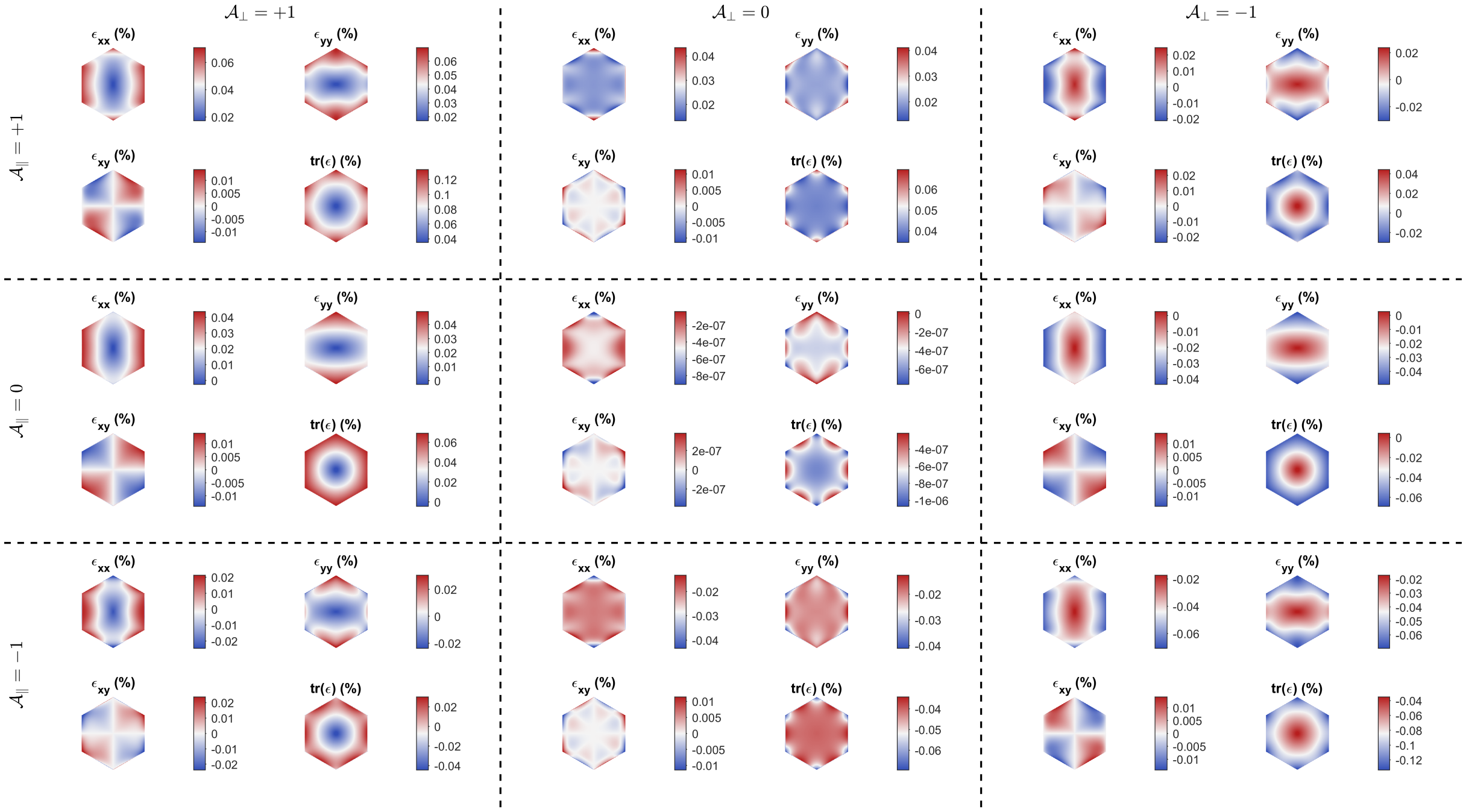

**Sup. Figure 20**: **Strain fields of regular hexagonal domains**. Sweep over different values of $\mathcal{A}_\perp, \mathcal{A}_\parallel = 1, 0, -1$ according to the definition in equation 44 for the regular hexagonal domain. Columns show $\varepsilon_{xx}$, $\varepsilon_{yy}$, $\varepsilon_{xy}$, and $\operatorname{tr} \boldsymbol{\varepsilon}$. Color limits are independently chosen for each panel. Scale is consistent with Sup. Fig. **21**.

The results in Figs. **20**, **21**, **22** and **23** summarize the numerical results for the different combinations of $\mathcal{A}_\perp, \mathcal{A}_\parallel = 0, \pm 1$. The parameters used are listed in Table **1**. The resulting fields that best match the experimentally observed fields, within this subset, are for $\mathcal{A}_\perp = 1$ and $\mathcal{A}_\parallel = -1$. These are not optimized values, and a microscopic origin of these terms may lead to modified coefficients. Thus, radial target lengths increase and azimuthal target lengths decrease linearly with the local tilt scale $\Omega r$. Angular targets remain those of the naïve honeycomb, i.e. $120^\circ$. Importantly, the reported displacement

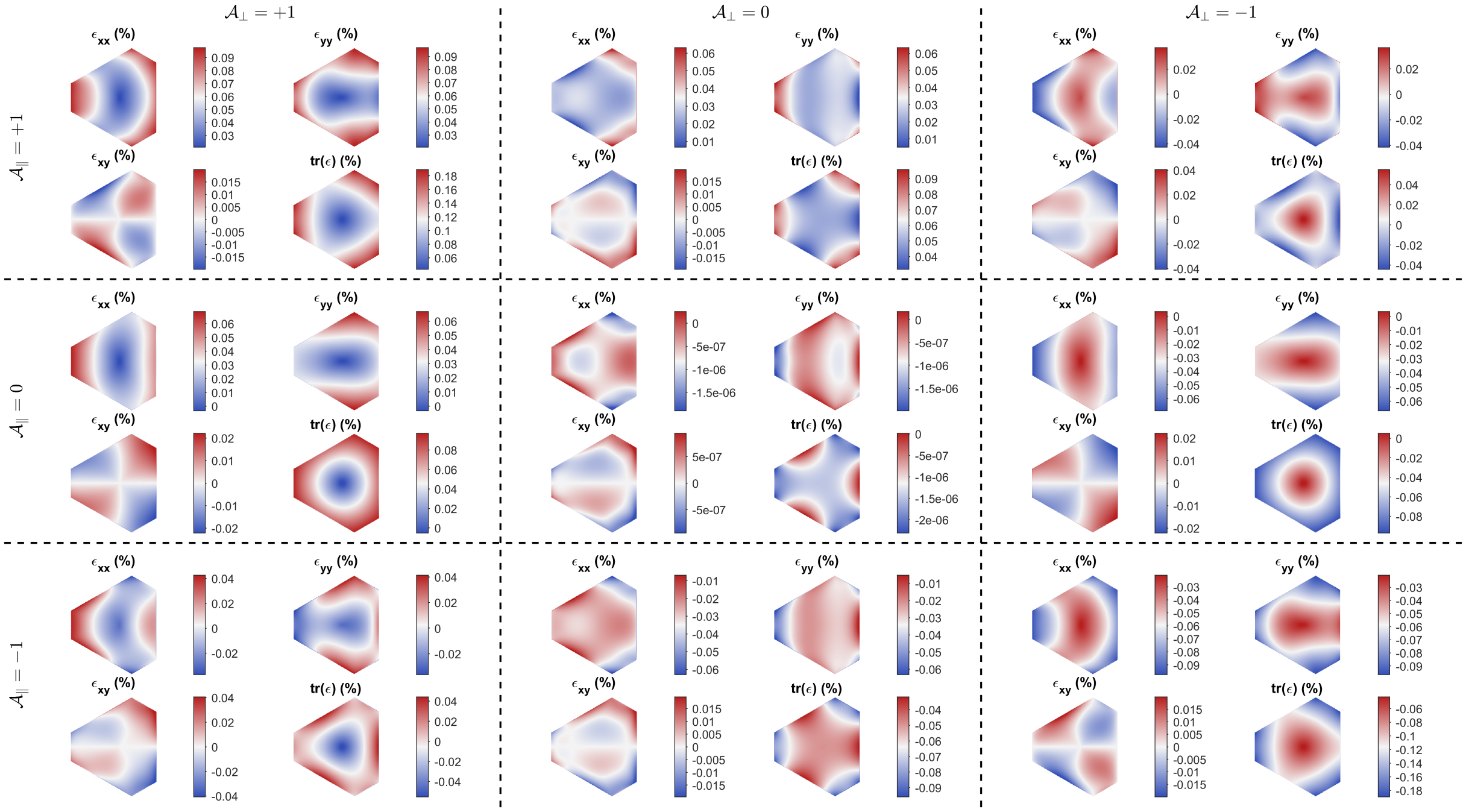

**Sup. Figure 21**: **Strain fields of uneven hexagonal domains**. Sweep over different values of $\mathcal{A}_\perp, \mathcal{A}_\parallel = 1, 0, -1$ according to the definition in equation 44 for the uneven hexagonal domain. Columns show $\varepsilon_{xx}$, $\varepsilon_{yy}$, $\varepsilon_{xy}$, and $\operatorname{tr} \boldsymbol{\varepsilon}$. Color limits are independently chosen for each panel. Scale is consistent with Sup. Fig. **20**.

and strain remain referenced to the naïve lattice, not to the locally altered target geometry. This matches the experimentally obtained fields, which are computed with respect to a uniform reference spacing.

## 11.1 Reference Gaussian curvature of the central-spring target metric

The target metric of Eq. (44) is itself incompatible, so the strain it produces is unavoidable rather than an artifact of the lattice. To see this, note that the continuum metric associated with it is

$$d\bar{s}^2 = \lambda_r^2 \, dr^2 + r^2 \lambda_\theta^2 \, d\theta^2, \qquad \lambda_r = 1 + \mathcal{A}_\perp \Omega r, \qquad \lambda_\theta = 1 + \mathcal{A}_\parallel \Omega r. \tag{46}$$

For an axisymmetric metric of this form, the reference Gaussian curvature is

$$\bar{K}(r) = -\frac{1}{\lambda_r r \lambda_\theta} \frac{d}{dr} \left[ \frac{1}{\lambda_r} \frac{d}{dr} \left( r \lambda_\theta \right) \right] = \frac{\Omega \left( \mathcal{A}_\perp - 2\mathcal{A}_\parallel \right)}{r \left( 1 + \mathcal{A}_\parallel \Omega r \right) \left( 1 + \mathcal{A}_\perp \Omega r \right)^3}. \tag{47}$$

To leading order in $\Omega r$,

$$\bar{K}(r) \simeq \frac{\Omega \left( \mathcal{A}_\perp - 2\mathcal{A}_\parallel \right)}{r}. \tag{48}$$

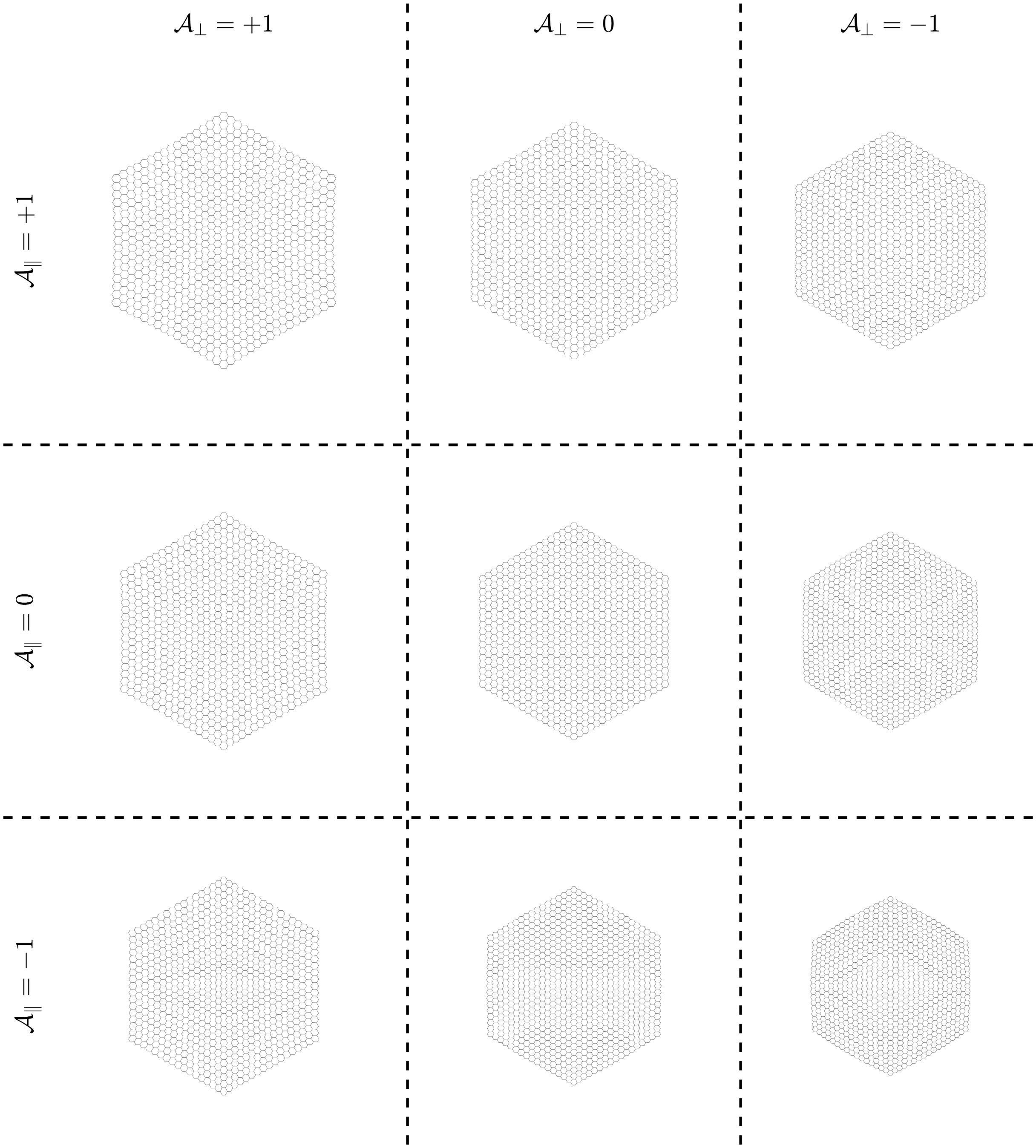

**Sup. Figure 22**: **Flow fields of regular hexagonal domains**. Amplified displacement of vertices highlighting the different trends for different values of $\mathcal{A}_\perp, \mathcal{A}_\parallel = 1, 0, -1$, with coarsening grid of 4. The location of each vertex is set by $x_i = X_i + cu_i$, where $c = 400$. Scale is consistent with Sup. Fig. **23**.

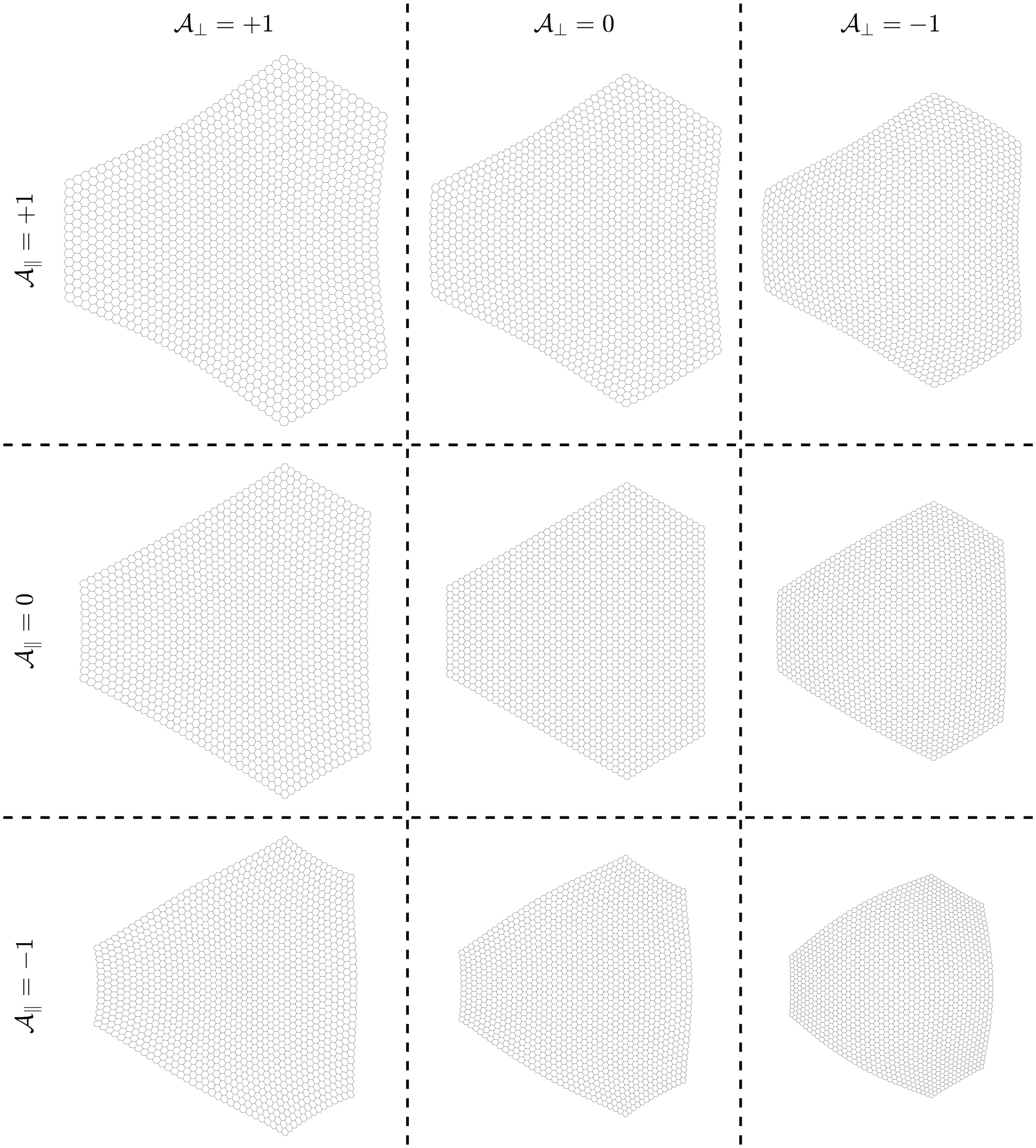

**Sup. Figure 23**: **Flow fields of uneven hexagonal domains**. Amplified displacement of vertices highlighting the different trends for different values of $\mathcal{A}_\perp, \mathcal{A}_\parallel = 1, 0, -1$, with coarsening grid of $4$. The location of each vertex is set by $x_i = X_i + cu_i$, where $c = 400$. Scale is consistent with Sup. Fig. **22**.

For the parameter choice used in the calculations, this reduces to $\bar{K} \simeq 3\Omega/r$, which is positive. At $r = R = 400\,\mathrm{nm}$, the leading-order value is $1.31 \times 10^{-8}\,\mathrm{nm}^{-2}$ ($0.0131\,\mathrm{\mu m}^{-2}$).

Equations (47)–(48) describe the preferred metric of the central springs only. They do not give the Gaussian curvature of the simulated configuration: all simulated nodes remain in a plane, so the embedded configuration has zero Gaussian curvature and carries in-plane incompatibility stress instead. The unchanged angular targets and diagonal springs provide an additional incompatibility not captured by the central-spring metric alone.

# Supplementary Section 12: Naïve unrelaxed estimate of the growth-front-induced diagonal mismatch

We next estimate when the energy stored in the diagonal interlayer springs becomes comparable to the leading energy associated with the tilt-induced intralayer target strain. The calculation is performed for a local, unrelaxed four-vertex configuration consisting of two neighboring vertices in each layer. The intralayer bonds are assumed to remain at their three-dimensional rest lengths, while their orientations follow the local growth-front geometry. Elastic relaxation, boundary effects, angular interactions, and non-affine deformations are not included here, and are considered in Sec. 13.

The three-dimensional rest length of an intralayer nearest-neighbor bond is denoted by $d$, the axial separation between the layers is $h$, and both directed diagonal springs have the rest length

$$\ell_{d,0} = \sqrt{h_0^2 + d^2}. \tag{49}$$

**Growth-front profile.** The weak longitudinal deficiency associated with the helical geometry is assumed to accumulate during growth, due to the relative stiffness of longitudinal bonds ($k_z/k_{\mathrm{NN}} = 10^3$). Here, we consider the limiting case in which this deficiency is fully accumulated relative to the twisted reference lattice. In a complete elastic response, only a fraction of this geometrical deficiency may remain in the growth-front shape. After a contour-growth length $L$, the unrelaxed front is taken to have the axisymmetric profile

$$f(r, L) = L \left[ \frac{1}{\sqrt{1 + \Omega^2 r^2}} - 1 \right], \tag{50}$$

where $r$ is the radial distance from the twist axis and $\Omega$ is the twist rate. Its radial derivative is

$$\frac{\partial f}{\partial r} = -\frac{L\Omega^2 r}{(1 + \Omega^2 r^2)^{3/2}}. \tag{51}$$

For $\Omega r \ll 1$,

$$f(r, L) \simeq -\frac{1}{2} L\Omega^2 r^2, \qquad \frac{\partial f}{\partial r} \simeq -L\Omega^2 r. \tag{52}$$

We use the laboratory cylindrical basis $\{\widehat{\mathbf{e}}_r, \widehat{\mathbf{e}}_\theta, \widehat{\mathbf{e}}_z\}$. Let $\psi$ denote the angle between the horizontal projection of an intralayer bond and the radial direction. The variation of the front height across the bond gives, to first order in the bond length, $B_z = \frac{\partial f}{\partial r} B_r$. Requiring the full three-dimensional bond to remain at its rest length, $|\mathbf{B}| = d$, gives

$$\mathbf{B} = \frac{d}{\sqrt{1 + \left(\frac{\partial f}{\partial r}\right)^2 \cos^2 \psi}} \left[ \cos\psi \, \widehat{\mathbf{e}}_r + \sin\psi \, \widehat{\mathbf{e}}_\theta + \frac{\partial f}{\partial r} \cos\psi \, \widehat{\mathbf{e}}_z \right]. \tag{53}$$

For a purely azimuthal bond, $\psi = \pi/2$, one has $B_z = 0$. Such a bond receives no direct contribution from the radial slope of an axisymmetric front. The growth-front contribution is maximal for a radially aligned bond, $\psi = 0$.

**Four-vertex geometry.** Let the midpoint of the lower intralayer bond be

$$\mathbf{M}^- = r\widehat{\mathbf{e}}_r + f(r, L)\widehat{\mathbf{e}}_z. \tag{54}$$

The two lower-layer vertices are

$$\mathbf{x}_i^- = \mathbf{M}^- - \frac{\mathbf{B}}{2}, \qquad \mathbf{x}_j^- = \mathbf{M}^- + \frac{\mathbf{B}}{2}. \tag{55}$$

The upper layer is obtained by rotating the lower layer through the angle $\Omega h$ about the $z$ axis and translating it by $h$ along $\widehat{\mathbf{e}}_z$. Its bond midpoint is therefore

$$\mathbf{M}^+ = R_{\Omega h} \left(r\widehat{\mathbf{e}}_r\right) + \left[f(r, L) + h\right] \widehat{\mathbf{e}}_z, \tag{56}$$

where $R_{\Omega h}$ denotes rotation by $\Omega h$ about the $z$ axis. The upper intralayer bond is the rotated copy $R_{\Omega h}\mathbf{B}$, and its vertices are

$$\mathbf{x}_i^+ = \mathbf{M}^+ - \frac{R_{\Omega h}\mathbf{B}}{2}, \qquad \mathbf{x}_j^+ = \mathbf{M}^+ + \frac{R_{\Omega h}\mathbf{B}}{2}. \tag{57}$$

Both intralayer bonds have the same three-dimensional length $d$. The two directed diagonals are:

$$\mathbf{D}_+ = \mathbf{x}_j^+ - \mathbf{x}_i^-, \qquad \mathbf{D}_- = \mathbf{x}_i^+ - \mathbf{x}_j^-. \tag{58}$$

Defining the midpoint return vector

$$\mathbf{C} = \mathbf{M}^+ - \mathbf{M}^-, \tag{59}$$

one obtains

$$\mathbf{C} = r\left[\cos(\Omega h) - 1\right]\widehat{\mathbf{e}}_r + r\sin(\Omega h)\widehat{\mathbf{e}}_\theta + h\widehat{\mathbf{e}}_z, \tag{60}$$

and

$$\mathbf{D}_\pm = \mathbf{C} \pm \frac{\mathbf{B} + R_{\Omega h}\mathbf{B}}{2}. \tag{61}$$

**Radially aligned bond.** For a ballpark estimate, we now restrict the calculation to an intralayer bond whose horizontal projection is radial, $\psi = 0$. This orientation maximizes the contribution from the growth-front slope. It also eliminates the leading flat-twist contribution to the difference between the two diagonal lengths, because the radial intralayer bond has no azimuthal component. Using the leading parabolic expression, $\frac{\partial f}{\partial r} \simeq -L\Omega^2 r$, the radially aligned intralayer bond is

$$\mathbf{B} = \frac{d}{\sqrt{1 + L^2\Omega^4 r^2}}\left(\widehat{\mathbf{e}}_r - L\Omega^2 r\,\widehat{\mathbf{e}}_z\right). \tag{62}$$

and its vertical component is

$$B_z = -\frac{dL\Omega^2 r}{\sqrt{1 + L^2\Omega^4 r^2}}. \tag{63}$$

The part of the squared diagonal lengths that changes sign between $\mathbf{D}_+$ and $\mathbf{D}_-$ is determined by

$$\mathcal{Q} = \mathbf{C} \cdot \frac{\mathbf{B} + R_{\Omega h}\mathbf{B}}{2}. \tag{64}$$

For a radially aligned bond, the azimuthal component of $\mathbf{B}$ vanishes. The in-plane contribution to this scalar product therefore cancels, leaving

$$\mathcal{Q} = hB_z. \tag{65}$$

To leading order in the diagonal length changes,

$$\delta\ell_{d,\pm} \equiv |\mathbf{D}_{\pm}| - \ell_{d,0} \simeq \pm \frac{\mathcal{Q}}{\ell_{d,0}}. \tag{66}$$

Substitution of Eq. (63) gives

$$\delta\ell_{d,\pm} \simeq \mp \frac{hd}{\ell_{d,0}} \frac{L\Omega^2 r}{\sqrt{1 + L^2\Omega^4 r^2}} \simeq \mp \frac{hd}{\ell_{d,0}} L\Omega^2 r, \tag{67}$$

where the last transition uses the crossover estimated below, reading $L\Omega^2 r \ll 1$. The two diagonals are stretched and compressed by equal amounts at this order. Their signed length changes cancel, while their elastic energies add.

**Diagonal energy.** The total energy stored in the two diagonal springs is

$$U_d(r, L) = \frac{k_{\mathrm{diag}}}{2} \left[ (\delta\ell_{d,+})^2 + (\delta\ell_{d,-})^2 \right] \simeq k_{\mathrm{diag}} \frac{h_0^2 d^2}{\ell_{d,0}^2} L^2 \Omega^4 r^2, \tag{68}$$

where $k_{\mathrm{diag}}$ is the diagonal spring stiffness.

**Flat tilt-induced intralayer energy.** We compare the diagonal energy with the unrelaxed intralayer energy produced by the linear tilt-induced target strain in the flat configuration. The target length change due to the linear tilt coupling is

$$\delta d^{\star}_{\mathrm{tilt}} \simeq d\, \mathcal{A}\, \Omega r, \tag{69}$$

where $\mathcal{A}$ is the tilt-stretch amplitude scale, $\mathcal{A} = 1$ for the reference amplitude set $(\mathcal{A}_{\perp}, \mathcal{A}_{\parallel}) = (1, -1)$ of Eq. (44). In the unrelaxed flat configuration, each spring has energy of

$$U_{\mathrm{tilt}}(r) \simeq k_{\mathrm{NN}} d^2 \mathcal{A}^2 \Omega^2 r^2, \tag{70}$$

where $k_{\mathrm{NN}}$ is the intralayer nearest-neighbor spring stiffness.

**Energy crossover.** The ratio between the growth-front-induced diagonal energy and the flat tilt-induced intralayer energy is

$$\frac{U_d}{U_{\text{tilt}}} \simeq \frac{k_{\text{diag}}}{k_{\text{NN}}} \frac{h_0^2}{\ell_{d,0}^2} \frac{L^2 \Omega^2}{\mathcal{A}^2}. \tag{71}$$

The two energy scales become comparable when this ratio is of order unity. The corresponding length scale reads

$$L_{\text{cross}} \simeq \frac{\ell_{d,0}}{h_0 \Omega} |\mathcal{A}| \sqrt{\frac{k_{\text{NN}}}{k_{\text{diag}}}}. \tag{72}$$

The explicit factors of $r$ cancel because, within this leading local estimate, both energies are proportional to $r^2$. This cancellation is used only to estimate the crossover length. It does not determine the radial energy distribution after elastic relaxation. The same-site interlayer bonds join points at the same radius. Therefore, the axisymmetric growth-front height cancels from their lengths, and their mismatch is independent of $L$.

**Numerical estimate.** Using the experimental parameters and the model parameters $|\mathcal{A}| = 1$ and $\frac{k_{\text{diag}}}{k_{\text{NN}}} = 0.01$, Eq. (72) gives $L_{\text{cross}} \simeq 6\,\text{mm}$. Softer diagonal (shear) terms would increase this value and vice versa. At the crossover, the magnitude of the local growth-front slope is

$$\left| \frac{\partial f}{\partial r} \right|_{\text{cross}} \simeq L_{\text{cross}} \Omega^2 r \simeq \frac{\ell_{d,0}}{h} |\mathcal{A}| \sqrt{\frac{k_{\text{NN}}}{k_{\text{diag}}}} \Omega r. \tag{73}$$

At a representative radius $r = 400\,\text{nm}$, $\left| \frac{\partial f}{\partial r} \right|_{\text{cross}} \simeq 7.28 \times 10^{-3}$, which corresponds to an inclination of approximately $0.417^\circ$. The magnitude of the front height relative to the center is $|f(r, L_{\text{cross}})| \simeq \frac{1}{2} L_{\text{cross}} \Omega^2 r^2$, and in the relevant experimental parameters $|f(400\,\text{nm}, L_{\text{cross}})| \simeq 1.46\,\text{nm}$. Thus, within this crude unrelaxed estimate, the growth-length-dependent crossover is controlled by the diagonal springs and occurs at the scale of millimetric accumulated growth. At this crossover, the growth front remains weakly sloped. The local inclination is below one degree throughout the representative radial range and the height difference between the center and the edge is less than a single protein. Notice that at such low curvature the energy associated with the deviation of an hexagonal vertex angle from $2\pi/3$ is negligible compared with the other terms.

The above estimate identifies the competition and its crossover scale, but it evaluates both energies without relaxation and ignores the domain shape. The next section measures both channels on the relaxed lattice, where the flat tilt energy and the front-loaded diagonal energy are quantified as shape dependent functions. The competition between these different response modes results in a quantitative selection principle. The crossover scaling of Eq. (71) is recovered there at the level of the full selection (Sec. 13.4).

# Supplementary Section 13: Grand-potential selection of the cross-sectional shape and size

The preceding sections established the two ingredients of the growth mechanism: a transverse tilt-coupling of the target metric that results in a certain elastic energy distribution, and a curving growth front whose accumulated longitudinal deficiency loads the diagonal (shear) links that may give rise to another pattern. The morphing mechanism is the competition of these two preferences. As we will demonstrate below, the transverse frustration prefers the triangle, while the frustration resulting from the curving growth front prefers the hexagon and grows quadratically with accumulated length. Here, each pair of transverse layers is treated as an open system that may exchange proteins with the surrounding solution while it assembles on the existing front, and the selected cross-section at accumulated growth length $L$ is the shape and size that jointly minimize a grand potential per pair of layers. We do not consider within this model thermodynamic fluctuations of the cross-section area and shape, but rather the minimum. One calculation then produces, from one energy, the entire morphological program observed along the filament: a triangular habit followed by a continuous triangle-to-hexagon transition, and a concurrent monotonic taper of the cross-sectional area at fixed twist. It is a quasi-equilibrium layer-selection model as it does not consider phenomena such as kinetic trapping, inheritance of the previous boundary, nucleation barriers, or hysteresis. In addition, as in the previous models, the twist is held constant throughout the shaft as an external constraint. The section is organized around three numerical results: the flat-layer energetics (Sup. Fig. **24**), the growth-front energy increment (Sup. Fig. **25**), and the selection itself with its uncertainty analysis (Sup. Fig. **26**). The validity of the underlying quasi-invariant reduction is quantified in Sec. 13.5, and numerical procedures and fitted coefficients are collected in Sec. 13.6, so that the model can be read without them.

The diagonal stiffness is not measured experimentally. We therefore carry out the full analysis at four values, $k_{\mathrm{diag}}/k_{\mathrm{NN}} = 0.01$, $0.025$, $0.05$ and $0.1$, and treat the dependence on this ratio as a measured scaling law of the model (Sec. 13.4 and Table **2**). The figures and quoted numbers present $k_{\mathrm{diag}}/k_{\mathrm{NN}} = 0.05$ (unless specified otherwise), for which the predicted transition completes over about a millimeter at the measured twist rate, which is of the scale of the spicule. The presentation is not a fit. Every qualitative feature below is shared across the solved range, the quantitative dependence is reported in Sec. 13.4, and the observed rate itself bounds the ratio from above through the threshold identified there. The uncalibrated tilt amplitudes are varied in the same way, and their sensitivity is reported alongside.

## 13.1 The flat layer: shape function and size scaling

The following subsection measures the transverse energy shape- and size-dependency. We quantify the elastic energy of a pair of flat layers as a function of their shape and size. Domains are clipped from a honeycomb lattice along a one-parameter family of alternating-edge polygons interpolating from the regular hexagon ($s = 0$), through uneven hexagons with alternating long and short edges, to the triangle ($s = 1$). The interpolation is defined as

$$s = (L_{\text{long}} - L_{\text{short}})/L_{\text{long}}, \tag{74}$$

where $L_{\text{short}}$ and $L_{\text{long}}$ are the lengths of the short and long edges of the domain, respectively. These domains are relaxed with the elastic terms, stiffness ratios and solution procedure of Sec. 7.2, with the directional tilt-stretch targets of Eq. 44 at amplitudes $\mathcal{A}_{\perp} = 1$, $\mathcal{A}_{\parallel} = -1$. The cross-sectional shape family is chosen to maintain threefold symmetry and keep straight edges and convexity, and is consistent with the observed domains up to experimental noise. We do not consider within this model symmetry-breaking domain shapes. The relaxed energies of an ensemble of such domains, with areas spanning nearly two decades ($5 \times 10^4$ to $3.5 \times 10^6\,\text{nm}^2$), are reduced to a smooth law in three steps. For each solved domain we form the raw frustration coefficient $\tilde{c} \equiv E_0/(\Omega^2 A^2)$, the energy stripped of its expected twist and size scaling. This quadratic energy scaling is expected for a non-Euclidean metric embedded in flat space[16] and verified numerically for the current system next. If the energy was exactly quadratic in the area, $\tilde{c}$ would depend on the shape alone. It very nearly is: a free fit of the size exponent at fixed shape gives $E_0 \propto A^p$ with $p = 2.0103 \pm 0.0016$ (Sup. Fig. **24**c). The small residual size dependence is isolated in Sup. Fig. **24**d, which plots $\tilde{c}(s, A)$ normalized to its largest-area value: for every shape, $\tilde{c}$ falls by a few percent toward small areas, and all shapes collapse onto the single boundary-strip form

$$E_0(s, A) = \Omega^2 \, c(s) \, A^2 \left[ 1 - \frac{\ell \, \bar{b}(s)}{\sqrt{A}} \right], \tag{75}$$

with one width $\ell = 2.90 \pm 0.17\,\mathrm{nm}$, where $\bar{b}(s) = P/\sqrt{A}$ is the dimensionless perimeter of the polygon family, rising from $3.72$ (hexagon) to $4.56$ (triangle). Vertices within a strip of about one lattice row along the free boundary carry no (or less) frustration load, because their bonds terminate at the boundary. Thus, perimeter-rich domains are relatively cheaper. The bulk shape function $c(s)$ of Eq. (75) is then the infinite-area limit of $\tilde{c}$, shown in Sup. Fig. **24**b. It falls monotonically by a factor $0.818$ from the hexagon to the triangle. The flat frustration prefers the triangle, consistent with the triangular habit of the main shaft and with the relaxed energy-density maps of the family (Sup. Fig. **24**a), in which the acute corners are strain-relieved. Finally, Sup. Fig. **24**e quantifies how well individual domains obey the law: after removing Eq. (75), single clipped domains scatter by $\sigma = 0.15\%$, a discreteness effect, as the lattice can only be clipped at whole sites, so domains at nominally identical $(s, A)$ differ by fractions of a boundary row. This scatter is the noise floor of the flat-layer measurement: it sets the uncertainty of the fitted $c(s)$ curve ($0.02\%$) and is among the coefficient errors propagated through the full selection in Sec. 13.4.

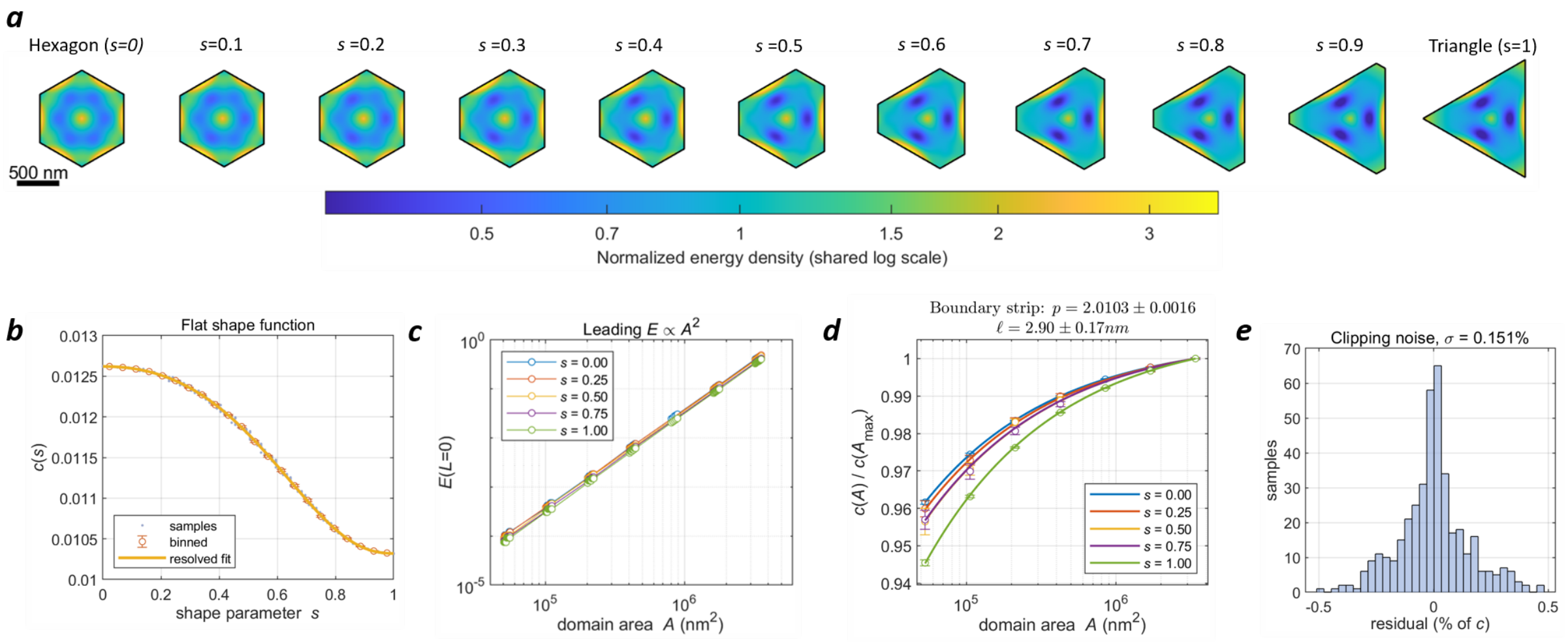

**Sup. Figure 24**: **The flat layer: shape function and size scaling.** (**a**) Relaxed elastic energy density of the flat domain family, from the regular hexagon ($s = 0$) to the triangle ($s = 1$), on a shared logarithmic scale at constant area, normalized to the mean energy at $s = 1$. (**b**) The flat shape function $c(s)$, the infinite-area limit of the raw coefficient $\tilde{c} = E(L = 0)/(\Omega^2 A^2)$: individual samples, binned means, and the resolved smooth fit. $c$ falls by a factor $0.818$ from hexagon to triangle. (**c**) Leading size scaling: at fixed shape, $E(L = 0) \propto A^p$ with $p = 2.0103 \pm 0.0016$. (**d**) The residual size dependence of the raw coefficient $\tilde{c}$, normalized per shape to its largest-area value: all shapes collapse onto the boundary-strip form of Eq. (75) with a single width $\ell = 2.90 \pm 0.17\,\mathrm{nm}$. (**e**) Scatter of individual clipped domains about the fitted law ($\sigma = 0.15\%$), the discreteness noise floor of the ensemble, propagated as a coefficient error in Sec. 13.4.

## 13.2 The growth increment: a one-parameter frustration law

To quantify the energy added by the curvature of the growth front, we repeat the honeycomb minimization with the layer constrained to the accumulated axisymmetric front of Sec. 12. For every current projected vertex position $\boldsymbol{q}_i$, each layer is confined to the accumulated front at its own growth length: the lower layer to

$$\boldsymbol{x}_i^- = \big(q_{ix},\, q_{iy},\, f(|\boldsymbol{q}_i|, L)\big), \qquad f(r, L) = L\left[(1 + \Omega^2 r^2)^{-1/2} - 1\right], \tag{76}$$

and the upper layer, its in-plane copy rotated by $\Omega h_0$, to the front at $L + h_0$, translated by the globally relaxed separation $h$. The directional tilt-stretch targets are evaluated on the projected in-plane bonds, and all elastic terms, stiffness ratios, and the solution procedure are those of Sec. 7.2 with the targets of Sec. 11. Each domain is solved on a ladder of growth lengths up to $L = 4\,\mathrm{mm}$. The energy added by the front collapses, for every shape and size, onto a single quadratic law (Sup. Fig. **25**b),

$$\begin{aligned} E(s, A, L) - E_0(s, A) &= \Omega^2\, \hat{c}(s)\, A^2\, w(L, \Omega) \left[1 + \frac{\rho_P}{\rho_A} \frac{\bar{b}(s)}{\sqrt{A}}\right], \\ w(L, \Omega) &= \Omega^2 \left[\tilde{L}^2 - \left(\tfrac{h_0}{2}\right)^2\right] = \Omega^2 L\,(L + h_0), \end{aligned} \tag{77}$$

where $\tilde{L} = L + \frac{h_0}{2}$, so that the growth history enters through one dimensionless scalar weight, $w(L, \Omega) \simeq \Omega^2 L^2$. The pair of layers spans the growth interval $[L, L + h_0]$ and its increment is quadratic about the interval's midpoint, $\tilde{L}$. The bracket is the finite-size correction of the increment, and it differs from the boundary strip of Eq. (75): the front loads each interlayer diagonal directly, so the increment of a finite domain is proportional to the number of diagonals it holds, which follows the counting law $B = \rho_A A + \rho_P P$, with $\rho_A$ the bulk bond density and $\rho_P < 0$ the deficit of bonds cut by the boundary. This is a counting effect rather than an elastic one, and the size-resolved increments confirm it: dividing them by the counted interlayer bonds removes their residual size dependence, while dividing by the area does not (Sec. 13.6). The $\Omega^4$ factorization in Eq. (77) was verified numerically (see Sec. 13.6). Neither the additive split nor the factorization in Eq. (77) is imposed. Every $(s, A, \tilde{L})$ state is an independent minimization on its own front, so the law asserts three separations, each with a mechanism. First, the increment is a single quadratic in $\tilde{L}$: the front profile is linear in $\tilde{L}$ and its slope stays small on the whole ladder, so the bond mismatches it induces are linear in $\tilde{L}$ and their relaxed harmonic energy is quadratic. Second, the diagonal energy is loaded by two sources, the $L$-independent mismatch of the fixed twist and the front mismatch proportional to $\tilde{L}$, and their product could add a term linear in $\tilde{L}$ that would break the additive split. It does not: around each vertex the two mismatches vary with bond orientation as $\sin\alpha$ and $\cos\alpha$ (Eqs. 32 and 53), so their product sums to zero over the three orientations, and the measured increments are linear in $w$ through the origin (Sup. Fig. **25**b). Third, the minimized conformations differ at each curvature, and this conformational response could couple the two sources at second order. The bounds on all three, measured on the ensemble, are given in Sec. 13.6. Additivity, the factorization and the single weight $w(\Omega, L)$ hold at the sub-percent level over the full solved range, deep into the front-dominated regime, where the increment exceeds the flat energy sixteen- to twenty-four-fold at the largest $L$ value.

The amplitude $\hat{c}(s)$, measured from the slopes in Sup. Fig. **25**b and shown in Sup. Fig. **25**c, rises by a factor $1.198$ from the hexagon to the triangle. Thus, the growth-front frustration, carried by the diagonal shear links, prefers the hexagon. The two shape functions are compared directly in Sup. Fig. **25**d. Their opposition is the engine of the morphological transition. At small $w$ the flat term dominates and the triangle is favored. As $w$ grows quadratically in the accumulated length, the growth term progressively penalizes the triangle until the preference reverses. This is the quantitative form of the crossover argument of Sec. 12.

## 13.3 Selection of shape and size along the growth

With both energies reduced to smooth measured laws, we pose the selection. A newly assembling layer at accumulated growth length $L$ exchanges proteins with the solution, so its preferred state minimizes the grand potential

$$
\begin{aligned}
\Phi(s, A; L) =& \Omega^2 A^2 \left[ c(s) \left( 1 - \frac{\ell\, \bar{b}(s)}{\sqrt{A}} \right) + \hat{c}(s)\, w(L, \Omega) \left( 1 + \frac{\rho_P}{\rho_A} \frac{\bar{b}(s)}{\sqrt{A}} \right) \right] \\
& + \gamma\, \lambda\, \bar{b}(s) \sqrt{A} - \mu \left( n_A A + n_P \sqrt{A} \right) \\
=& \Omega^2 A^2 \left[ c(s) + \hat{c}(s)\, w(L, \Omega) \right] + \gamma\, \lambda\, \bar{b}(s) \sqrt{A} - \mu n_A A + \mathrm{B.C.},
\end{aligned}
\tag{78}
$$

jointly over the shape $s$ and the area $A$ at each $L$, where $\mathrm{B.C.}$ stands for boundary corrections. The remaining terms account for the boundary and for the exchange with the solution: $\gamma$ is the energy penalty per missing bond at the boundary, $\lambda$ the shape-independent density of missing bonds per unit perimeter, $\bar{b}(s)$ the dimensionless perimeter of the unit-area polygon, $\mu$ the exchange chemical potential per vertex in solution, and $n_A$ and $n_P$ the area and perimeter coefficients of the particle count. All

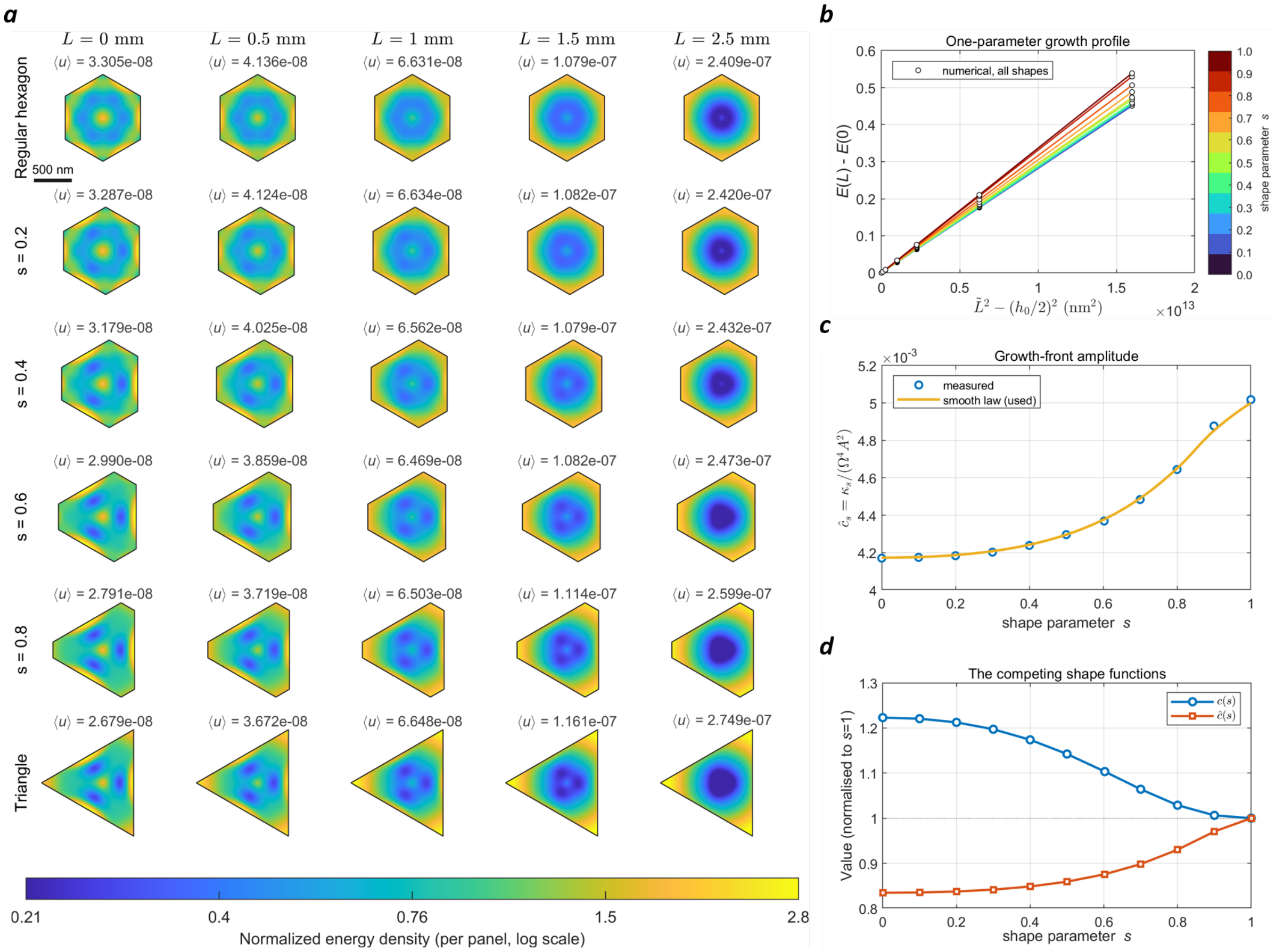

**Sup. Figure 25**: **The growth-front energy increment.** (**a**) Relaxed energy density across the shape family at equal area (rows, hexagon to triangle) and the mid-plane growth length (columns, $L$ from the flat limit to $2.5\,\mathrm{mm}$), each panel normalized to its mean $\langle u \rangle$ (printed above) on a shared logarithmic scale. (**b**) The energy increment $E(L)-E(0)$ against $w/\Omega^2 = \tilde{L}^2-(h_0/2)^2$ for all shapes: straight lines through the origin, establishing the one-parameter law of Eq. (77) up to $\tilde{L} = 4\,\mathrm{mm}$. (**c**) The growth-front amplitude $\hat{c}(s)$. For each domain, $\hat{c}$ is the slope of its line in (b) divided by $\Omega^4 A^2$. Shown are the measurements under bond normalization, together with the smooth law used in the selection. (**d**) The two competing shape functions, each normalized to its triangle value. The flat $c(s)$ falls by $\sim 18\%$ toward the triangle while the growth-front $\hat{c}(s)$ rises by $\sim 20\%$ toward the triangle.

counting coefficients are fitted clipping-geometry constants, reported in Sec. 13.6.

The structure of the competition is simple. The exchange term rewards added material linearly in $A$, while the frustration penalizes it quadratically, so a finite optimal area exists at every $L$. The quadratic coefficient $c + \hat{c}\,w$ grows along the growth, so the optimal area must fall. The same bracket that switches the preferred shape, therefore, also drives the taper.

The shape-size trajectory is invariant to a global rescaling of the domain size. Rescaling $\mu$ rescales every area along the trajectory uniformly and moves nothing else (Sec. 13.4). Calibration of the thermodynamic constants therefore reduces to setting one scale, and a single experimentally measured cross-section suffices to set it. We use a single measured uneven hexagonal domain of edges $\sim 780\,\mathrm{nm}$ and $\sim 310\,\mathrm{nm}$. The invariant trajectory states what fraction $x(s_{\mathrm{meas}})$ of its initial area a domain retains upon reaching that shape, so the one measurement fixes the initial area, $A(0) = A_{\mathrm{cham}}/x(s_{\mathrm{meas}})$, and with it the chemical potential, to which the equilibrium area is proportional. Because $x$ is read from the trajectory being calibrated, the construction is a fixed point, solved by iterating $\mu$ against the area the selection achieves. It converges in six iterations to $A(0) = 2.09\,\mathrm{\mu m}^2$, $\sim 2.5$ times the naïve polygon completion of the uneven domain. The construction is well posed precisely because of the invariance: the fraction curve does not depend on the scale being set. The anchor determines $\mu$, as stationarity of the anchored state in the area fixes it, with no residual freedom. The admissible region of Sup. Fig. **26**d confirms this determination by testing the anchored state against every competitor on a discrete shape-area grid. The finite height of the sliver, $3.5\%$ in $\mu$, is the area resolution of that scan, not a freedom of the model, and the propagation of the measured coefficient uncertainties into $\mu$ is carried separately by the ensemble underlying every reported band. The line tension, by contrast, is not calibrated to a value but rather bounded to an allowed range (Sup. Fig. **26**d). Its boundary term scales as $\sqrt{A}$ against the bulk terms’ $A$ and $A^2$, contributing $0.9\%$ of the exchange term at the calibrated size, so the selection is insensitive to $\gamma$ over most of its admissible range. The calibrated value fixes one representative trajectory, and every result below carries its envelope over the entire window, from the upper bound to the $\gamma = 0$ limit (band in Sup. Fig. **26**a), across which only the rate along $L$ shifts. Neither constant is tuned to the observations the model is later confronted with: $\mu$ is determined by the anchor, $\gamma$ is enveloped.

The resulting trajectory is shown in Sup. Fig. **26**. Over an initial stretch the selected shape is a triangle whose corners are chamfered by half a percent of the edge, $s^* = 0.995$, or three lattice spacings at the initial area. The two perimeter terms of Eq. (78) lower the energy at first order in the chamfer while the flat function resists only at second order, so the exact triangle is never selected, but the chamfer is below the experimental resolution and we refer to this state as the triangle. In softer-shear variants, $s^* = 1$ is selected exactly at $L = 0$. The shape parameter holds at this value until $L = 0.28\,\mathrm{mm}$, then descends continuously and completes to the regular hexagon at $L \simeq 1.6\,\mathrm{mm}$. The completion is generically discontinuous. The landscape of $\Phi$ near the end of the transition holds nearly degenerate competing minima, and the trajectory ends when these exchange stability. In the presented run the completion proceeds through a genuine discontinuity of $0.17$ in $s^*$, one jump stable across the coefficient ensemble. At smaller diagonal stiffness the same collapse is steep but continuous at the resolution of the shape grid (Sec. 13.4). The discontinuity itself is resolved at the presented stiffness, while its count across the coefficient ensemble is not, and we defer that status to the error analysis of Sec. 13.4. Concurrently, the preferred area falls monotonically across the solved range, with the particles per layer falling from $1.4 \times 10^5$ to $6.6 \times 10^3$ (Sup. Fig. **26**b). The same energy that changes the habit predicts the taper. The shape transition is not an artifact of the shrinking size, as repeating the minimization with the area frozen at its $L = 0$ value leaves the shape trajectory essentially unchanged (dashed curve in Sup. Fig. **26**a), so shape change and taper are two readouts of the same growing coefficient rather than causes of one another.

The trajectory is obtained by minimizing the fitted laws, so its optimality is established only to the accuracy of those laws. Two checks connect it back to the lattice. First, we return to the full honeycomb minimization at nine states on the trajectory. The clipped domain at each selected $(s^*, A^*)$ is built and relaxed on its growth front at its designated $L$. All nine states converge, and their relaxed energies agree with the fitted laws at these shapes, sizes and curvatures. The relaxed energy densities (Sup. Fig. **26**e) render the predicted program directly, showing the shrinking and chamfering of the cross-section. Since the laws describe the full ensemble with sub-percent residuals, they bound the grand potential of any competing lattice configuration to the same accuracy. The selected states are therefore optimal among lattice configurations up to competitors within this residual scatter of coefficients. This is shown in the bands displayed in Sup. Fig. **26**a.

Second, the resulting configurations test the first-order optimality condition on the raw lattice energies. The area stationarity of Eq. (78) reads, at leading order, $2\Omega^2[c + \hat{c}\,w]A = \mu n_A$, which rearranges to

$$\frac{E}{A} = \frac{\mu\, n_A}{2}. \tag{79}$$

A selected layer holds its elastic energy per unit area at half the exchange gain per unit area, at every stage of the growth. The total relaxed energies of the nine states, divided by their areas, that is, the mean energy density of each state, agree with this value to within $2.5\%$ along the entire trajectory, while the area itself falls sevenfold and the frustration coefficient rises by the same factor. The retreat in area compensates the growth of the frustration, exactly as the stationarity condition requires. Equal loading is the mechanical signature of the exchange equilibrium.

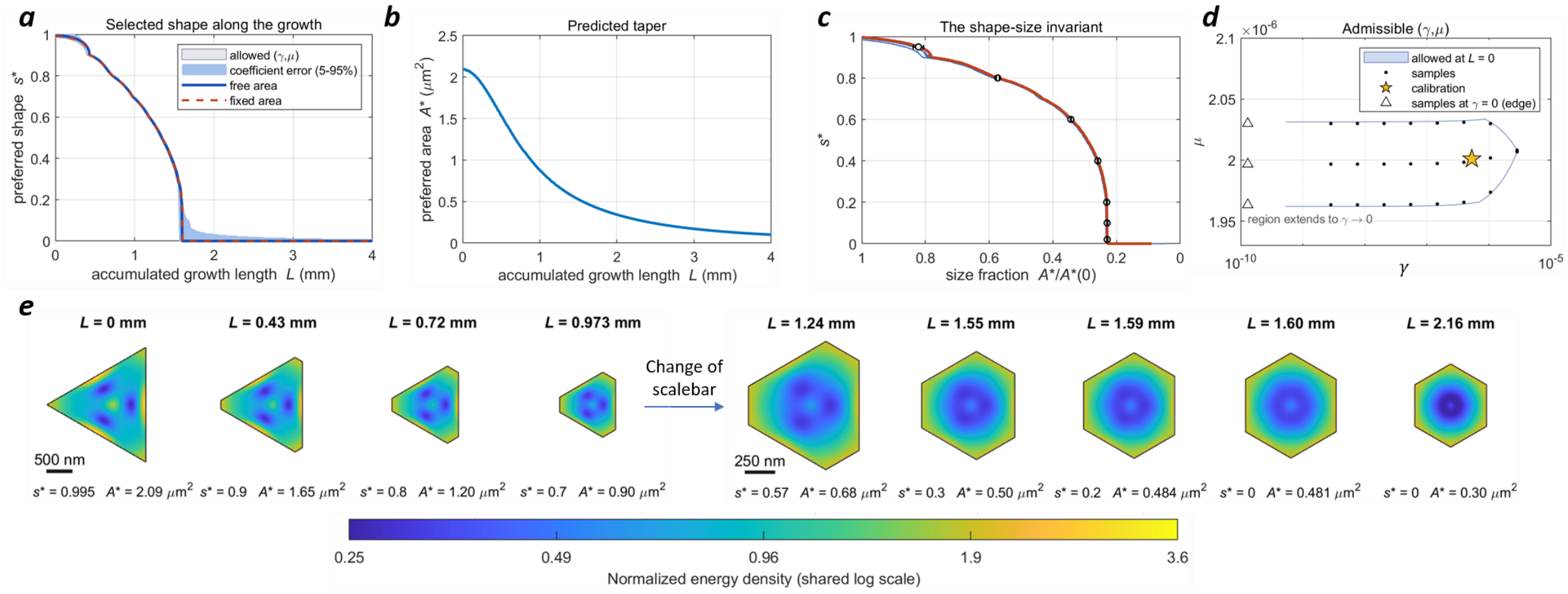

**Sup. Figure 26**: **Grand-potential selection along the growth.** (**a**) The selected shape $s^*(L)$: solid line, free-area minimization at the calibrated $(\gamma, \mu)$. Dashed, area frozen at its $L = 0$ value. Light band, the envelope over the entire admissible $(\gamma, \mu)$ region including the $\gamma \to 0$ limit. Darker band, the 5-95% envelope under resampling of the measured coefficients. (**b**) The predicted taper: preferred area $A^*(L)$ and particles per layer $N^*(L)$. (**c**) The shape-size invariant. Each admissible $(\gamma, \mu)$ sample yields a trajectory of selected shape $s^*(L)$ and selected area $A^*(L)$. Here the growth length is eliminated. Each thin curve plots $s^*$ against the size fraction $A^*/A^*(0)$, the selected area normalized by the same trajectory's area at $L = 0$, so growth proceeds from left (full initial cross-section, triangle) to right (shrunken cross-section, hexagon). The thick curve is the median over the samples. Circles mark the mean size fraction at which fixed shape levels are crossed, with horizontal bars giving the spread over the region. Trajectories that disagree in $L$ by a factor of two in panel (a) agree here to a few percent, and the hexagon is completed at $23.0 \pm 0.1\%$ of the initial area for every admissible $(\gamma, \mu)$. (**d**) The admissible $(\gamma, \mu)$ region in which the calibrated $L = 0$ state is the grand-potential minimum: $\mu$ is pinned to a percent-level window while $\gamma$ is bounded only from above. The region extends to $\gamma \to 0$ (edge samples marked by triangles). (**e**) Full lattice minimizations at nine states on the trajectory: relaxed energy density of the selected domain at its designated $L$, each normalized to the mean energy density of the initial state at $L = 0$. The equal loading law holds to $2.5\%$ while the area falls sevenfold. The selected $s^*$ and $A^*$ are annotated. The trajectory states are rendered in two spatial windows with a scale bar each.

### 13.3.1 Comparison with the observed filament

The model reproduces the observed morphological sequence along the main shaft: an initial stretch of triangular habit, a transition through uneven-hexagonal intermediates to the regular hexagon, and a concurrent reduction of the cross-sectional area, all at fixed imposed twist. Three quantitative aspects require care.

First, the position of the transformation. The Bragg measurement gives a twist rate of $0.12^\circ/\mathrm{µm}$, within $20\%$ of the modeled $0.1^\circ/\mathrm{µm}$, and the growth length enters the selection only through $w \simeq (\Omega L)^2$, so all growth lengths scale as $1/\Omega$, up to corrections of relative order $h_0/L$ and the measured twist dependence of the amplitudes (Sec. 13.2), both below $10^{-3}$ here. At a fixed anchoring area the energy scales $\mu$ and $\gamma$ scale as $\Omega^2$. At the measured twist rate the presented stiffness keeps the triangular habit over the first $0.2\,\mathrm{mm}$ and completes the hexagon at $1.3\,\mathrm{mm}$. The imaged spicule is about $1\,\mathrm{mm}$ long, approximately triangular over most of its length, and hexagonal at the end of the stretch analyzed below, so the scale of the program is that of the shaft. By the crossover scaling of Sec. 12, $L^* \propto \Omega^{-1}|\mathcal{A}|\sqrt{k_{\mathrm{NN}}/k_{\mathrm{diag}}}$ (verified at the selection level in Sec. 13.4), completing much sooner would require a diagonal stiffness at or beyond the threshold of Sec. 13.4, where the initial triangular habit itself is lost. The observed position therefore brackets the one uncalibrated stiffness from above.

Second, the width of the transformation. In the model the selected shape descends gradually, from $s^* \simeq 0.8$ at about $0.6\,\mathrm{mm}$ to the completion jump at $1.3\,\mathrm{mm}$ (measured-rate units). In the imaged stretch (Sup. Fig. **27**a) the same descent, from $s \simeq 0.8$ to the regular hexagon, takes place within about $50\,\mathrm{µm}$, more than ten times faster, and the intermediate shapes of the model's gradual branch are only briefly represented. The width scales with the stiffness as the position does, so no admissible $k_{\mathrm{diag}}$ sharpens the descent while keeping its position. The landscape of $\Phi$ near the end of the trajectory holds nearly degenerate competing minima and the model's own completion is a jump (Sec. 13.3). The sudden observed transition is what a system that leaves the gradual branch early, through a discontinuous change of the layer shape, would produce. A quasi-equilibrium selection without nucleation barriers or hysteresis cannot decide between the two, and the position of the jump, not the gradual branch, is the robust content of the model here.

Third, the areas of the domains. Thirty-three cross-sections of the spicule, $2.5\,\mathrm{µm}$ apart along an $80\,\mathrm{µm}$ stretch of the shaft that contains the transition, were fitted with the alternating-edge hexagon of the model family. We compare the segmented domains by setting the threshold on the reconstructed object modulus to both $0.5$ and $0.3$. The sequence is ordered against the direction of the growth: the first imaged section is an almost regular hexagon and the last is the most triangular, so the growth length $L$ of the model decreases with the position $z$ along the stretch, the hexagonal end is the later-grown one, and the triangular regime that occupies most of the shaft precedes the stretch, where no area reconstruction is available. Along the stretch (Sup. Fig. **27**a,b) the shape parameter runs from $s \simeq 0.03$, a regular hexagon of edge 420 to $450\,\mathrm{nm}$, through an intermediate stretch at $s \simeq 0.4$ to $0.6$, to $s \simeq 0.8$. No exact triangle is in the imaged stretch. The area rises with $s$, from $0.455\,\mathrm{\mu m}^2$ in the hexagonal sections to $0.65$ to $0.75\,\mathrm{\mu m}^2$ at $s \simeq 0.7$, and the rise coincides with the shape change: the largest step in $A$, between $z - z_1 = 42.5$ and $47.5\,\mathrm{\mu m}$, is where $s$ jumps from $0.3$ to $0.6$. Read in the direction of growth, the section tapers as it turns from triangular to hexagonal, as the model predicts.

The shape-size invariant of Sec. 13.4 predicts the area at every shape relative to the area at any other shape, with no free parameter. The two thermodynamic constants set only the overall scale, which we remove by normalizing to the mean area of the hexagonal sections. Sup. Fig. **27**c compares $A/A_{\mathrm{hex}}$ with $x(s)/x_{\mathrm{hex}}$ over the admissible $(\gamma, \mu)$ region. Up to $s \simeq 0.65$ the measured areas follow the prediction to a good degree. The hexagonal plateau, on which the model's area stays within $1\%$ of the completed hexagon out to $s \simeq 0.2$ because the completion is a jump in $s$ at nearly constant area, is observed as such: the twelve sections with $s < 0.26$ have $A/A_{\mathrm{hex}} = 1.00 \pm 0.06$. The rise is observed at the predicted position and slope, $A/A_{\mathrm{hex}} = 1.35$ against $1.50$ at $s \simeq 0.6$ and $1.51$ against $1.88$ at $s \simeq 0.7$. Beyond $s \simeq 0.65$ the measured area stops rising and stays at $1.4$ to $1.6$ times the hexagon out to $s \simeq 0.8$, where the invariant predicts $2.4$. Both intensity thresholds give the same ratios to $2\%$ while shifting every absolute area by $18\%$, so the comparison is weakly dependent on the segmentation threshold.

The saturation of the area at large $s$ is not within reach of the model's parameters. The invariant is the same for every admissible $(\gamma, \mu)$ to a few percent (the band in Sup. Fig. **27**c), and across the stiffness and amplitude families of Table **2** the taper only steepens as $k_{\mathrm{diag}}$ decreases, the completion fraction falling from $0.23$ at the presented stiffness to $0.135$ at $k_{\mathrm{diag}}/k_{\mathrm{NN}} = 0.01$. The presented stiffness is already close to the shallowest taper the model produces. The discrepancy therefore points at the assumptions of the selection rather than at its parameters. One possible explanation is that the quasi-static assumption breaks in the regime of faster change in area and domain shape. In addition, the calibration holds the exchange chemical potential $\mu$ constant along the growth, and the selected area is proportional to $\mu$ while the selected shape, which minimizes $c + \hat{c}\,w$, does not depend on it. A $\mu$ that increases along the growth, possibly due to interactions with the silica glass, reduces the area of the triangular sections relative to the hexagon without changing the shape trajectory. We have no independent measure of the supersaturation along the growth to test this. On the experimental side, the acute corners of the sections beyond $s \simeq 0.7$ are the least well resolved by the segmentation: their short edges are $150$ to $250\,\mathrm{nm}$, a few times the slice resolution, and the five sections with $s > 0.75$ scatter by $20\%$ in area within $10\,\mu m$, faster than any variation the model allows. The section-to-section scatter of about $\pm 7\%$ elsewhere sets the precision of the comparison. Within it, the model accounts for the hexagonal plateau and for the onset, position and slope of the taper through the transition, and overpredicts the area of the most triangular sections by up to a factor $1.6$. Finally, the size-fraction curve inherits the uncalibrated tilt-coupling amplitudes $\mathcal{A}_\perp = 1$, $\mathcal{A}_\parallel = -1$, chosen for definiteness rather than fitted. Across the amplitude variants of Table **2** the predicted ratios move by a few percent, well inside the measured scatter.

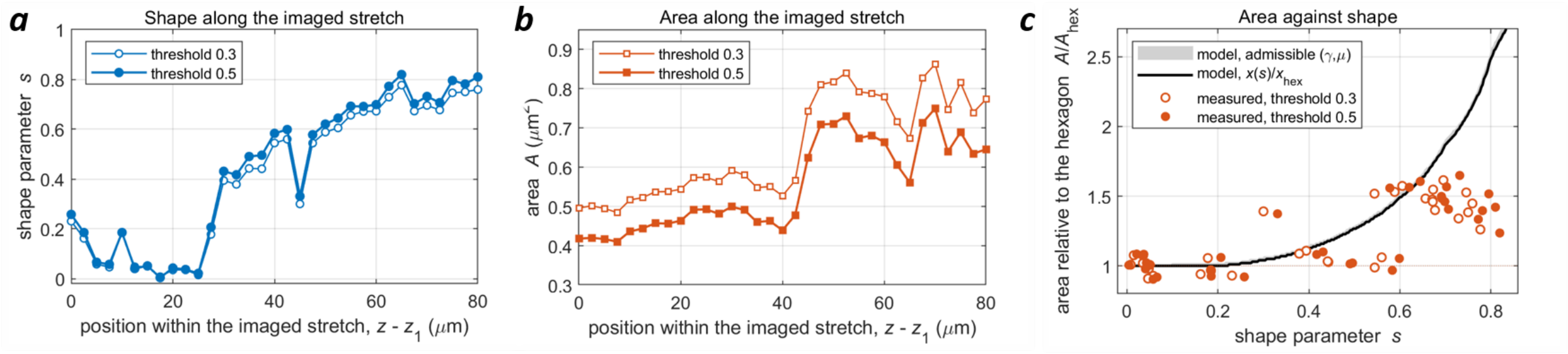

**Sup. Figure 27**: **Measured cross-sections along the spicule against the predicted shape-size relation.** (**a**) Shape parameter $s$ and (**b**) area $A$ of $33$ sections $2.5\,\mu m$ apart against the position within the imaged stretch, whose origin is the first imaged section and not an end of the spicule, at the two segmentation thresholds (filled, $0.5$; open, $0.3$). The sequence runs against the growth: the hexagon at $z = z_1$ is the later-grown end. (**c**) Area relative to the mean area of the hexagonal sections ($s < 0.1$) against $s$, for both thresholds, each normalized to its own hexagonal mean. Black line: the shape-size invariant $x(s)/x_{\mathrm{hex}}$ of the selection at $k_{\mathrm{diag}}/k_{\mathrm{NN}} = 0.05$. Gray band: its envelope over the admissible $(\gamma, \mu)$ region. The only parameter of the model adjusted in this comparison is $k_{\mathrm{diag}}/k_{\mathrm{NN}}$, fixed at $0.05$.

## 13.4 Parameter dependence: rate and mechanism separate

The parameters of Eq. (78) split into two classes with sharply different leverage, and the split itself is a testable statement of the model. Four findings organize this section. The thermodynamic parameters $(\gamma, \mu)$ set only the rate of the program along $L$. The shape-size relation they leave behind is an invariant of the model. The uncalibrated stiffness obeys a measured scaling law with a threshold, and the observed rate bounds it from above. The tilt amplitudes set the overall scale of the flat response, not its structure. Throughout, no parameter is tuned to the observations: $\mu$ is determined by the anchoring, $\gamma$ is reported over its entire admissible range, and the stiffness and amplitudes are solved as families.

**The thermodynamic parameters set the rate.** The admissible region of $(\gamma, \mu)$ is the set for which the calibrated triangular state is the $L = 0$ minimum within tolerance, shown in Sup. Fig. **26**d. The chemical potential is pinned to a $3.5\%$ window, because $\mu$ fixes the area through the competition be-tween the quadratic elastic term and the linear exchange term. The line tension is bounded only from above, since its $\sqrt{A}$ term loses to the $A^2$ bulk below $\gamma \sim 10^{-7}$, and the region extends unbounded to $\gamma \to 0$. Across this region the trajectories fan out in $L$, with the first shape change moving between $0.26$ and $0.28\,\mathrm{mm}$ at the presented stiffness, and by nearly a factor of two at the smallest stiffness of Table **2**.

**Eliminating the growth length exposes an invariant.** Each trajectory assigns to every $L$ a selected shape $s^*(L)$ and area $A^*(L)$, so the shape can be read directly against the size, with $L$ surviving only as a hidden parameter. Normalizing each trajectory by its own initial area and plotting $s^*$ against the size fraction $A^*/A^*(0)$ collapses all admissible samples onto one curve (Sup. Fig. **26**c): every shape milestone is crossed at a size fraction invariant to within a few percent, and the hexagon is completed at $23.0 \pm 0.1\%$ of the initial area for every admissible $(\gamma, \mu)$, including the $\gamma = 0$ limit. The invariance has a leading-order reason. The optimal area obeys $A^* \propto \mu n_A/(\Omega^2[c + \hat{c}\,w])$ while the optimal shape minimizes $c + \hat{c}\,w$, which contains no $\mu$, so a rescaled $\mu$ rescales the entire area trajectory and leaves the shape-against-fraction curve untouched. We verify this on the measured laws: rescaling $\mu$ by $1.5$ rescales $A^*(L)$ uniformly to within $0.4\%$, leaves the completion fraction at $0.230$, and shifts the size-fraction curve by at most $0.6\%$ (median $0.2\%$), the residual being the $A^{-1/2}$ boundary physics. Two constructions rest on this invariance. The trajectory-implied calibration of Sec. 13.3 is well posed, since the size-fraction curve it inverts does not depend on the scale being calibrated. And the measured-domain comparison does not rest on the initial configuration. The model predicts the area ratio between any two shape milestones, so two segmented cross-sections at identified shapes suffice. $(\gamma, \mu)$ therefore set only the rate of the program. The mechanism, the coupling of shape to size, is fixed by the two measured shape functions alone.

**The stiffness enters both channels, one exactly and one as an admixture.** The growth amplitude is purely diagonal: across the solved range $\hat{c}$ is linear in $k_{\mathrm{diag}}$ with its normalized profile fixed by geometry, which gives $\hat{c}(1)/\hat{c}(0) = 1.198$. The flat function is not: the fixed twist loads the interlayer diagonals of the flat pair as well, so $c(s) = a(s) + k_{\mathrm{diag}}\,\tilde{b}(s)$, the tilt-stretch coupling response plus a diagonal admixture carrying the same geometric profile as $\hat{c}$. Calibrated at two stiffnesses, this decomposition predicts the flat function at the interior values to $0.02\%$. The trajectory is set by the competition between $c$ and $\hat{c}$, so the stiffness acts on it twice, and the two actions separate cleanly.

**Alone, the growth channel would only set the pace.** In a controlled check, doubling $\hat{c}$ at fixed $c$ compresses the growth-length milestones by $1/\sqrt{2}$ (measured $0.7072$ and $0.7085$ against the predicted $0.7071$) while the shape-size curve shifts by at most $0.6\%$: this is the crossover scaling of Eq. (71), exact at the level of the full selection. The admixture in $c$ is what breaks pure rescaling. Since the diagonal channel prefers the hexagon, the flat contrast, which is the relative difference $1 - c(1)/c(0)$ between the triangle and the hexagon, shrinks with the stiffness, from $34\%$ at $k = k_{\mathrm{diag}}/k_{\mathrm{NN}} = 0.01$ to $18\%$ at $0.05$, and the initial triangular state ceases to be selectable at $k^* \simeq 0.07$, confirmed directly at $k = 0.1$, where no $(\gamma, \mu)$ stabilizes a triangle at $L = 0$. The observed triangular habit therefore bounds the one uncalibrated stiffness from above.

**Between these limits the program deforms quantitatively while its structure survives (Table 2).** Across the simulated $k$ values, the completion length follows the pure-channel prediction $L^* \propto \Omega^{-1}|\mathcal{A}|\sqrt{k_{\mathrm{NN}}/k_{\mathrm{diag}}}$ to within $13\%$, the deviation being the admixture's correction, and the completion fraction grows with the collapsing flat contrast, from $13.5$ to $17.0$ to $23.0\%$ of the initial area at $k_{\mathrm{diag}}/k_{\mathrm{NN}} = 0.01$, $0.025$ and $0.05$. Its magnitude traces to the near-balance of the two contrasts, since the moment excess of the triangle ($20\%$) exceeds the flat preference for it ($18\%$ at the presented stiffness) only marginally, so the growth weight must overshoot substantially before the reversal completes, and the same overshoot, entering the area denominator, deepens the taper.

**The tilt amplitudes, $\mathcal{A}$, set the scale, not the structure.** The two amplitudes of the tilt-stretch target, $\mathcal{A}_\perp$ and $\mathcal{A}_\parallel$ for its radial and azimuthal channels (Eq. 44), are the uncalibrated inputs of the target metric, and we test the program against both their ratio and their relative sign, carrying out the full analysis at $(\mathcal{A}_\perp, \mathcal{A}_\parallel) = (1.5, -1)$ and $(1, +1)$, both at $k_{\mathrm{diag}}/k_{\mathrm{NN}} = 0.01$, against the $(1, -1)$ set at the same stiffness. The program is robust to both. The triangular initial state survives, the full triangle-to-hexagon trajectory runs, and the measured-domain prediction is essentially unchanged, $0.64$ and $0.65$ against $0.64$ (Table **2**). The anisotropic set raises the flat shape function by $16\%$ almost uniformly and the sign flip halves it, consistent with the reference Gaussian curvature of the target metric, Eq. (47), whose source $\mathcal{A}_\perp - 2\mathcal{A}_\parallel$ drops threefold under the flip. The rate follows approximately as the square root of that scale, and the completion fraction moves with the flat contrast alone, shifting by $1.4\%$ under the anisotropy and, under the sign flip, matching the $k_{\mathrm{diag}}/k_{\mathrm{NN}} = 0.025$ variant, which reaches the same contrast by the opposite route. The two remaining sign variants, $(\mathcal{A}_\perp, \mathcal{A}_\parallel) = (-1, 1)$ and $(-1,-1)$, were run only to confirm that the transverse $c(s)$ channel holds, and in both cases the preference for a triangle survives and the resulting functions closely follow those of the $(1,-1)$ and $(1,1)$ variants, respectively.

**What the measured domains do and do not constrain.** The regular-to-uneven hexagon area ratio moves only from $0.64$ to $0.66$ across the entire solved parameter sets, in stiffness and in amplitudes, so the confrontation of Sec. 13.3 tests the mechanism without selecting the parameters, and it is the observed rate, not the observed shapes, that bounds $k_{\mathrm{diag}}$.

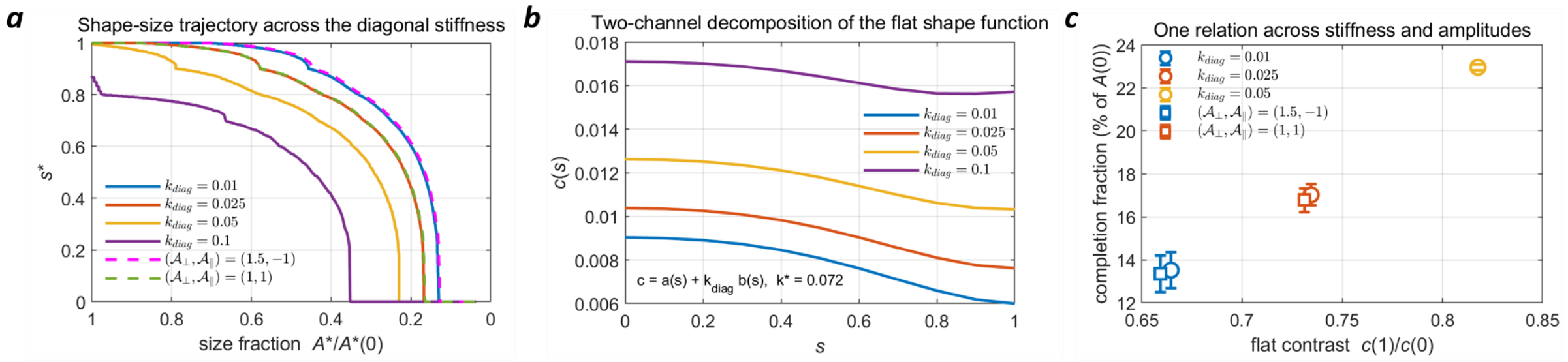

**Sup. Figure 28**: The morphological program across the diagonal stiffness and the tilt amplitudes. (**a**) The calibrated shape-size trajectory, selected shape against the size fraction, at the four solved values of $k_{\mathrm{diag}}/k_{\mathrm{NN}}$ (solid) and the two amplitude variants at $k_{\mathrm{diag}}/k_{\mathrm{NN}} = 0.01$ (dashed). Each amplitude variant lies on the curve of the stiffness variant sharing its flat contrast, $(1.5,-1)$ on $0.01$ and $(1,1)$ on $0.025$: the trajectory is set by the contrast, not by which parameter produced it. Beyond the threshold $(0.1)$ no triangular initial state exists and the trajectory begins at the off-triangle optimum $s^* = 0.87$. (**b**) The measured flat shape function at the four stiffnesses. The family obeys the two-channel decomposition $c(s) = a(s) + k_{\mathrm{diag}}\,\tilde{b}(s)$, which predicts the interior curves from the outer pair to $0.02\%$ and locates the threshold at which the minimum leaves the triangle at $k^* = 0.072$. (**c**) The completion fraction against the flat contrast for every variant with a stable triangular initial state, stiffness family (circles) and amplitude variants (squares, colored by their contrast twins): one monotone relation across both parameter axes, with error bars from the measured-coefficient ensemble.

**Robustness to the measured coefficients.** Finally, all fitted inputs were resampled within their uncertainties over $200$ draws, namely the $c(s)$ curve, the bond-density and vertex-law coefficients, the relief factor and $\lambda$ (Sup. Fig. **26**a). The onset of the shape change is $0.28$ mm with a $5$ to $95\%$ interval of $[0.26, 0.33]$ mm, and the final state at the end of the solved range is the regular hexagon in essentially every draw. The fine structure of the completion, whether it ends smoothly or through one or two discontinuities, varies across the ensemble, one jump in $86\%$ of draws and two in $12\%$, so we report the discontinuity and the transition window and not the count. For the same reason the boundary of the admissible region should be read as approximate. Membership in the region is decided by comparing the grand potential of the target state against every competitor, and near the boundary these comparisons are decided by relative energy differences of order $10^{-3}$. The calibrated point itself passes by such a margin, its closest competitor trailing it by only $4 \times 10^{-4}$ of the grand potential. The coefficients entering the comparison, chiefly $n_A$, $\lambda$ and the area matching, carry a propagated uncertainty of order $2 \times 10^{-2}$, an order of magnitude larger, and the verdict for a near-boundary point indeed flips under a change of the interpolation scheme used for $c(s)$ and $\bar{b}(s)$. The position of the boundary is therefore uncertain at this level, while the conclusions drawn from the region are not. The trajectory band and the invariant are computed over samples spanning the region and are insensitive to its exact edge, and the one boundary that matters qualitatively, the absence of a lower bound on $\gamma$, is a scaling statement rather than a marginal energy comparison.

**Supplementary Table 2**: The study across the diagonal stiffness and the tilt amplitudes. Measured laws, calibration, trajectory, and confrontation quantities at the four solved values of $k_{\mathrm{diag}}/k_{\mathrm{NN}}$ and, in the last two columns, at the tilt-stretch couplings $(\mathcal{A}_\perp, \mathcal{A}_\parallel) = (1.5, -1)$ and $(\mathcal{A}_\perp, \mathcal{A}_\parallel) = (1, 1)$, both at $k_{\mathrm{diag}}/k_{\mathrm{NN}} = 0.01$. At $k_{\mathrm{diag}}/k_{\mathrm{NN}} = 0.1$, beyond the threshold $k^* \simeq 0.07$, no $(\gamma, \mu)$ stabilizes a triangular initial state and only the measured laws are meaningful. Lengths are in model kinematics ($\Omega = 0.1^\circ/\mathrm{μm}$). Physical lengths at the measured twist rate follow from the exact $1/\Omega$ scaling. Parenthetical figures are uncertainties on the last digits.

| $k_{\mathrm{diag}}/k_{\mathrm{NN}}$ | 0.01 | 0.025 | 0.05 | 0.1 | 0.01 | 0.01 |
| --- | --- | --- | --- | --- | --- | --- |
| $(\mathcal{A}_\perp, \mathcal{A}_\parallel)$ | $(1, -1)$ | $(1, -1)$ | $(1, -1)$ | $(1, -1)$ | $(1.5, -1)$ | $(1, +1)$ |
| *measured laws* | | | | | | |
| $c(0) \times 10^2$ | 0.903 | 1.038 | 1.262 | 1.710 | 1.049 | 0.460 |
| $c(1)/c(0)$ | 0.665 | 0.734 | 0.818 | 0.919 | 0.659 | 0.731 |
| $\hat{c}(0) \times 10^2$ | 0.0833 | 0.209 | 0.417 | 0.835 | 0.0833 | 0.0838 |
| $\ell$ (nm) | 2.97(18) | 2.94(14) | 2.90(17) | – | 3.00(19) | 3.03(14) |
| *calibration (trajectory-implied)* | | | | | | |
| $A(0)$ ($\mathrm{μm}^2$) | 3.61 | 2.84 | 2.09 | – | 3.69 | 2.87 |
| $\mu \times 10^6$ | 2.02 | 2.01 | 2.00 | – | 2.37 | 0.90 |
| $\gamma_{\mathrm{max}} \times 10^6$ | 29.8 | 13.6 | 2.83 | 0 | 37.6 | 6.5 |
| *trajectory* | | | | | | |
| onset (mm) | 1.21 | 0.63 | 0.28 | – | 1.32 | 0.65 |
| completion (mm) | 3.84 | 2.36 | 1.60 | – | 4.17 | 2.48 |
| completion structure | cont. | cont. | jump 0.17 | – | cont. | jump 0.025 |
| reached at (% of $A(0)$) | 13.5(8) | 17.0(5) | 23.0(1) | – | 13.3(9) | 16.8(6) |
| *measured-domain comparison* | | | | | | |
| predicted $A_{\mathrm{hex}}/A_{\mathrm{cham}}$ | 0.644(14) | 0.653(7) | 0.663(1) | – | 0.644(14) | 0.652(7) |
| implied $A(0)$ ($\mathrm{μm}^2$) | 3.53(2) | 2.80(8) | 2.09(1) | – | 3.58(20) | 2.84(8) |

## 13.5 Validity of the quasi-invariant layer-pair reduction

The reduction to a pair of layers with a shared in-plane field is tested directly on stacks of $M = 3$ to $65$ fully resolved layers. The stacks use the same energy on a lattice coarsened by a factor of two ($d = 6.81\,\mathrm{nm}$, about $7 \times 10^3$ vertices per layer) at the reference area, with every layer carrying its full intralayer energy and every adjacent pair its full interlayer energy. Three models are minimized for each stack. In the locked model all layers share one in-plane field, which is the reduction used throughout. In the clamped model every layer has its own field and the two end layers are held at the locked field, so that the ends stand in for the continuing filament, reducing boundary effects. In the free model every layer has its own field and only the rigid motion of each layer is pinned. Seven cases are solved, the hexagon and the triangle at $k_{\mathrm{diag}}/k_{\mathrm{NN}} = 0.01$ and $0.05$ at $L_0 = 0$, both shapes at $L_0 = 1\,\mathrm{mm}$ and the hexagon at $L_0 = 4\,\mathrm{mm}$, the last three at $k_{\mathrm{diag}}/k_{\mathrm{NN}} = 0.05$, where $L_0$ is the growth length of the first layer.

The relative energy gained by the interior layers, $(E_{\mathrm{locked}} - E_{\mathrm{clamped}})/E_{\mathrm{locked}}$, is at most $1.0 \times 10^{-4}$ (triangle, $k_{\mathrm{diag}}/k_{\mathrm{NN}} = 0.05$, $M = 3$). It decays as $M^{-1.9}$ in all seven cases and lies between $2.1 \times 10^{-8}$ and $6.6 \times 10^{-7}$ at $M = 65$ (Sup. Fig. **29**). The absolute gap does not depend on the growth length. For the hexagon at $M = 65$ it is $2.35 \times 10^{-9}$ per layer at $L_0 = 0$ and at $1\,\mathrm{mm}$ and $2.41 \times 10^{-9}$ at $4\,\mathrm{mm}$, while the locked energy rises fourteen-fold. The front frustration therefore drives no interlayer relaxation in the bulk, and the layer-pair energies used in the selection are exact there to the quoted level.

A stack with free ends behaves differently, and the difference is the one soft mode of the front channel. The front mismatch of Eq. (67) is canceled on both directed diagonals, to leading order, by a relative in-plane dilation of each layer against the one below it by $\varepsilon = h_0 L \Omega^2$, which the same-site springs resist only at second order. The energy this mode releases is measured as follows. Freeing both ends lowers the energy of the whole stack by $M\,(E_{\mathrm{locked}} - E_{\mathrm{free}})$, with $E$ the energy per layer. We compare it with the energy the front adds to one layer pair on the same lattice,

$$\Delta E_{\mathrm{front}} = E_{\mathrm{locked}}(s, A, M; L_0) - E_{\mathrm{locked}}(s, A, M; 0), \tag{80}$$

the locked energy per layer of the stack at growth length $L_0$ minus that of the identical stack at $L_0 = 0$, which is the increment $\hat{c}\,w$ of Eq. (77) evaluated on the coarsened lattice, with the flat-twist energy removed. The ratio

$$\mathcal{R} = \frac{M\,(E_{\mathrm{locked}} - E_{\mathrm{free}})}{\Delta E_{\mathrm{front}}} \tag{81}$$

is the number of layers whose front frustration the two free ends give back. It is the appropriate measure for two reasons. The relief is a front effect: at $L_0 = 0$ the same ratio of energies is $10^{-6}$ to $10^{-4}$, so the flat twist contributes nothing to it. And $\Delta E_{\text{front}}$ grows as $L_0^2$, sixteen-fold from $1$ to $4\,\text{mm}$, while the number of layers the relief spans should not, if it is a boundary layer. The absolute energy gap would only display that growth, whereas $\mathcal{R}$ compares the three cases on one scale. Sup. Fig. **29**b shows $\mathcal{R}$ against $M$. It rises with $M$ while the two ends interact and saturates for $M \gtrsim 17$ at $8.4$ (hexagon, $1\,\text{mm}$), $10.4$ (triangle, $1\,\text{mm}$) and about $8$ (hexagon, $4\,\text{mm}$), that is, four to five layers per end, independent of the growth length. The relief is a boundary layer, and its share of the energy per layer falls as $1/M$ and vanishes for the filament. The growth front is itself such a free end, so the layers within it hold the front frustration partly relieved and the full front term of Eq. (77) is paid once a layer lies beneath, a depth of order $10^{-4}$ of the growth scale.

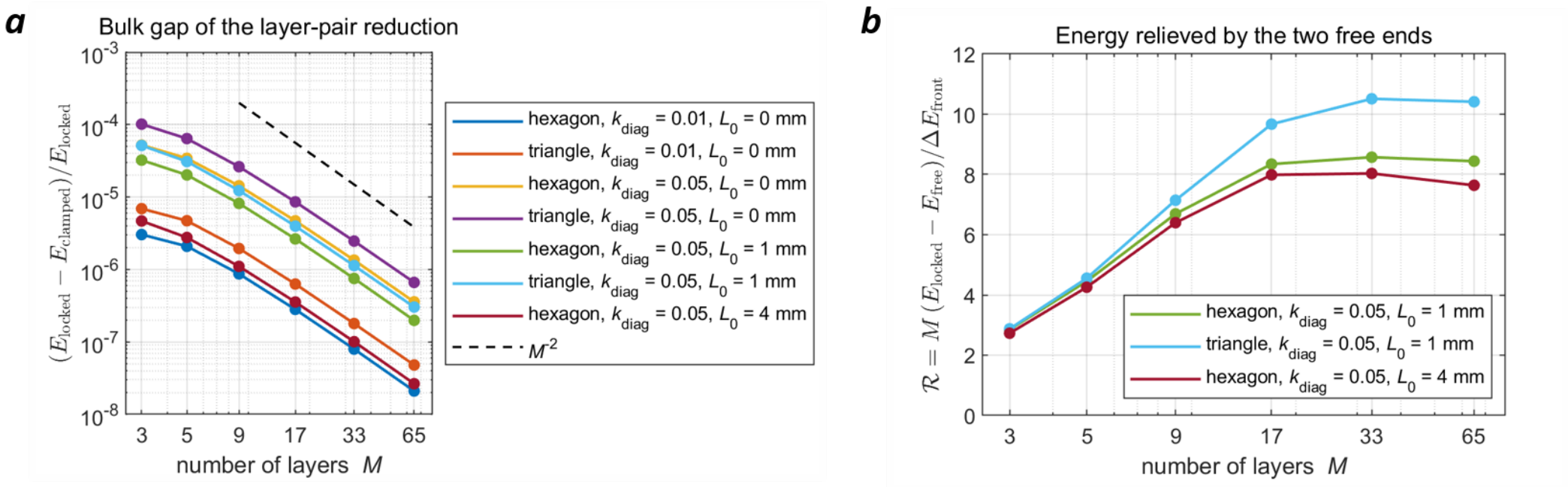

**Sup. Figure 29**: **Validity of the layer-pair reduction.** (**a**) The bulk gap $(E_{\text{locked}} - E_{\text{clamped}})/E_{\text{locked}}$ against the number of layers $M$ for the seven cases, with an $M^{-2}$ guide. (**b**) The free-end relief $\mathcal{R}$ of Eq. (81), the energy released by freeing the two ends in units of the front increment of one layer pair, Eq. (80), for the three cases with $L_0 > 0$.

**Stack solves.** The stacks of Sec. 13.5 are minimized with the damped Gauss–Newton scheme, with the normal equations solved by preconditioned conjugate gradients, the rigid in-plane modes of every layer projected out, and the clamped end layers imposed through the same projection. The step test is a relative step norm of $10^{-12}$ with a cap of $200$ iterations. All $42$ locked solves met it in at most $31$ iterations, and $34$ of the $42$ clamped solves in at most $54$. The eight clamped solves that reached the cap, all at $L_0 = 1\,\text{mm}$, are stationary: their energies agree to $10^{-11}$ with the same solves run to a cap of $45$, and their projected gradient at exit, $2 \times 10^{-9}$ to $2 \times 10^{-7}$ in model units, is the range reached by the clamped solves that did meet the step test, so the step test is below the round-off floor of the energy for these stacks. The free solves have a soft mode, the layer-to-layer dilation that cancels the front mismatch on the diagonals, along which the inner conjugate-gradient solve does not reach its tolerance. At $L_0 > 0$, $13$ of the $18$ free solves meet the step test. The remaining five (triangle at $1\,\text{mm}$, $M = 5$; hexagon at $4\,\mathrm{mm}$, $M = 3$, $17$, $33$ and $65$) end at a stalled line search. These were restarted from a different configuration, the locked field in every layer, $12$ to $50\%$ above the stalled energy, and returned the same energy to $2 \times 10^{-9}$. At $M = 9$ and $4\,\mathrm{mm}$ a start $37\%$ below the locked energy, obtained by adding a uniform dilation, returned it from the other side. We take this start-independence as convergence for these five solves. Their energies are stationary to the same level as the others, and every quantity in Sup. Fig. **29**b is unchanged by the restarts. The stacks use $6936$ vertices per layer for the hexagon and $7053$ for the triangle, at the reference area, with $M = 3, 5, 9, 17, 33$ and $65$ layers. Each $L_0$ value is warm-started from the locked solution of the previous $L_0$ value.

## 13.6 Numerical procedures

**Domain ensemble and counting laws.** Domains are clipped from a common master honeycomb ($d = 3.41\,\mathrm{nm}$, lattice orientation as in Sec. 11) at prescribed polygon shape and area and relaxed as in Sec. 11. For such a lattice, the bulk coefficients of the counting laws are known exactly, so the fits serve to verify the clipping and to measure the boundary corrections, which are not universal. This is an effect of the use of a continuum description for discrete lattices. The number of retained vertices follows a bulk term plus a boundary correction, $N = n_A A + n_P \sqrt{A}$. The fitted $n_A = 6.636 \times 10^{-2}\,\mathrm{nm}^{-2}$ reproduces the honeycomb site density $4/(3\sqrt{3}\,d^2)$ to $0.25\%$, and the fitted $n_P = -0.228\,\mathrm{nm}^{-1}$ measures the partial row of sites lost where the polygon cuts the lattice, a depleted margin of a fraction of a lattice spacing. The retained bonds follow an analogous two-term law, $B = \rho_A A + \rho_P P$, with $\rho_A = 0.099549 \pm 0.00004\,\mathrm{nm}^{-2}$, within $0.25\%$ of the honeycomb bond density $2/(\sqrt{3}\,d^2)$, and $\rho_P = -0.185 \pm 0.013\,\mathrm{nm}^{-1}$. The perimeter obeys $P = \bar{b}(s)\sqrt{A}$ exactly for the polygon family.

We define $S$ as the number of missing bonds at the boundary. Across the entire shape family we find $S = \lambda P$, proportional to the perimeter with a single, shape-independent coefficient $\lambda$ (spread $0.6\%$ from the hexagon to the triangle). This proportionality is what produces a genuine line tension, with no residual dependence on the domain shape beyond its perimeter. A uniform slot energy, accounting for each missing bond equally, is the minimal choice, not a necessity. The long and short edges of the polygon family terminate the lattice on crystallographically distinct faces, so a natural generalization assigns a separate tension per contact type, $\gamma \to \{\gamma_f\}$, replacing the boundary term by the face-resolved sum $\sum_f \gamma_f \lambda_f P_f(s, A)$. Because the two edge families exchange perimeter share along the shape family, unequal tensions would add a Wulff-like anisotropic contribution to the shape competition, strongest at small areas where the boundary term is relatively largest, while leaving the structure of the selection and all of its elastic content unchanged. For the uniform choice adopted here, the boundary term selects shape only through $\bar{b}(s)$. However, as most of the phenomena reported here arise from a competition between the $A^2$ and $A$ terms, breaking the symmetry in the $\sqrt{A}$ term is not expected to lead to a major modification of the model.

**Flat law.** The flat ensemble is built on a single master honeycomb ($d = 3.41\,\mathrm{nm}$, pre-clip rotation of $30^\circ$) and relaxed with the damped Gauss–Newton scheme of Sec. 7.2, with at most $120$ iterations, a step tolerance of $10^{-12}$ and a relative energy tolerance of $10^{-15}$. The main ensemble solves $80$ shape values uniformly spaced over $s \in [0, 1]$ at the reference area, each at five area scales within $\pm 5\%$ of nominal to average the clipping discreteness, giving $400$ relaxed domains. The size axis adds five shapes ($s = 0$, $0.25$, $0.5$, $0.75$, $1$) at six further area factors ($1/16$ to $4$ times the reference), each at ten scales within the same $\pm 5\%$, giving $300$ further domains. The areas span $5.0 \times 10^4$ to $3.6 \times 10^6\,\mathrm{nm}^2$ and the domains hold between $3.3 \times 10^3$ and $2.4 \times 10^5$ vertices. $c(s)$ is fitted on this ensemble as a smooth curve (degree-8 Chebyshev basis, with degrees $6$ and $10$ as controls) jointly with the boundary-strip size correction of Eq. (75). The free size exponent is $p = 2.0103 \pm 0.0016$ and the strip width $\ell = 2.901 \pm 0.167\,\mathrm{nm}$, the quoted uncertainty being the shape-to-shape scatter. Individual clipped domains scatter about the law with $\sigma = 0.15\%$ (Sup. Fig. **24**e), a discreteness effect of clipping. The resulting uncertainty of the fitted curve is $0.024\%$ of $c$. Equation (75) also asserts that the twist rate enters the flat energy only through the prefactor $\Omega^2$, so that $c(s)$ is independent of $\Omega$. This was tested by a dedicated twist scan at $k_{\mathrm{diag}}/k_{\mathrm{NN}} = 0.01$ and the reference area, with three shapes ($s = 0$, $0.5$ and $1$) solved at $\Omega = 0.1$, $0.2$, $0.54$ and $1^\circ/\mathrm{\mu m}$. Over this decade in twist rate $c(s)$ changes by at most $0.18\%$. The same scan tests the growth law of the next paragraph.

**Growth law.** The front-constrained solves use the domains of the shape axis, eleven shapes at $s = 0$ to $1$ in steps of $0.1$ at the reference area, together with size-axis domains at additional areas. Each domain is solved with the identical mechanics and solver settings on a ladder of eight mid-plane growth lengths, $L = 0.05$, $0.1$, $0.3$, $0.5$, $1$, $1.5$, $2.5$ and $4\,\mathrm{mm}$, warm-starting each $L$ value from the previous one, with a cold-started control at the largest $L$ value to verify path independence, with the iteration cap raised to $400$. The size-axis domains are solved at $L = 0.1$ and $0.5\,\mathrm{mm}$ and verify the bulk $A^2$ scaling of the increment. Beyond the bulk, the increment needs a finite-size correction, and there are two candidates: the elastic boundary strip that corrects the flat law, or the simple deficit of interlayer bonds at the rim. The measurement decides between them. Dividing the increments by the counted interlayer bonds removes their residual size dependence, with the domain-to-domain scatter falling from $1.9\%$ to $0.5\%$, while dividing by the area does not: the increment is carried bond by bond, and its boundary correction is a counting effect, not an elastic one. This is why, in Eq. (78), the front term carries the bond-count factor $(1 + \frac{\rho_P}{\rho_A}\frac{\bar{b}(s)}{\sqrt{A}})$ while only the flat term carries the strip. The smooth law additionally carries a boundary relief factor $0.9876 \pm 0.0007$. The hexagon and triangle endpoint values are $\hat{c} = 4.173 \times 10^{-3}$ and $5.000 \times 10^{-3}$ in model units. Equation (77) asserts that the increment carries $\Omega^4$, so that $\hat{c}(s)$ is independent of $\Omega$ and the growth history enters through $\Omega L$ alone. In the twist scan of Sec. 13.1 the growth ladder was rescaled at each twist rate as $L \propto 1/\Omega$, so that its three rungs sit at the same values of $\Omega L$ ($0.17$, $0.87$ and $1.75\,\mathrm{rad}$) for every $\Omega$. The three rungs give the same $\hat{c}$ to better than $10^{-4}$ at every $\Omega$, so the increment is quadratic in $\Omega L$ throughout. $\hat{c}$ itself carries a small residual: it falls linearly in $\Omega$, by at most $0.33\%$ at $0.2^\circ/\mathrm{\mu m}$ and by $0.9\%$ (triangle) to $3.0\%$ (hexagon) at $1^\circ/\mathrm{\mu m}$, a subleading correction of order $\Omega R$ that is shape dependent and cannot be absorbed into a shape function. At the measured $0.12^\circ/\mathrm{\mu m}$ it amounts to less than $0.07\%$. The $1/\Omega$ scaling of all growth lengths used in Sec. 13.3 is therefore verified to well below the coefficient uncertainties of the selection.

**Bounds on the growth law.** The front slope stays below $8 \times 10^{-3}$ everywhere on the ladder, so every correction to the quadratic increment, from the nonlinear part of the mismatch or of the relaxed response, carries the slope squared and is bounded by a relative $10^{-4}$. The increments fitted against $w$ show no component linear in $\tilde{L}$. The amplitude $\hat{c}(s)$ extracted per domain is independent of $w$ over nearly four decades and independent of the size across the ensemble to $0.6\%$ under bond normalization. A dedicated diagnostic with full growth ladders at five area factors resolves the residual below this bound: the increment scales as $A^{2.026}$ rather than $A^2$, with no measurable $L^4$ component, so it appears as a mild area dependence of $\hat{c}$ of about $6\%$ per decade. Propagated through the selection this shifts the completion fraction by $1\%$ and the rate milestones by $0.9\%$, within the quoted uncertainties, and it is carried as a reported sensitivity rather than a model term. A coupling between the tilt and front sources that shares the weight $w(\Omega, L)$ would appear this way. The twist scan of Sec. 13.1 does not identify it, since the residual it resolves in $\hat{c}$ is linear in $\Omega$, so the origin of the excess exponent is left open.

**Selection.** Equation (78) is minimized by exhaustive evaluation on a three-dimensional grid. The shape axis holds $601$ values of $s$ uniformly over $[0, 1]$, a resolution of $0.0017$ in $s$. The area axis holds $1600$ logarithmically distributed values from $2 \times 10^3$ to $2 \times 10^7\,\mathrm{nm}^2$, a resolution of $0.5\%$ in area over a range that brackets the trajectory by more than a decade on either side. The growth axis holds $801$ values of $L$ uniformly over $0$ to $4\,\mathrm{mm}$, a spacing of $5\,\mathrm{\mu m}$, and at each $L$ the minimum is taken jointly over shape and area. The measured shape functions $c(s)$, $\hat{c}(s)$ and $\bar{b}(s)$ are carried onto the shape grid by shape-preserving piecewise-cubic interpolation. The two boundary factors of Eq. (78) are evaluated in reference-normalized form, each divided by its value at the reference area, since the tabulated $c(s)$ and $\hat{c}(s)$ were measured there. Discontinuities of $s^*(L)$ are then located by bisection between grid points to sub-micrometer precision. The calibrated parameters are $\gamma = 5.281 \times 10^{-7}$ and $\mu = 2.001 \times 10^{-6}$ in model units ($k_{\mathrm{NN}} = 1$). The line tension is the value determined once from size variations at fixed shape. The chemical potential is iterated multiplicatively against the initial area the selection achieves, $\mu \to \mu\, A(0)/A^*(0)$, so no assumption about the flat coefficient enters the calibration, and the iteration converges jointly with the implied target $A(0) = A_{\mathrm{cham}}/x(s_{\mathrm{meas}})$ in six iterations to $A(0) = 2.089 \times 10^6\,\mathrm{nm}^2$, $2.46$ times the polygon completion. The selected $L = 0$ area is $2.091 \times 10^6\,\mathrm{nm}^2$, $0.12\%$ above the target, the footprint of the strip correction, and under the near-quadratic power-law control the same parameters return $2.079 \times 10^6\,\mathrm{nm}^2$. The size-model sensitivity is reported directly. Replacing the boundary-strip correction by the free power law shifts the $L = 0$ area by $0.58\%$, the first shape change from $0.280$ to $0.290\,\mathrm{mm}$, and the completion discontinuities from $(1.590, 1.599)$ to $(1.587, 1.597)\,\mathrm{mm}$, all below the coefficient uncertainty.

**Admissible $(\gamma, \mu)$ region and its sampling.** The region of Sup. Fig. **26**d is the set of $(\gamma, \mu)$ for which the calibrated state is the $L = 0$ minimum of $\Phi$ within a tolerance of $0.02$ in $s$ and $2\%$ in area, tested against $8 \times 10^4$ imposed competitor states. It is sampled at $27$ points, the exact $\gamma = 0$ limit plus eight logarithmically distributed $\gamma$ values up to the upper bound $\gamma_{\mathrm{max}} = 2.83 \times 10^{-6}$, each taken at the low, middle and high edge of its $\mu$ window. The trajectory band in Sup. Fig. **26**a and the invariant in Sup. Fig. **26**c are computed over these samples.

**Coefficient-error propagation.** The bootstrap of Sup. Fig. **26**a draws $200$ joint perturbations of the fitted inputs ($c$ curve, $\rho_A$, $\rho_P$, relief factor, $n_A$, $n_P$, $\lambda$) within their fitted uncertainties and recomputes the full trajectory for each draw. Quoted intervals are $5$ to $95\%$ over the ensemble.

**Scale and measured-domain checks.** The scale-invariance check reruns the full selection with $\mu$ multiplied by $1.5$ and $\gamma$ held at its calibrated value, and compares the two trajectories through the area ratio $A^*_{1.5\mu}(L)/A^*_{\mu}(L)$ and the horizontal shift of the size-fraction curve at fixed shape levels. Its results are quoted in Sec. 13.4. The measured-domain comparison converts the edge lengths of the uneven hexagon $(L_{\mathrm{long}}, L_{\mathrm{short}})$ to the shape parameter $s = (L_{\mathrm{long}} - L_{\mathrm{short}})/L_{\mathrm{long}}$ and to areas by exact polygon geometry, the uneven hexagon being the triangle of side $L_{\mathrm{long}} + 2L_{\mathrm{short}}$ minus its three corner triangles of side $L_{\mathrm{short}}$. The size fraction at the measured shape and at completion is then read from the curve of Sup. Fig. **26**c, evaluated separately for every admissible $(\gamma, \mu)$ sample, and the prediction is quoted as the mean and spread of their per-sample ratio, which keeps the correlations between the two fractions within each trajectory.

**Trajectory-state solves.** The nine states of Sup. Fig. **26**e sample the selected trajectory from the initial nearly triangular state to the completed hexagon. They comprise the $L = 0$ state, the successive crossings of the prescribed shape milestones, and one state beyond completion, at $L = 0$, $0.43$, $0.72$, $0.973$, $1.24$, $1.55$, $1.59$, $1.60$, and $2.16$ mm, respectively. The corresponding selected shapes are $s^* = 0.995$, $0.9$, $0.8$, $0.7$, $0.57$, $0.3$, $0.2$, $0$, and $0$, with selected areas $A^* = 2.09$, $1.65$, $1.20$, $0.90$, $0.68$, $0.50$, $0.484$, $0.481$, and $0.30\ \mu\mathrm{m}^2$. The initial $0.995$ is a triangle with corners chamfered by three lattice spacings. Each domain is clipped at its own target, up to $1.4 \times 10^5$ vertices, and relaxed twice with the identical mechanics. The flat solve provides the increment baseline and the warm start, and the second solve places the domain on its front at its designated $L$, with a cold-started control at the largest $L$. The equal-loading test of Eq. (79) uses the total relaxed energy and the built polygon area of these states.

For visualization, the elastic energy is distributed among the lattice vertices and divided by the mean area per vertex, $A/N$. The resulting local energy density is constructed with the same energy convention as the minimization, so that the vertex energies sum to the total relaxed energy and its spatial mean satisfies $\langle u \rangle = E/A$. All trajectory states are displayed on a single logarithmic color scale and normalized by one fixed reference, the mean energy density of the exact flat triangle ($L = 0, s = 1$) at the selected initial area $A^*(0)$,

$$\langle u \rangle_{\triangle,0} = \frac{E(L = 0, s = 1, A^*(0))}{A^*(0)}.$$

This reference state is evaluated separately from the first displayed trajectory state, for which $s^* =$

$0.995$. Because of the large change in cross-sectional size, the first four and final five states are shown using separate shared spatial windows, with scale bars of $500$ and $250$ nm, respectively, while retaining the same energy-density color scale. Because every panel is divided by the same fixed reference, the near-constancy of $E/A$ predicted by Eq. (79) appears directly as a comparable mean color level along the trajectory rather than being imposed by a per-panel normalization.